\RequirePackage{fix-cm}
\documentclass[aps,twocolumn,amsmath,amssymb,floatfix,nofootinbib]{revtex4-2}
\usepackage{graphicx}
\usepackage{dsfont}
\usepackage{tikz}
\usepackage{microtype}
\usepackage[colorlinks=true,linkcolor=blue,citecolor=red,urlcolor=blue,filecolor=blue,linktoc=all]{hyperref}
\usetikzlibrary{arrows.meta,calc,decorations.markings,positioning}
\colorlet{figblue}{blue}
\colorlet{figred}{red}
\colorlet{figgreen}{green}
\colorlet{figgray}{gray}
\tikzset{
 review figure/.style={font=\small,>=Stealth,line cap=round,line join=round},
 strand/.style={line width=1.15pt},
 overpass/.style={preaction={draw=white,line width=4.2pt,line cap=butt}},
 guide/.style={draw=black!35,line width=.45pt},
 process arrow/.style={->,draw=figgray,line width=.7pt}
}
\newcommand{\dd}{\mathrm{d}}
\newcommand{\ii}{\mathrm{i}}
\newcommand{\ee}{\mathrm{e}}
\newcommand{\ZZ}{\mathbb{Z}}

\newcommand{\one}{\mathsf{1}}
\newcommand{\Shrink}{\mathcal{S}}

\newcommand{\Lk}{\operatorname{Lk}}
\newcommand{\Tr}{\operatorname{Tr}}

\newcommand{\Pp}{\mathsf{P}}
\newcommand{\Ll}{\mathsf{L}}
\newcommand{\Mm}{\mathsf{M}}
\providecommand{\ket}[1]{\lvert #1\rangle}

\newcommand{\avg}[1]{\langle #1\rangle}
\newsavebox{\redrawbox}
\newcommand{\compactdiagram}[1]{%
  \sbox{\redrawbox}{#1}%
  \ifdim\wd\redrawbox>.98\columnwidth
    \resizebox{.98\columnwidth}{!}{\usebox{\redrawbox}}%
  \else\usebox{\redrawbox}\fi}
\begin{document}
\title{Effective Field Theories of Topological Order and Fracton Order in Higher Dimensions}
\author{Peng Ye}
\affiliation{School of Physics, Sun Yat-sen University, Guangzhou 510275, China}
\begin{abstract}
This article draws on recent work by the author and collaborators to explore effective field theories of higher-dimensional correlated phases with an emphasis on topological order and fracton order.
\end{abstract}
\date{December 20, 2026}
\maketitle
\tableofcontents
\section{Introduction}\label{sec:phases}
The search for new phases of matter and the study of phase transitions are central to condensed matter physics and statistical physics. In electronic band systems with charge $U(1)$ and time-reversal symmetries, topological invariants of the occupied bands characterize the two-dimensional quantum spin Hall state and the three-dimensional topological insulator. These invariants manifest themselves in the bulk response and in protected boundary states~\cite{QiZhang2010QSHReview,QiZhang2011TIReview}. In a strongly correlated electron system, a phase with intrinsic topological order cannot be connected adiabatically to a noninteracting band insulator. Its macroscopic topological properties are closely tied to long-range entanglement in the many-body ground state~\cite{bgChenGuWen2010LocalUnitary}.

A familiar example is the fractional quantum Hall liquid. In the absence of quasiparticles, the Laughlin state at filling $\nu=1/3$ has a unique ground state on the sphere and a topological ground-state degeneracy (GSD) of three on the torus. A weak local perturbation can change the charge density in its vicinity, but the splitting it induces among the three ground states decreases exponentially with the linear size of the system~\cite{bgWenNiu1990GroundStateDegeneracy}. In the thermodynamic limit, the GSD on a given surface is thus a topological invariant of the phase. A quasihole in this liquid carries a fractional charge $e/3$~\cite{bgLaughlin1983FractionalCharge}. Suppose we move a quasihole adiabatically along a fixed closed path. The presence of a second quasihole inside the path adds $2\pi/3$ to the many-body Berry phase. One such winding amounts to two exchanges in the same direction, giving an exchange angle of $\pi/3$~\cite{bgArovasSchriefferWilczek1984}. After excitations that differ by a local electron are identified, three anyon types remain, including the trivial sector of local excitations, in agreement with the number of ground states on the torus~\cite{Wen2017}.

In Landau theory, symmetry guides the construction of an effective action for a local order parameter. We can then use this action to study phases with spontaneously broken symmetry and the transitions between them. For the fractional quantum Hall liquid, we aim to understand how fractional charge, exchange statistics, and the GSD are related to one another and to the topology of space. To this end, we seek a low-energy, long-wavelength theory based on general principles such as locality and topological invariance. For the electronic Laughlin state at $\nu=1/m$, with $m$ a positive odd integer, the effective theory is a single-component $U(1)$ Chern--Simons theory. The dynamical field $a$ is a compact $U(1)$ one-form gauge field, and $\mathcal A$ denotes the external electromagnetic potential. In units of the elementary charge, the action reads~\cite{BlokWen1990,bgWenZee1992KMatrix}
\begin{equation}
 S=-\frac{m}{4\pi}\int a\wedge\dd a+
       \frac{1}{2\pi}\int\mathcal A\wedge\dd a .
 \label{eq:introcs}
\end{equation}
A quasihole moving along a closed world line contributes a factor $\exp(\ii\oint a)$ to the path integral. The equation of motion for $a$ fixes the gauge flux carried by the quasihole, and the coupling of $a$ to $\mathcal A$ then gives its fractional charge $e/m$. The same action yields the exchange angle $\pi/m$ and, upon quantization on a torus, $m$ ground states~\cite{bgWenZee1992KMatrix,bgWenNiu1990GroundStateDegeneracy}.

Throughout this paper, we specify the dimension of a phase or a lattice model by its spatial dimension $d$ and write $(d+1)$ for the spacetime dimension. By higher-dimensional topological order we mean topological order in $d\geq 3$. In three spatial dimensions, exchanging two identical point particles gives a statistical factor of $+1$ for bosons or $-1$ for fermions~\cite{LeinaasMyrheim1977}. Exchange statistics, or self-statistics, are thus more restricted in three dimensions than in two.

In a topologically ordered spin system, local spin operators can create emergent fermions only in pairs. To create a single fermion in the bulk, we can use a string operator with one end in the bulk and the other on a boundary that can absorb the excitation. In an infinite system, this operator becomes a semi-infinite string. A local perturbation in the bulk cannot annihilate an isolated emergent fermion. In the parton description, these fermions arise from fractionalization of the microscopic spin degrees of freedom~\cite{Jain1989Parton,LeeNagaosaWen2006,bgBaskaranZouAnderson1987RVB,BaskaranAnderson1988,bgAffleckMarston1988LargeN,KotliarLiu1988,SuzumuraHasegawaFukuyama1988,AffleckZouHsuAnderson1988,DagottoFradkinMoreo1988,WenWilczekZee1989,Wen1991SpinLiquid,LeeNagaosa1992,MudryFradkin1994,WenLee1996,WengShengChenTing1997,YeTianQiWeng2011,YeTianQiWeng2012,Wen1991EdgeExcitations,Wen1999Projective,BarkeshliWen2010Parton,WangNahumSenthil2015,LuLee2014SpinHall,YeWen2013,YeWen2014,YeHughesMaciejkoFradkin2016,LiuMeiYeWen2014}.

In three dimensions, loop excitations allow a much wider variety of braiding processes. A particle can wind around a loop, and two loops can braid while each remains linked with a third loop~\cite{WangLevin2014,bgJiangMesarosRan2014TripleLinking,WangWen2015}. In four spatial dimensions, some topological orders support only loop excitations~\cite{ChenDuaHsin2023}, while others support both point particles and membranes~\cite{ZhangYe2022,Huang2023}.

To see how to create these excitations on a lattice, consider the extension of the two-dimensional toric code~\cite{Kitaev2003} to a three-dimensional cubic lattice~\cite{bgDennisKitaevLandahlPreskill2002Memory}, with a spin on each edge. Applying Pauli $Z$ to successive edges along an open path creates a gauge charge at each endpoint. These charges are the point excitations of the model. Extending the path separates the charges without violating any ground-state constraint along the way, so the energy of the pair does not grow with their separation. Applying Pauli $X$ to the edges pierced by an open membrane creates a flux loop along its boundary. When a unit charge winds once around this loop, the wave function acquires a minus sign, which in the effective field theory follows from the linking number of the particle world line and the flux-loop world sheet.

Finite-group Dijkgraaf--Witten gauge theories~\cite{bgDijkgraafWitten1990} admit exactly solvable lattice realizations in three spatial dimensions: the qubit on each edge generalizes to a local Hilbert space with basis states labeled by group elements~\cite{WanWangHe2015}. Such constructions specify the microscopic degrees of freedom and their interactions, which often involve complicated multispin couplings. Away from the solvable point, both analytical and numerical studies become difficult.

The Chern--Simons description of the Laughlin state in Eq.~\eqref{eq:introcs} suggests a complementary approach. Starting from locality, topological invariance, and gauge invariance, we can construct a continuum effective field theory at long wavelengths and low energies. The Wilson operators representing the excitations then allow us to calculate universal properties of the phase without first specifying the microscopic interactions.

In a 2020 article in \textit{Acta Physica Sinica}, the author discussed the role of global symmetries in strongly correlated topological phases, focusing on effective field theories of symmetry-protected topological (SPT) phases and symmetry-enriched topological (SET) orders~\cite{Ye2020}. Drawing primarily on recent work by the author and collaborators, we discuss effective field theories of higher-dimensional intrinsic topological order~\cite{ZhangYe2021,ZhangYe2022,ZhangWangYe2023,Huang2023,ZhangFermion2023,Huang2025,HuangMicro2025,ZhangSymmetry2026} and fracton order, as well as their lattice realizations.\footnote{A purely topological field theory captures the topological properties of a phase. To study excitation dispersions, finite-energy processes, or transitions at which the gap closes, one must also include appropriate dynamical terms and local low-energy degrees of freedom.} In what follows, we use topological order as shorthand for intrinsic topological order.

In phases with fracton order~\cite{Chamon2005,bgVijayHaahFu2016FractonOrder}, the low-energy physics depends on the geometry as well as the topology of space. For instance, on a three-torus the GSD of the X-cube model depends on the number of lattice layers along each of the three directions. This dependence on geometry is compatible with topological protection against weak local perturbations. We discuss lattice models~\cite{LiYe2020,LiYeGSD2021,LiYeERG2023,HuLiYe2025,HuZhangYe2026Holography,ZhuChenYeTrebst2023Transitions,ZhangLiYe2024HOCA,ZhangYe2026Mobility} and field theories~\cite{LiToeplitz2024,LiBF2026} of fracton order, as well as a related class of many-body phases, fractonic superfluids~\cite{YuanChenYe2020Superfluid,ChenYuanYe2021Superfluid,WangChenYe2025HybridSuperfluid,LiYe2021HigherMomentRG,YuanChenYe2022Hydrodynamics,YuanChenYe2023HierarchicalDefects,WangChenYanYe2026DipoleKT}.

Extending Eq.~\eqref{eq:introcs} to higher dimensions calls for higher-form gauge fields. A point particle couples to a one-form field along its world line, a loop to a two-form field on its world sheet, and a membrane to a three-form field on its world volume. To identify the topologically distinct excitations, we construct gauge-invariant Wilson operators and use their correlation functions to determine which operators are equivalent. The same framework gives access to braiding, fusion, and shrinking.

For example, we constructed a topological action for Borromean-Rings (BR) braiding of one particle and two flux loops. Gauge invariance of the full action allowed us to determine which multibody braiding statistics can coexist in a single phase~\cite{Chan2018,ZhangYe2021}. The coupling matrix of several two-form fields determines which charges are deconfined and lets us calculate their exchange statistics. This enables us to study the compatibility of emergent fermions with different braiding processes~\cite{ZhangFermion2023}. In $(4+1)$-dimensional spacetime, couplings among one-, two-, and three-form gauge fields describe the braiding of particles, loops, and membranes. By evaluating Wilson operator correlation functions, we expressed the linking invariants of their spacetime histories in terms of intersection numbers of submanifolds~\cite{ZhangYe2022}.

Like anyons in two dimensions, topological excitations in higher dimensions can fuse. Loops and membranes also have a spatial extent and can shrink to lower-dimensional excitations. For example, shrinking a loop to a point can leave either the vacuum (the topologically trivial sector of local excitations) or a nontrivial point particle~\cite{ZhangWangYe2023}. We refer to shrinking with several possible outcomes as non-Abelian shrinking. We can fuse two loops and then shrink the result, or shrink the loops separately and then fuse the products. We found that both procedures yield the same final topological charges with the same multiplicities. This imposes a consistency condition on the fusion and shrinking rules. In four spatial dimensions a toroidal membrane can undergo hierarchical shrinking, first to a loop and then to a point~\cite{Huang2023}. To compare different sequences of these operations, we extended the diagrammatic formalism of two-dimensional anyons~\cite{Simon2023TopologicalQuantum} to higher-dimensional topological orders. The resulting fusion pentagon and shrinking--fusion hexagon equations~\cite{Huang2025} constrain the topological data of these phases.

Higher-dimensional topological orders also exhibit a variety of generalized symmetries. Recently, we constructed non-invertible higher-form symmetry operators from the equations of motion of a twisted $BF$ theory with an $AAB$ coupling~\cite{ZhangSymmetry2026}. Here $A$ and $B$ are one- and two-form gauge fields, respectively, $F=\dd A$, and products of fields in $BF$, $AAB$, and $BB$ denote wedge products. For a closed line operator, we couple an auxiliary quantum system on the line to the gauge fields along the path, so that the gauge variation of the auxiliary system cancels that of the bare Wilson line. Tracing over the auxiliary Hilbert space gives the full topological operator. The projective representation carried by the auxiliary system determines both the quantum dimension and the non-Abelian fusion rules of the line.

We can test these continuum predictions directly in a microscopic model. In a three-dimensional quantum double model with a dihedral gauge group, we reproduced the braiding, fusion, and shrinking rules of the $BF+AAB$ theory and showed how to select a shrinking channel when preparing a loop~\cite{HuangMicro2025}. Even for this familiar model, constructing the microscopic operators that create the excitations and implement each of these processes on a three-dimensional lattice is considerably more involved than the corresponding field-theory calculation.

For fracton order, we are particularly interested in how the layer structure affects the motion and braiding of excitations. In infinite-component Chern--Simons and $BF$ theories, we studied boundary Toeplitz braiding and related the statistical phase of excitations on opposite boundaries to the boundary modes of the coupling matrix~\cite{LiToeplitz2024,LiBF2026}. Drawing on our trilogy on fractonic superfluids, we also discuss how higher-moment conservation affects phase fluctuations and collective excitations of a condensate, and how higher moments of different species can hybridize~\cite{YuanChenYe2020Superfluid,ChenYuanYe2021Superfluid,WangChenYe2025HybridSuperfluid}.

Section~\ref{sec:bf} begins with particle--loop braiding and topological ground-state degeneracy in three spatial dimensions. We discuss the compatibility of three-loop and BR braiding, the effect of multicomponent $BB$ couplings on particle exchange statistics, and the braiding of particles, loops, and membranes in four spatial dimensions. In Sec.~\ref{sec:fusion} we use Wilson operators to derive fusion and shrinking rules, including those for hierarchical shrinking of membranes. We introduce a diagrammatic representation to compare different sequences of fusion and shrinking, then construct a non-invertible line operator from the equations of motion using an auxiliary system and discuss a mixed anomaly. Section~\ref{sec:micro} turns from the lattice realization of the $BF+AAB$ theory to lattice models of fracton order and their quantum phase transitions. We then discuss boundary Toeplitz braiding in layered field theories and conclude the section with fractonic superfluids. Section~\ref{sec:outlook} summarizes our results and outlines open problems.

\section{Higher-form gauge fields and multibody braiding}\label{sec:bf}
The excitation types, their fusion rules, and their braiding statistics are among the basic data characterizing a topological order. Here we focus on multibody braiding of particles, loops, and membranes in higher dimensions. Starting from low-energy effective actions for higher-form gauge fields, we calculate Wilson operator correlation functions to identify the braiding statistics associated with each topological coupling.

\subsection{Particle--loop braiding and topological ground-state degeneracy}

Consider the three-dimensional $\ZZ_2$ toric code with periodic boundary conditions in all three directions, so that the lattice lies on a three-torus $T^3$. We create a charge pair and a flux loop locally. Keeping one charge fixed, we move its partner through the loop and back around the outside, then annihilate the pair. The amplitude acquires a minus sign relative to that for the same path with the loop far away.

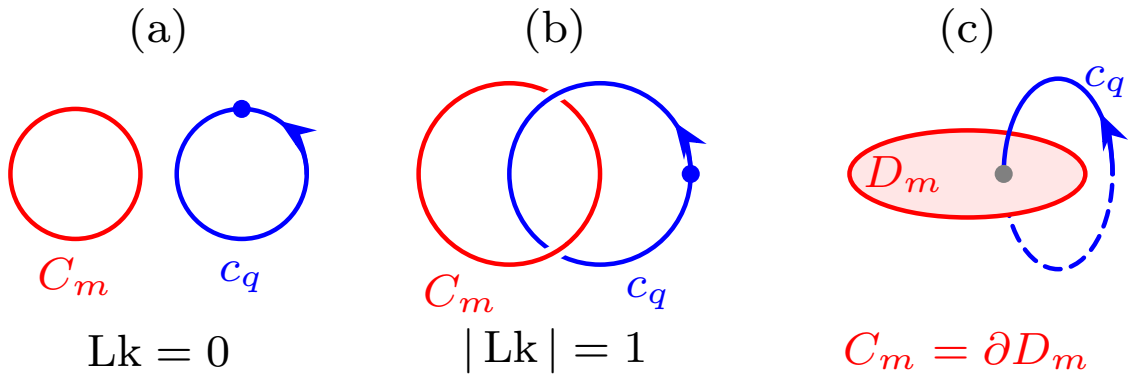
\begin{figure}[!htbp]
\centering\compactdiagram{%
\begin{tikzpicture}[x=1cm,y=1cm,>=Stealth,
 font=\fontsize{8.5}{10}\selectfont,line cap=round,line join=round,
 strand/.style={line width=.85pt},
 overpass/.style={preaction={draw=white,line width=3pt,line cap=butt}}]
 \path[use as bounding box] (0,0) rectangle (7.65,2.50);
 \node at (1.10,2.30) {(a)};
 \draw[strand,figred] (.55,1.35) circle(.43);
 \draw[strand,figblue] (1.65,1.35) circle(.43);
 \draw[strand,figblue,->] (2.08,1.35) arc(0:55:.43);
 \fill[figblue] (1.65,1.78) circle(1.7pt);
 \node[figred] at (.55,.67) {$C_m$};
 \node[figblue] at (1.65,.67) {$c_q$};
 \node at (1.10,.18) {$\Lk=0$};
 \begin{scope}[shift={(3.72,1.35)},x=.60cm,y=.60cm]
  \draw[strand,figred] (-.5,0) circle(1);
  \draw[strand,figblue] (.5,0) circle(1);
  % Retain the opposite over/under crossings of the Hopf link.
  \draw[strand,figblue,overpass] (.5,0) ++(111:1)
    arc[start angle=111,end angle=129,radius=1];
  \draw[strand,figred,overpass] (-.5,0) ++(-69:1)
    arc[start angle=-69,end angle=-51,radius=1];
  \draw[strand,figblue,->] (1.5,0) arc(0:35:1);
  \fill[figblue] (1.5,0) circle(1.7pt);
 \end{scope}
 \node at (3.72,2.30) {(b)};
 \node[figred] at (3.10,.56) {$C_m$};
 \node[figblue] at (4.34,.56) {$c_q$};
 \node at (3.72,.18) {$|\Lk|=1$};
 \begin{scope}[shift={(6.45,1.35)},x=.60cm,y=.60cm]
  \draw[strand,figblue,densely dashed] (.4,0)
    arc[start angle=180,end angle=360,x radius=.6,y radius=1.05];
  \fill[figred!10] (0,0) ellipse(1.3 and .48);
  \draw[strand,figred] (0,0) ellipse(1.3 and .48);
  \draw[strand,figblue] (1.6,0)
    arc[start angle=0,end angle=180,x radius=.6,y radius=1.05];
  \draw[strand,figblue,->] (1.6,0)
    arc[start angle=0,end angle=40,x radius=.6,y radius=1.05];
  \fill[figgray] (.4,0) circle(1.7pt);
  \node[figred,inner sep=.5pt] at (-.7,0) {$D_m$};
 \end{scope}
 \node at (6.45,2.30) {(c)};
 \node[figblue,inner sep=0pt] at (7.37,1.96) {$c_q$};
 \node[figred] at (6.45,.18) {$C_m=\partial D_m$};
\end{tikzpicture}%
}
\caption{Particle--loop braiding. The trajectory $c_q$ of charge $q$ (blue) and the loop $C_m$ carrying $m$ flux quanta (red) are (a) unlinked or (b) Hopf linked. (c) Counting signed crossings (gray) of the disk $D_m$ gives $\Lk$. The dashed arc lies behind the disk. For a unit charge and unit flux in the $\ZZ_2$ toric code, (b) gives a minus sign relative to (a).}
\label{fig:particle-loop-linking}
\end{figure}

This minus sign follows from the anticommutation of two Pauli operators on one spin. Moving a charge around a closed path applies $Z$ to each edge along it, whereas creating the flux loop applies $X$ to each edge pierced by an open membrane. A path linked once with the loop crosses this membrane an odd number of times, and each intersection contributes one minus sign from $ZX=-XZ$. Deforming the path can create or remove intersections only in pairs, so the parity stays fixed as long as the path avoids the flux loop (Fig.~\ref{fig:particle-loop-linking}).

A moving charge also accumulates a dynamical phase, so extracting the statistical phase requires moving the charge adiabatically, keeping the charge and loop much farther apart than the bulk correlation length, and subtracting the dynamical phases of the two runs. A local change in coupling may shift the charge gap or the loop tension, but the minus sign persists throughout the gapped phase. In a $\ZZ_N$ theory, a unit charge can probe the flux of a loop, and a unit flux loop can probe the charge of a particle.

In four-dimensional spacetime $M_4$, follow a charge $q$ from creation to annihilation, then follow the trajectory of $-q$ backward to close the world line $\gamma$. A flux loop that nucleates, expands, and shrinks to a point sweeps out a closed world sheet $\Sigma$. In the effective field theory, the corresponding Wilson line $W_q$ integrates a one-form gauge field $A$ along $\gamma$, while the Wilson surface $V_m$ integrates a two-form field $B$ over $\Sigma$. The simplest theory of these compact fields is untwisted $BF$ theory, with a single coupling $B\wedge\dd A$. Its action and Wilson operators are~\cite{bgHorowitz1989BF,bgBlauThompson1991AntisymmetricTensor,bgKapustinSeiberg2014Coupling}
\begin{equation}
\begin{gathered}
 S_{BF}=\frac{N}{2\pi}\int_{M_4}B\wedge\dd A,\\
 W_q(\gamma)=\ee^{\ii q\oint_\gamma A},\qquad
 V_m(\Sigma)=\ee^{\ii m\int_\Sigma B}.
\end{gathered}
\label{eq:bf}
\end{equation}
Here $q$ and $m$ are integers giving the charge and flux in elementary units. Let $\chi$ and $\Lambda$ be the zero-form and one-form gauge parameters. On an open path the integral of $\dd\chi$ equals the difference between the values of $\chi$ at the two endpoints, and on a closed path this difference vanishes, so $A\mapsto A+\dd\chi$ leaves $W_q$ invariant. Likewise, $B\mapsto B+\dd\Lambda$ produces a boundary integral; it vanishes because the world sheet of the flux loop is closed, so $V_m$ is gauge invariant.

We prescribe both trajectories in the path integral by letting the three-form source $J_A$ represent the world line of the charge and the two-form source $J_B$ represent the world sheet of the flux loop, with $\int A\wedge J_A=q\oint_\gamma A$ and $\int B\wedge J_B=m\int_\Sigma B$. The partition function with sources is $Z[J_A,J_B]=\int\mathcal DA\,\mathcal DB\,\ee^{\ii S_{BF}+\ii\int(A\wedge J_A+B\wedge J_B)}$. To find the constraint that the flux loop imposes on $A$, we first integrate over $B$. Write $J_B=mJ_2(\Sigma)$, where $J_2(\Sigma)$ is concentrated on the world sheet and satisfies $\int_{M_4}b\wedge J_2(\Sigma)=\int_\Sigma b$ for any two-form $b$. Since both the $BF$ coupling and the flux source are linear in $B$, integrating over it imposes
\begin{equation}
 \frac{N}{2\pi}\dd A+mJ_2(\Sigma)=0 .
 \label{eq:bf-source}
\end{equation}
Equation~\eqref{eq:bf-source} localizes the field strength of $A$ on $\Sigma$. For an oriented surface $D$ bounded by $\gamma$, Stokes' theorem gives $\oint_\gamma A=\int_D\dd A$, so each positive intersection of $D$ and $\Sigma$ contributes $-2\pi m/N$ and each negative intersection contributes the opposite flux; for a local braid, their signed sum is the linking number $\Lk(\gamma,\Sigma)$. In a trivial global flux background, dividing the joint amplitude by the product of the two single-insertion amplitudes gives the braiding phase~\cite{bgHorowitzSrednicki1990Linking,bgPutrovWangYau2017LinkInvariants},
\begin{equation}
 \frac{\avg{W_q(\gamma)V_m(\Sigma)}}
 {\avg{W_q(\gamma)}\avg{V_m(\Sigma)}}
 =\exp\!\left[-\frac{2\pi\ii qm}{N}\Lk(\gamma,\Sigma)\right].
 \label{eq:pl}
\end{equation}
For $q=m=1$ in the $\ZZ_2$ model, a single linking gives $-1$, the sign we found from Pauli anticommutation. For arbitrary $N$, a unit charge winding around the loop measures $m\bmod N$. Conversely, sweeping a unit flux loop over a closed surface enclosing the charge measures $q\bmod N$.

The elementary flux can be understood from charge condensation: a Cooper pair carries charge $2e$, and an elementary superconducting vortex carries flux $h/(2e)$. The same flux quantum appears in the $BF$ description of a gapped superconductor~\cite{HanssonOganesyanSondhi2004}. More generally, condensation of a boson with $N$ units of $U(1)$ gauge charge leaves a $\ZZ_N$ gauge group~\cite{KraussWilczek1989}. The phase stiffness drives $\dd\vartheta-NA$ to zero far from a vortex core, and since $\vartheta$ winds by $2\pi$ around a unit vortex, $\oint A=2\pi/N$. In three spatial dimensions, the vortex line can close into a loop, and a unit charge winding around it acquires a statistical angle of magnitude $2\pi/N$. Because the condensate can absorb $N$ units of charge, charges differing by $N$ are topologically equivalent.

The condensate picture also yields the $BF$ action~\cite{HanssonOganesyanSondhi2004}. Denote the phase stiffness by $\rho_s$ and introduce an auxiliary one-form $j$ for the boson current; the phase part of the Euclidean action then becomes
\begin{equation}
 S_E=\int\left[
 \frac{1}{2\rho_s}j\wedge\star j
 +\ii j\wedge\star(\dd\vartheta-NA)\right]+\cdots .
 \label{eq:higgs-current}
\end{equation}
Integrating out the smooth part of $\vartheta$ gives current conservation, $\dd\star j=0$, where $\star$ is the Hodge dual. The local solution is $\star j=\dd B/(2\pi)$, so the two-form $B$ gives a dual description of the conserved current~\cite{YeGu2015Vortex}. Substituting this solution into Eq.~\eqref{eq:higgs-current}, integrating by parts the term containing $A$, and continuing back to real time give the $BF$ term in Eq.~\eqref{eq:bf}. Reversing the sign of $B$ and its flux labels reverses the sign of the term. Compactness makes $\oint A$ and $\int B$ angles modulo $2\pi$, and single-valuedness of $\exp(\ii S_{BF})$ under large gauge transformations requires $N$ to be an integer. The remaining gradient terms affect the penetration depth and vortex tension, while at long wavelengths the braiding phase depends only on charge, flux, and linking number.

Particle--loop braiding also determines the topological GSD on $T^3$. With periodic boundary conditions imposed in all three spatial directions, create a charge pair, take the positive unit charge around the noncontractible $x$ cycle $C_x$, and annihilate the pair; this operation defines the Wilson line $U_x=\exp(\ii\alpha_x)$, where $\alpha_x=\oint_{C_x}A$. A second operation sweeps a unit flux loop over the entire $yz$ two-torus and annihilates it, defining the Wilson surface $V_x=\exp(\ii\beta_x)$, where $\beta_x=\int_{T^2_{yz}}B$. Both processes end without local excitations, so $U_x,V_x$ act within the ground-state space. Substituting these modes into Eq.~\eqref{eq:bf} and quantizing them canonically, we obtain
\begin{equation}
 S_0^{(x)}=\frac{N}{2\pi}\int\dd t\,\beta_x\dot\alpha_x,
 \qquad
 U_xV_x=\ee^{-2\pi\ii/N}V_xU_x .
 \label{eq:bf-zero}
\end{equation}
The path $C_x$ intersects the $yz$ two-torus once, so exchanging the order of these operations gives the phase of one particle--loop braid in Eq.~\eqref{eq:pl}.

Choose a ground state satisfying $U_x\ket\psi=u\ket\psi$. In this state, a unit charge winding around $C_x$ acquires the phase factor $u$. If we first apply $V_x$, Eq.~\eqref{eq:bf-zero} gives $U_x(V_x\ket\psi)=\omega u(V_x\ket\psi)$, with $\omega=\exp(-2\pi\ii/N)$, so the winding phase in the new ground state $V_x\ket\psi$ is $\omega u$. Within the ground-state space, $U_x^N=V_x^N=\one$. Repeated application of $V_x$ generates $N$ orthogonal states with eigenvalues $u,\omega u,\ldots,\omega^{N-1}u$, returning to the original state after the $N$th step. The orthogonal states differ in their holonomy around a noncontractible cycle, and none contains a local flux-loop excitation.

The three Wilson lines $U_x,U_y,U_z$ commute, so we can choose a common eigenbasis. Since the $yz$ two-torus intersects only the fundamental $x$ cycle, $V_x$ changes only the eigenvalue of $U_x$, and the same holds for the other two directions. In untwisted $\ZZ_N$ gauge theory, lattice gauge configurations satisfying the local zero-flux constraints are completely specified, up to local gauge transformations, by these three holonomies. A gauge-invariant superposition of the configurations in each equivalence class gives one ground-state basis vector, and each of the three holonomies can independently take $N$ values. The ground-state degeneracy is therefore $\dim\mathcal H(T^3)=N^3$~\cite{HanssonOganesyanSondhi2004,bgKapustinSeiberg2014Coupling}.
Any ground state is a linear combination of these basis vectors.

On a general closed connected three-manifold $Y$, the topology of the space again constrains the winding phases that label the ground states. The phase factor $u(\gamma)$ acquired by a unit charge winding around $\gamma$ is an $N$th root of unity. Winding first around $\gamma_1$ and then around $\gamma_2$ multiplies their phases, $u(\gamma_1\circ\gamma_2)=u(\gamma_1)u(\gamma_2)$, and if the combined path can contract to a point, the absence of local flux requires this product to be one. Each phase assignment satisfying these closed-path relations specifies a flat $\ZZ_N$ gauge configuration up to gauge equivalence and labels one ground-state basis vector in this untwisted theory. Mathematically these assignments form the first cohomology group $H^1(Y,\ZZ_N)$, giving $\dim\mathcal H(Y)=|H^1(Y,\ZZ_N)|$, where the vertical bars denote the order of this finite group. For example, in the lens space $L(k,1)$ every closed path can be deformed into a number of windings around a single loop $c$. Since $k$ windings contract to a point, the phase factor for one winding must satisfy both $u^N=1$ and $u^k=1$. The number of common solutions, $\gcd(k,N)$, is the GSD on this space~\cite{Wen2017CocycleModels}.

Equation~\eqref{eq:bf} describes one elementary charge and one elementary flux loop; to include several species, we can promote $N$ to a matrix $K$, as in multicomponent Abelian Chern--Simons theory. Let the column vectors $A$ and $B$ collect $r$ compact one-forms and $r$ compact two-forms. The entry $K_{IJ}$ couples $B^I$ to $\dd A^J$. Large gauge invariance requires integer entries, and we take $\det K\ne0$. For integer charge and flux vectors $e,m$, the action and the statistical angle for one winding in the orientation of Eq.~\eqref{eq:pl} are~\cite{YeHughesMaciejkoFradkin2016}
\begin{equation}
 S_K=\frac{1}{2\pi}\int B^{\mathsf T}K\dd A,\qquad
 \Theta(e,m)=-2\pi e^{\mathsf T}K^{-1}m .
 \label{eq:bfmatrix}
\end{equation}
We can change the bases of the one-forms and two-forms independently, so $K$ need not be symmetric: setting $B=UB^\prime$ and $A=VA^\prime$ gives $U^{\mathsf T}KV$. We can always choose $U,V\in GL(r,\ZZ)$ (integer matrices of determinant $\pm1$) to put $K$ in Smith normal form~\cite{LiBF2026}. Each diagonal entry gives the order of a cyclic factor in an independent $BF$ theory. In Abelian Chern--Simons theory the same $W\in GL(r,\ZZ)$ acts on both sets of indices, so $W^{\mathsf T}K_{\rm CS}W$ cannot in general be made diagonal.

Braiding phases also identify equivalent charge types. Shifting $e$ by $K^{\mathsf T}n$ for any integer vector $n$ changes every winding angle by an integer multiple of $2\pi$, and similarly $m$ and $m+Kn$ have identical winding phases for all charges. The charge and flux types are therefore labeled by $\ZZ^r/K^{\mathsf T}\ZZ^r$ and $\ZZ^r/K\ZZ^r$, respectively, each quotient having $|\det K|$ elements. Specifying the winding phases independently along the three cycles of $T^3$ then gives $|\det K|^3$ ground states.

Compare $K=\left(\begin{smallmatrix}2&1\\0&2\end{smallmatrix}\right)$ with $K=\mathrm{diag}(2,2)$; both give $4^3$ ground states on $T^3$. For the first matrix, take $e=(1,0)^{\mathsf T}$ and $m=(0,1)^{\mathsf T}$, so $e^{\mathsf T}K^{-1}m=(K^{-1})_{12}=-1/4$. Equation~\eqref{eq:bfmatrix} then gives a phase factor of $\ii$ for one winding and unity after four windings in the same direction, in agreement with the Smith factors $1,4$ for $\ZZ_4$. The diagonal matrix describes $\ZZ_2\times\ZZ_2$, for which every winding gives $\pm1$. A suitable charge--flux winding thus distinguishes these theories with equal ground-state degeneracy.

\subsection{Three-loop braiding, Borromean-Rings braiding, and compatibility of topological couplings}

\begin{figure}[!htbp]
\centering\compactdiagram{%
\begin{tikzpicture}[x=1cm,y=1cm,>=Stealth,
 font=\fontsize{8.5}{10}\selectfont,line cap=round,line join=round,
 strand/.style={line width=.85pt},
 overpass/.style={preaction={draw=white,line width=3pt,line cap=butt}}]
 \path[use as bounding box] (0,0) rectangle (7.65,2.65);
 \node at (1.70,2.45) {(a)};
 \begin{scope}[shift={(1.65,1.24)},x=.62cm,y=.62cm]
  % Each meridian has one over- and one under-crossing with C_0.
  \draw[strand,figgray] (0,.65) ellipse (2.3 and .7);
  \draw[strand,figblue,overpass] (-.7,-.05) ellipse (.35 and .9);
  \draw[strand,figred,overpass] (.7,-.05) ellipse (.35 and .9);
  \draw[strand,figgray,overpass] (0,.65) ++(258:2.3 and .7)
    arc[start angle=258,end angle=265,x radius=2.3,y radius=.7];
  \draw[strand,figgray,overpass] (0,.65) ++(294:2.3 and .7)
    arc[start angle=294,end angle=301,x radius=2.3,y radius=.7];
 \end{scope}
 \node[figgray,inner sep=1pt] at (3.25,1.78) {$C_0$};
 \node[figblue] at (1.02,.52) {$C_1$};
 \node[figred] at (2.28,.52) {$C_2$};
 \node at (5.66,2.45) {(b)};
 \begin{scope}[shift={(5.48,1.13)},x=.66cm,y=.66cm]
  \draw[strand,figgray] (.25,.55) ellipse (2.15 and 1.0);
  \tikzset{piercing path/.style={figblue,line width=.65pt,densely dashed,
    postaction={decorate},decoration={markings,
      mark=at position .25 with {\arrow{Stealth[length=1.4mm,width=1mm]}},
      mark=at position .75 with {\arrow{Stealth[length=1.4mm,width=1mm]}}}}}
  % Increasing angle: inner counterclockwise. Decreasing: outer clockwise.
  \draw[piercing path] (-.4,.4)
    arc[start angle=180,end angle=540,x radius=.9,y radius=.38];
  \draw[piercing path] (-.4,-1.1)
    arc[start angle=180,end angle=-180,x radius=.9,y radius=.38];
  \node[figblue,fill=white,inner sep=.2pt] at (-.4,.4) {$\odot$};
  \node[figblue,fill=white,inner sep=.2pt] at (-.4,-1.1) {$\otimes$};
  \node[figred,fill=white,inner sep=.2pt] at (.5,.4) {$\odot$};
  \node[figred,fill=white,inner sep=.2pt] at (.5,-1.1) {$\otimes$};
 \end{scope}
 \node[figgray,inner sep=1pt] at (7.20,1.83) {$C_0$};
 \node[figblue,inner sep=1pt] at (5.216,1.89) {$C_1$};
 \node[figred,inner sep=1pt] at (5.810,1.89) {$C_2$};
\end{tikzpicture}%
}
\caption{Three-loop braiding~\cite{WangLevin2014}. (a) $C_1$ and $C_2$ each link the base loop $C_0$ once. Only $C_1$ moves, shrinking to pass through $C_2$ and expanding to return around it. (b) Top view. The loops pierce the plane of $C_0$ toward ($\odot$) or away from ($\otimes$) the viewer. The blue points follow the dashed paths counterclockwise around the red points inside $C_0$ and clockwise outside.}
\label{fig:three-loop-braiding}
\end{figure}
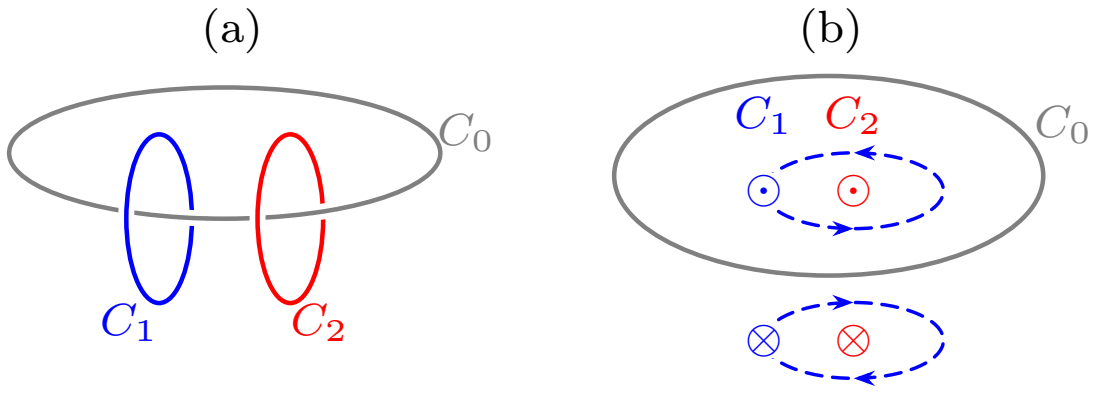

Consider the three-loop braiding process proposed by Wang and Levin~\cite{WangLevin2014}. Of the three flux loops shown in Fig.~\ref{fig:three-loop-braiding}(a), the blue loop $C_1$ and the red loop $C_2$ each link once with the base loop $C_0$. Holding $C_0$ and $C_2$ fixed, move $C_1$ to the right and shrink it until it can pass through the hole of $C_2$. On the far side, expand $C_1$ so that it can pass back over $C_2$ on the return trip, and finally restore its original position and size. Throughout this motion the loops stay disjoint and their links to the base loop persist.

Viewed from above the plane of $C_0$, each colored loop cuts the plane twice, once inside $C_0$ and once outside [Fig.~\ref{fig:three-loop-braiding}(b)]. As the blue loop shrinks on its outward trip, its two punctures approach one another: the inner blue puncture passes below its red partner and the outer blue puncture above its partner; on the return trip, the enlarged blue loop takes the two punctures back on the opposite sides. In one braid of $C_1$, the inner blue puncture winds counterclockwise and the outer one clockwise. Comparing the phase with and without base flux isolates the contribution of the base loop. Three-loop statistics can distinguish three-dimensional topological orders with identical charge and flux types and identical particle--loop statistics~\cite{WangLevin2014,WangLevin2015Invariants}. In spacetime, the three-loop braiding phase is related to the triple linking of the world sheets~\cite{bgJiangMesarosRan2014TripleLinking}.

Let the base loop $C_0$ carry flux of the first factor $\ZZ_{N_1}$ and both $C_1,C_2$ carry flux of the second factor $\ZZ_{N_2}$. The untwisted $\ZZ_{N_1}\times\ZZ_{N_2}$ theory has two independent $BF$ terms in its action, $S_0=\sum_{I=1}^2\tfrac{N_I}{2\pi}\int B^I\wedge\dd A^I$. The path integral factorizes into two independent contributions. Inserting type-1 flux changes only the first, which cancels in the ratio of the braiding and reference amplitudes for the type-2 loops. For the type-2 loops to detect the base flux, we can couple $A^1$ to $A^2$ in $S_0$, giving a twisted $BF$ theory~\cite{YeGu2016,WangWen2015}. Consider the term
\begin{equation}
 S_{\rm tw}=\frac{q}{(2\pi)^2}
 \int_{M_4}A^1\wedge A^2\wedge\dd A^2 .
 \label{eq:aada}
\end{equation}
Gauge invariance requires $q=kN_1N_2/N_{12}$, where $N_{12}=\gcd(N_1,N_2)$ and $k\in\ZZ_{N_{12}}$~\cite{YeGu2016,ZhangYe2021}, and the term modifies the gauge transformations of the two-form fields so that the full amplitude remains invariant. Different values of $q$ can give identical particle--loop statistics while yielding different three-loop statistics~\cite{bgWangChengWangGu2019LoopBraiding}.

\begin{figure}[!htbp]
\centering\compactdiagram{%
\begin{tikzpicture}[x=1cm,y=1cm,>=Stealth,font=\fontsize{8.5}{10}\selectfont,
 line cap=round,line join=round]

 \node at (1.55,2.14) {$\displaystyle\phi_1=\oint_{S_y^1}A^1$};
 \begin{scope}[shift={(.48,.20)},x=.67cm,y=.67cm]
  \draw[gray] (0,1.3) ellipse (.34 and .9);
  \draw[gray] (3.4,1.3) ellipse (.34 and .9);
  \draw[gray] (0,.4)--(3.4,.4);
  \draw[gray] (0,2.2)--(3.4,2.2);
  \draw[figblue,line width=.9pt] (1,1.3) ellipse (.34 and .9);
  \draw[figred,line width=.9pt] (2.4,1.3) ellipse (.34 and .9);
  \draw[->,gray] (-.6,1.1) arc (190:90:.52 and .9);
  \node[left,inner sep=1pt] at (-.65,1.35) {$y$};
  \node[figblue] at (1,-.05) {$C_1$};
  \node[figred] at (2.4,-.05) {$C_2$};
 \end{scope}
 \draw[->,line width=.7pt] (3.18,1.07)--(4.19,1.07);
 \node[align=center] at (3.69,1.60) {$S_y^1$};
 \draw[gray,rounded corners] (4.52,.40) rectangle (7.40,1.78);
 \coordinate (fixed) at (6.00,1.07);
 \coordinate (moving) at (5.10,1.07);
 \draw[figblue,line width=.9pt,postaction={decorate},
   decoration={markings,mark=at position .28 with {\arrow{Stealth}}}]
   (moving) arc[start angle=180,end angle=540,x radius=.9,y radius=.48];
 \fill[figred] (fixed) circle (2.4pt);
 \draw[figblue,fill=white,line width=.8pt] (moving) circle (2.5pt);
 \node[figblue] at (5.05,.17) {$C_1$};
 \node[figred] at (6.05,.17) {$C_2$};
 \node at (3.78,-.32) {$m_1=0:\ BF\qquad m_1=1:\ BF+\mathrm{CS}$};
\end{tikzpicture}%
}
\caption{Three-loop braiding in the $\ZZ_2\times\ZZ_2$ theory with $A^1 A^2\dd A^2$ coupling $q=2$. Each unit flux loop of the second factor wraps the periodic $y$ direction once, reducing to a point in the $xz$ plane. A base flux $\phi_1=\pi$ induces a Chern--Simons (CS) term, changing the winding factor from $+1$ to $-1$.}
\label{fig:reduction}\end{figure}
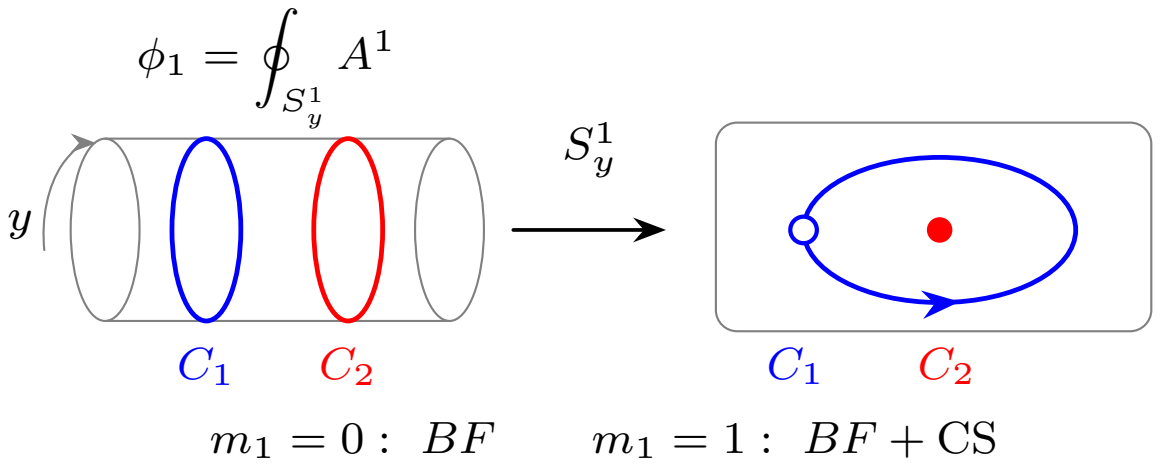

Dimensional reduction lets us calculate this three-loop phase~\cite{WangLevin2014,WangWen2015}. As in Fig.~\ref{fig:reduction}, impose periodic boundary conditions $y\sim y+L_y$ and wind $C_1,C_2$ once around the compact circle $S_y^1$. Removing the $y$ direction turns each loop into a point in the remaining spatial plane, so a single winding of the blue point around the red point represents the braid of the two loops. The integral of $A^1$ around the compact circle retains the base-flux information.

Use coordinates $x^\mu=(t,x,z)$ on the remaining spacetime $M_3$, and retain only field components independent of $y$, namely the Fourier zero modes along that direction. These may still depend on $t,x,z$. With the type-1 base-flux label $m_1$ fixed and the type-2 base flux set to zero, the one-form fields are
\begin{equation}
 \begin{gathered}
 A^1=a^1+\frac{\phi_1}{L_y}\dd y,\qquad A^2=a,\\
 \phi_1=\oint_{S_y^1}A^1=\frac{2\pi m_1}{N_1},\qquad
 \oint_{S_y^1}A^2=0 .
 \end{gathered}
 \label{eq:compact-oneforms}
\end{equation}
Here $a^1,a$ are one-forms on $M_3$. In a region without type-1 flux sources, variation with respect to $B^1$ gives $\dd A^1=0$, so $\phi_1$ cannot vary with $t,x,z$. We keep this base flux fixed throughout the braid while retaining $a^1$ as a dynamical field. Expanding the two-form fields in components, we define their reduced fields ($I=1,2$):
\begin{equation}
 \begin{aligned}
 B^I&=\tfrac12 B^I_{\mu\nu}\dd x^\mu\wedge\dd x^\nu
       +B^I_{y\mu}\dd y\wedge\dd x^\mu,\\
 b^I&=b^I_\mu\dd x^\mu,\qquad
 b^I_\mu=\int_0^{L_y}B^I_{y\mu}\dd y,\qquad b=b^2 .
 \end{aligned}
 \label{eq:compact-twoforms}
\end{equation}

Only the coordinate $y$ is integrated out, and the factor $\dd x^\mu$ remains, so $b^I$ is a one-form. Since $B^I_{y\mu}$ is independent of $y$, the integral gives $b^I_\mu=L_yB^I_{y\mu}$. We orient the four-dimensional integral by $\dd y\wedge\dd t\wedge\dd x\wedge\dd z$ to fix the signs below. Upon substitution, four-forms without $\dd y$ vanish on the three-dimensional $M_3$, and terms containing $\dd\phi_1$ vanish because the base flux is fixed. Thus only the $B^I_{y\mu}$ components contribute to the two $BF$ terms, while only the $y$ component of $A^1$ contributes to the $AAdA$ term:
\begin{equation}
 \begin{aligned}
 \int_{M_4}B^1\wedge\dd A^1
   &=\int_{M_3}b^1\wedge\dd a^1,\\
 \int_{M_4}B^2\wedge\dd A^2
   &=\int_{M_3}b\wedge\dd a,\\
 \int_{M_4}A^1\wedge A^2\wedge\dd A^2
   &=\phi_1\int_{M_3}a\wedge\dd a .
 \end{aligned}
 \label{eq:compact-three-terms}
\end{equation}
The mutual Chern--Simons term $N_1/(2\pi)\int b^1\wedge\dd a^1$ describes the braiding statistics of the two point excitations coupled to $a^1$ and $b^1$, respectively. In the present braid, both particles couple to $b=b^2$. Since the $(a^1,b^1)$ and $(a,b)$ sectors decouple, the first term contributes equally to the braided and reference amplitudes at fixed base flux and cancels in their ratio. The other two terms give
\begin{equation}
 S_{\rm red}=\int_{M_3}
 \left(\frac{N_2}{2\pi}b\wedge\dd a
 +\frac{q m_1}{2\pi N_1}a\wedge\dd a\right).
 \label{eq:reduction}
\end{equation}
Each flux loop winds once around the compact circle $S_y^1$ and becomes a point in the remaining spatial plane. If that point follows a world line $\gamma$, the original loop sweeps out $S_y^1\times\gamma$, and by the definition of $b$, $\int_{S_y^1\times\gamma}B^2=\oint_\gamma b$: the surface coupling to $B^2$ becomes the line coupling of the point particle to $b$. The Chern--Simons term in Eq.~\eqref{eq:reduction} retains the base flux $m_1$, so braiding the two particles in the reduced theory can distinguish different base-flux sectors.
For example, take $N_1=N_2=2$ and $q=2$. With one unit of base flux ($m_1=1$), the Chern--Simons matrix of Eq.~\eqref{eq:reduction} is $K_1=\left(\begin{smallmatrix}2&2\\2&0\end{smallmatrix}\right)$ in the $(a,b)$ basis. The inverse matrix has $(K_1^{-1})_{22}=-1/2$. A unit flux loop winding around the compact direction becomes a point coupled to $b$. In Fig.~\ref{fig:reduction} the blue point makes one full winding about the red point, giving $\exp[-2\pi\ii(K_1^{-1})_{22}]=-1$; removing the base flux sets the upper left entry of $K$ to zero and hence also the lower right entry of $K^{-1}$, so the same winding then gives $+1$. The full three-loop braid therefore has relative phase $-1$ and statistical angle $\pi\bmod 2\pi$. On a three-torus, fixing the flux along $y$ and applying a modular transformation to the remaining two-torus reveals the loop statistics in that ground-state sector. In twisted lattice gauge models these matrices follow from $SL(3,\ZZ)$ transformations on the three-torus~\cite{WangWen2015,WanWangHe2015}. In the effective field theory, we can quantize the coupled $BF$ fields to obtain the ground-state modular matrices from the Wilson line and surface algebra on the three-torus~\cite{TiwariChenRyu2017}.

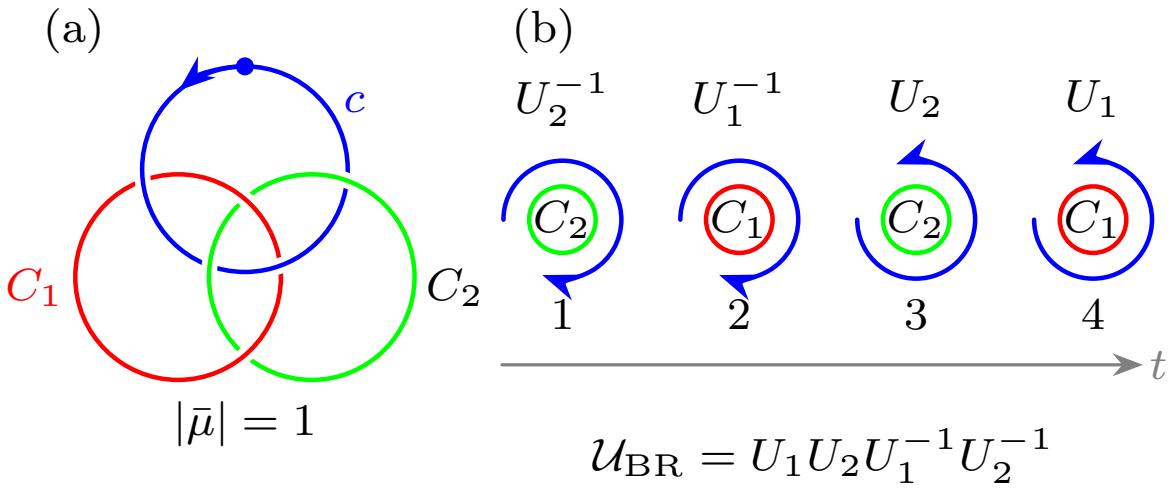
\begin{figure}[!htbp]
\centering\compactdiagram{%
\begin{tikzpicture}[x=1cm,y=1cm,font=\fontsize{8.5}{10}\selectfont,
 >=Stealth,line cap=round,line join=round,
 strand/.style={line width=.85pt},
 overpass/.style={preaction={draw=white,line width=3pt,line cap=butt}}]

 \node[anchor=west] at (0,2.43) {(a)};
 \begin{scope}[shift={(1.45,.80)},x=.68cm,y=.68cm]
  \draw[strand,figred] (-.65,0) circle(1);
  \draw[strand,figgreen] (.65,0) circle(1);
  \draw[strand,figblue] (0,1.05) circle(1);
  \draw[strand,figred,overpass] (-.65,0) ++(-57.45840:1) arc[start angle=-57.45840,end angle=-41.45840,radius=1];
  \draw[strand,figred,overpass] (-.65,0) ++(41.45840:1) arc[start angle=41.45840,end angle=57.45840,radius=1];
  \draw[strand,figgreen,overpass] (.65,0) ++(61.88996:1) arc[start angle=61.88996,end angle=77.88996,radius=1];
  \draw[strand,figgreen,overpass] (.65,0) ++(165.62900:1) arc[start angle=165.62900,end angle=181.62900,radius=1];
  \draw[strand,figblue,overpass] (0,1.05) ++(-181.62900:1) arc[start angle=-181.62900,end angle=-165.62900,radius=1];
  \draw[strand,figblue,overpass] (0,1.05) ++(-77.88996:1) arc[start angle=-77.88996,end angle=-61.88996,radius=1];
  \node[figred,left,inner sep=1pt] at (-1.7,-.1) {$C_1$};
  \node[black,right,inner sep=1pt] at (1.7,-.1) {$C_2$};
  \node[figblue,right,inner sep=1pt] at (.9,1.7) {$c$};
  \draw[strand,figblue,->] (0,2.05) arc[start angle=90,end angle=130,radius=1];
  \fill[figblue] (0,2.05) circle(1.7pt);
 \end{scope}
 \node at (1.45,-.17) {$|\bar\mu|=1$};
 \node[anchor=west] at (3.10,2.43) {(b)};
 \foreach \x/\lab/\col/\n/\op in {3.55/C_2/figgreen/1/{U_2^{-1}},4.72/C_1/figred/2/{U_1^{-1}},5.89/C_2/figgreen/3/{U_2},7.06/C_1/figred/4/{U_1}}{
  \draw[strand,\col] (\x,1.18) circle(.22);
  \node[black,inner sep=0pt] at (\x,1.18) {$\lab$};
  \node at (\x,.55) {\n};
  \node at (\x,1.98) {$\op$};
 }
 \draw[strand,figblue,->] (3.16,1.18) arc[start angle=180,end angle=-110,radius=.39];
 \draw[strand,figblue,->] (4.33,1.18) arc[start angle=180,end angle=-110,radius=.39];
 \draw[strand,figblue,->] (5.50,1.18) arc[start angle=180,end angle=470,radius=.39];
 \draw[strand,figblue,->] (6.67,1.18) arc[start angle=180,end angle=470,radius=.39];
 \draw[figgray,->,line width=.6pt] (3.15,.22)--(7.39,.22) node[right,inner sep=1pt] {$t$};
 \node at (5.28,-.38) {$\mathcal U_{\rm BR}=U_1U_2U_1^{-1}U_2^{-1}$};
\end{tikzpicture}%
}
\caption{Borromean-Rings braiding~\cite{Chan2018}. (a) The stationary flux loops $C_1,C_2$ and the particle path $c$ have zero pairwise linking numbers but a Milnor triple linking number $|\bar\mu|=1$. (b) Positive and negative windings around $C_i$ act on the internal state as $U_i$ and $U_i^{-1}$, respectively. Time runs from left to right. In the product below, the rightmost operator acts first.}
\label{fig:borromean-braiding}\end{figure}

Figure~\ref{fig:borromean-braiding} shows Borromean-Rings braiding of a point particle and two flux loops~\cite{Chan2018}. Two stationary flux loops $C_1,C_2$ are unlinked, and a particle winds once in each direction around each loop. If either loop is removed, the particle path can be separated from the other; if both loops are present, the path cannot contract to a point without crossing one of them. The particle path and the two loops form a Borromean link with all three pairwise linking numbers zero, and their triple linking can give the particle a nontrivial statistical phase.

Choose a common base point for the two paths. Let $U_i$ be the operator acting on the particle's internal state as the particle winds once around $C_i$ in the positive direction. The reverse winding acts by $U_i^{-1}$. The four successive windings in the figure give
\begin{equation}
 \mathcal U_{\rm BR}=U_1U_2U_1^{-1}U_2^{-1}.
 \label{eq:borromean-commutator}
\end{equation}
If $U_1$ and $U_2$ are Aharonov--Bohm phases, each cancels against its inverse and the full process gives unity; if instead the two windings act on the internal state by noncommuting matrices, their order matters. In the lattice example of Sec.~\ref{sec:micro} the two matrices anticommute, giving $-1$ for this path of zero net winding around each loop.

In the effective field theory, the process involves three sets of fields: the flux loops of the first two sectors braid with a particle of the third. The simplest action realizing this braid is~\cite{Chan2018}
\begin{equation}
\begin{gathered}
 S=\int_{M_4}\left[
 \sum_{I=1}^3\frac{N_I}{2\pi}B^I\wedge\dd A^I
 +\kappa A^1\wedge A^2\wedge B^3\right],\\
 \kappa=\frac{pN_1N_2N_3}{(2\pi)^2N_{123}}.
\end{gathered}
\label{eq:aab-new}
\end{equation}
Here $N_{123}=\gcd(N_1,N_2,N_3)$ and $p$ is defined modulo $N_{123}$. The $AAB$ term couples the gauge transformations of different sectors. Let $\chi^I$ and $\Lambda^I$ be zero-form and one-form gauge parameters, and set $c_I=2\pi\kappa/N_I$. The finite gauge transformations are~\cite{Chan2018,ZhangSymmetry2026}
\begin{equation}
\begin{aligned}
 A^i&\mapsto A^i+\dd\chi^i,\qquad i=1,2,\\
 B^3&\mapsto B^3+\dd\Lambda^3,\\
 A^3&\mapsto A^3+\dd\chi^3-c_3(\chi^1 A^2-\chi^2 A^1)\\
 &\quad-\frac{c_3}{2}(\chi^1\dd\chi^2-\chi^2\dd\chi^1).
\end{aligned}
\label{eq:aab-gauge-a}
\end{equation}
The remaining fields $B^1$ and $B^2$ transform as
\begin{equation}
\begin{aligned}
 B^1&\mapsto B^1+\dd\Lambda^1\\
 &\quad-c_1(\chi^2B^3-A^2\wedge\Lambda^3+\chi^2\dd\Lambda^3),\\
 B^2&\mapsto B^2+\dd\Lambda^2\\
 &\quad+c_2(\chi^1B^3-A^1\wedge\Lambda^3+\chi^1\dd\Lambda^3).
\end{aligned}
\label{eq:aab-gauge-b}
\end{equation}
These additional terms cancel the gauge variations of the $BF$ and $AAB$ terms up to a boundary term, and together with the quantization of $\kappa$ they ensure that $\exp(\ii S)$ is gauge invariant on closed spacetime. Since the transformations of $A^3,B^1,B^2$ involve other gauge fields, the Wilson operators that couple to them need compensating terms, as seen in the line and surface operators of Sec.~\ref{sec:fusion-processes} and in the auxiliary-system construction of the line in Sec.~\ref{sec:aux-line}.

The type-3 particle couples to the two flux loops through $A^3$: varying $B^3$ gives $\dd A^3=-(2\pi\kappa/N_3)A^1\wedge A^2$. Each loop supplies one of the two fluxes on the right-hand side, so this contribution to the braiding phase requires both loops. For a particle of unit charge and two loops carrying one unit of flux each, the correlation function of gauge-invariant Wilson operators gives the braiding phase; when every pair of components has zero linking number, the result is~\cite{Chan2018}
\begin{equation}
 \ee^{\ii\theta_{\rm BR}}=\exp\!\left(\frac{2\pi\ii p}{N_{123}}\bar\mu\right).
 \label{eq:br-new}
\end{equation}
Here $\bar\mu$ is Milnor's triple linking number~\cite{bgMilnor1954LinkGroups}. The elementary process in Fig.~\ref{fig:borromean-braiding} has $\bar\mu=\pm1$ depending on orientation, and for $N_{123}=2$ and $p=1$ the result is a braiding phase factor of $-1$.

We also investigated when nontrivial three-loop and BR braiding statistics can coexist~\cite{ZhangYe2021}. In Eq.~\eqref{eq:aab-new} the fluxes of the first two sectors are specified by line integrals of $A^1,A^2$, while the twist involves the surface integral of $B^3$ in the third sector. A nontrivial $A^1A^2B^3$ term admits an additional $A^1A^2\dd A^2$ or $A^2A^1\dd A^1$ term, allowing three-loop statistics among the first two flux species. Retaining the original discrete flux quantization and periodic identifications in all three sectors then requires an $A^1A^2\dd A^3$ coupling to belong to the trivial equivalence class. Nontrivial BR braiding statistics thus restrict which flux species can participate in three-loop braiding, and gauge invariance gives concrete conditions for testing whether several braiding statistics can arise in the same phase.

In two dimensions, a trivial paramagnet and a nontrivial SPT phase can share the same global Ising ($\ZZ_2$) symmetry; gauging that symmetry distinguishes the two phases through the braiding statistics of their $\pi$ fluxes~\cite{bgLevinGu2012BraidingSPT}. In three dimensions, three-loop statistics also probe symmetry actions on loops: replacing the base flux by an external symmetry flux and comparing the braiding before and after insertion detects certain forms of symmetry fractionalization~\cite{bgChenHermele2016ThreeDSET}. We used discrete gauge field theories of three-dimensional SET orders to study how global symmetry acts on charges and loops and whether that action can occur in a stand-alone three-dimensional system~\cite{Ning2016,Ning2022,YeAnomaly2018}. In some twisted theories the point charges satisfy the usual conditions for symmetry fractionalization, but promoting the background field for the global symmetry to a dynamical gauge field gives an action that fails to be gauge invariant. This obstruction signals a three-dimensional SET anomaly~\cite{YeAnomaly2018}. For three-dimensional bosonic SPT phases with finite Abelian unitary symmetry and a gapped surface of Abelian anyons whose types are fixed by symmetry, bulk--boundary relations connect braiding in the gauged bulk to surface anyon data~\cite{WangLinLevin2016}.

In Dijkgraaf--Witten theory~\cite{bgDijkgraafWitten1990} the lattice edges carry finite-group elements, and each spacetime four-simplex receives a local phase. These phases form a group 4-cocycle, ensuring invariance of the total amplitude under retriangulation~\cite{WanWangHe2015}. Different cohomology classes can realize different three-loop statistics for the same group~\cite{WangLevin2014,WangWen2015}. For the $A^1A^2B^3$ example, Ref.~\cite{HuangMicro2025} gives a lattice realization with non-Abelian group elements on the edges, and multiplying the charge winding matrices in their physical order directly yields the phase in Eq.~\eqref{eq:borromean-commutator}.

\subsection{Multicomponent \texorpdfstring{$BB$}{BB} couplings and emergent fermions}

A three-dimensional spin system built from bosonic degrees of freedom can support point excitations whose exchange changes the sign of the many-body wave function. This fermionic sign follows from the algebra of local hopping operators~\cite{bgLevinWen2003Fermions}. The classification of three-dimensional bosonic topological orders distinguishes phases with only bosonic point excitations from those with emergent fermions~\cite{bgLanKongWen2018BosonicTOI,bgLanWen2019BosonicTOII}. In a multicomponent $BB$ theory the field equations with particle and string sources give the exchange phase of a general charge vector; for a single component they also give the smallest deconfined charge~\cite{bgWangChengWangGu2019LoopBraiding}. A similar deconfinement mechanism arises in projective constructions of higher-dimensional topological orders~\cite{YeWen2014,YeHughesMaciejkoFradkin2016,YeChengFradkin2017}. We use gauge-invariant Wilson operators to determine which charges are deconfined, extract their exchange statistics from the expectation values of framed operators, and discuss which braiding processes can coexist with emergent fermions~\cite{ZhangFermion2023}.

In four spacetime dimensions, the $BF$ action can include a $B\wedge B$ term~\cite{bgHorowitz1989BF}. In certain three-dimensional lattice models, point excitations are confined in the bulk and the surface supports anyons~\cite{WalkerWang2012TQFT}; a field theory with a $B\wedge B$ term describes both properties~\cite{vonKeyserlingkBurnellSimon2013SurfaceAnyons,vonKeyserlingkBurnell2015Axion}. A $B\wedge B$ term also arises from vortex-line condensation in a field theory of bosonic topological insulators~\cite{YeGu2015Vortex}. We first examine deconfinement in a single-component theory~\cite{bgKapustinSeiberg2014Coupling,DelcampTiwari2019}: a pair of opposite charges is deconfined if the energy required to separate them stays finite at large separation. Consider the action

\begin{equation}
 S_{BB}=\frac{N}{2\pi}\int B\wedge\dd A+
         \frac{K}{4\pi}\int B\wedge B,\qquad K=Nk .
 \label{eq:bb}
\end{equation}

Here $k$ is an integer and $K$ is even for a bosonic theory defined without a spin structure. With a one-form parameter $V$ and a scalar parameter $\chi$, the gauge transformations are $B\mapsto B+\dd V$ and $A\mapsto A+\dd\chi-kV$. For a local process whose closed path bounds a surface, the bare line $\exp(\ii e\oint_\gamma A)$ for charge $e$ needs a compensating surface with $\partial D=\gamma$:

\begin{equation}
 W_e(\gamma,D)=\exp\!\left[\ii e\oint_\gamma A+
                 \ii e k\int_D B\right].
\end{equation}

For a deconfined point charge, the Wilson operator must be independent of the auxiliary surface. Keeping $\gamma$ and its framing fixed, replace $D$ by $D'$ with the same boundary and set $S=D'\cup(-D)$. In the same gauge-field background, the ratio is $W_e(\gamma,D')/W_e(\gamma,D)=\exp(\ii ek\int_S B)$. If this ratio differs from one for an allowed $B$ flux, the two surfaces give distinct operators for the same particle trajectory. We must then specify the surface as well as the trajectory. To remove this dependence, the ratio must equal one for every $\int_S B=2\pi n/N$, which requires $ek\equiv0\pmod N$.

Writing $g=\gcd(k,N)$, the allowed charges are $e=(N/g)\ell$, giving $g$ classes modulo $N$. Their winding phase around a loop of flux $m$ is $\exp(-2\pi\ii\ell m/g)$, so these charges distinguish $m$ modulo $g$. If $g<N$, some charges are confined; if $g=N$, all charges remain deconfined, but their exchange statistics can still change.

For $n$ pairs of gauge fields, the two-forms can couple to one another through an $n\times n$ matrix $K$ of $BB$ coefficients. This matrix differs from the $BF$ matrix of Eq.~\eqref{eq:bfmatrix}, which couples two-forms to one-forms, and it may have zero eigenvalues. The action is~\cite{ZhangFermion2023}

\begin{equation}
 \begin{aligned}
 S=\int_{M_4}\bigg[&\sum_{I=1}^{n}\frac{N_I}{2\pi}B^I\wedge\dd A^I\\
 &+\frac{1}{4\pi}\sum_{I,J=1}^{n}K_{IJ}B^I\wedge B^J\bigg].
 \end{aligned}
 \label{eq:bb-matrix-action}
\end{equation}

Two-forms commute under the wedge product, $B^I\wedge B^J=B^J\wedge B^I$, so we can take $K$ to be symmetric. Diagonal entries describe self-couplings, while off-diagonal entries couple different species. This matrix form parallels the $K$-matrix description of two-dimensional topological orders in Chern--Simons theory. Here $K$ couples two-form fields in four-dimensional spacetime and enters both the deconfinement conditions and the exchange statistics. Under $B^I\mapsto B^I+\dd V^I$, the one-forms transform as $A^I\mapsto A^I+\dd\chi^I-\sum_J (K_{IJ}/N_I)V^J$, where $\chi^I$ and $V^I$ are zero-form and one-form gauge parameters. Compactness together with large gauge invariance requires both $K_{IJ}/N_I$ and $K_{IJ}/N_J$ to be integers, so $K_{IJ}$ must be a common multiple of $N_I$ and $N_J$. For a theory compatible with a bosonic microscopic system and requiring no spin structure, every $K_{II}$ must also be even. Different coefficients can give the same path-integral weight, with $K_{II}\simeq K_{II}+2N_I^2$ for diagonal entries and $K_{IJ}\simeq K_{IJ}+N_IN_J$ for $I\ne J$.

Through the off-diagonal entries of $K$, a pure type-$I$ charge couples to other species of $B$ fields. Its gauge-invariant operator takes the form

\begin{equation}
 \begin{gathered}
 \begin{aligned}
 W_{I,e_I}=\exp\!\bigg[&\ii e_I\oint_\gamma A^I\\
 &+\ii\sum_J\frac{e_I K_{IJ}}{N_I}\int_{D_J}B^J\bigg],
 \end{aligned}\\
 \partial D_J=\gamma .
 \end{gathered}
 \label{eq:bb-matrix-wilson}
\end{equation}

Changing each auxiliary surface $D_J$ gives the same test as in the single-component theory: every allowed closed-surface flux $2\pi n_J/N_J$ must contribute unit phase. For a charge of species $I$ alone, the deconfinement condition and the smallest positive allowed charge are

\begin{equation}
 \begin{gathered}
 \frac{e_I K_{IJ}}{N_IN_J}\in\ZZ\quad(\text{all }J),\qquad
 e_{I,\min}=\frac{N_I}{g_I},\\
 g_I=\gcd\!\left(N_I,\frac{K_{I1}}{N_1},\ldots,
                         \frac{K_{In}}{N_n}\right).
 \end{gathered}
 \label{eq:bb-matrix-deconf}
\end{equation}

The greatest common divisor depends on the entire row of $K$, so off-diagonal entries also change the allowed charges. There are $g_I$ such charge types modulo $N_I$, and when $g_I=1$ no nontrivial pure type-$I$ charge remains deconfined.

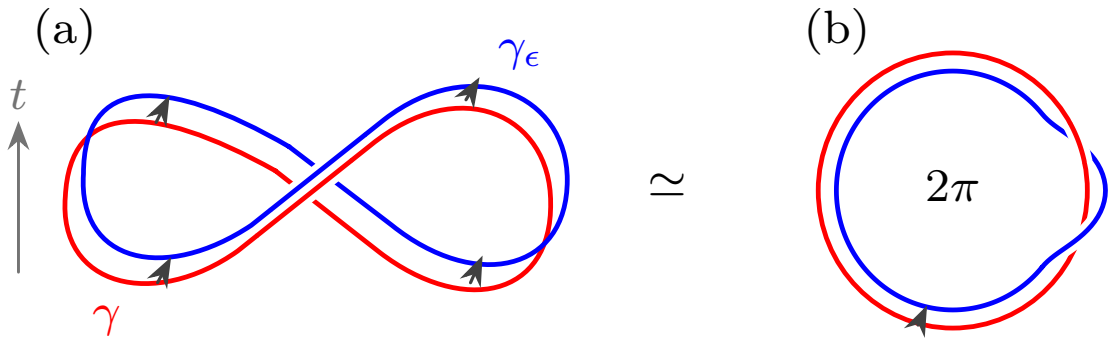
\begin{figure}[!htbp]
\centering\compactdiagram{%
\begin{tikzpicture}[x=1cm,y=1cm,font=\fontsize{8.8}{10}\selectfont,
  line cap=round,line join=round,>=Stealth]
\colorlet{framepath}{red}
\colorlet{framecopy}{blue}
\tikzset{fr/.style={draw=framepath,line width=.9pt},
  fc/.style={draw=framecopy,line width=.9pt},
  fg/.style={draw=black!75,line width=.6pt,->},
  clear/.style={preaction={draw=white,line width=3.1pt,line cap=butt}}}
\node[anchor=west] at (.08,2.24) {(a)};
\node[anchor=west] at (5.18,2.24) {(b)};
\draw[->,black!55,line width=.55pt] (.10,.65)--(.10,1.65)
  node[above,inner sep=2pt] {$t$};
 \draw[fr] (1.80,1.32)
  .. controls (.96,1.79) and (.44,1.77) .. (.41,1.15)
  .. controls (.36,.55) and (1.00,.40) .. (1.55,.79)
  -- (2.43,1.49)
  .. controls (3.02,1.97) and (3.62,1.69) .. (3.62,1.11)
  .. controls (3.63,.48) and (3.04,.36) .. (2.49,.78)
  -- (1.80,1.32);
\draw[fc] (1.89,1.48)
  .. controls (1.06,1.96) and (.53,1.95) .. (.53,1.30)
  .. controls (.49,.71) and (1.07,.58) .. (1.64,.96)
  -- (2.52,1.66)
  .. controls (3.09,2.10) and (3.73,1.83) .. (3.73,1.26)
  .. controls (3.73,.65) and (3.12,.52) .. (2.57,.96)
  -- (1.89,1.48);
\draw[fr,clear] (1.68,.8934)--(2.30,1.3866);
\draw[fc,clear] (1.77,1.0634)--(2.39,1.5566);
 \draw[fg] (1.01,1.64)--(1.10,1.82);
\draw[fg] (1.02,.58)--(1.11,.75);
\draw[fg] (3.06,1.79)--(3.15,1.94);
\draw[fg] (3.09,.58)--(3.17,.76);
\node[text=framepath,anchor=east,inner sep=1pt] at (.82,.33) {$\gamma$};
\node[text=framecopy,anchor=west,inner sep=1pt] at (3.23,2.09) {$\gamma_\epsilon$};
\node at (4.39,1.23) {$\simeq$};
 \draw[fr] (6.28,1.19) ellipse[x radius=.89,y radius=.91];
 \draw[fc,clear] plot[domain=-40:320,samples=181]
  ({6.28+(.89-.12*cos(min(360,max(0,4.5*(\x+40)))))*cos(\x)},
   {1.19+(.91-.12*cos(min(360,max(0,4.5*(\x+40)))))*sin(\x)});
\draw[fr,clear] plot[domain=12:29,samples=20]
  ({6.28+.89*cos(\x)},{1.19+.91*sin(\x)});
\draw[fg] (6.05,.30)--(6.11,.43);
\node[fill=white,inner sep=2pt] at (6.28,1.22) {$2\pi$};
\end{tikzpicture}%
}
\caption{Framed particle world lines, redrawn from Fig.~2(b) of Ref.~\cite{ZhangFermion2023}. Displacing the red world line $\gamma$ slightly along the local framing arrows gives the blue copy $\gamma_\epsilon$. The spin--statistics relation ($\simeq$) equates the phases for (a) exchanging two identical particles and (b) rotating one particle's frame by $2\pi$.}
\label{fig:framing}\end{figure}

A framing specifies local reference axes moving with the particle; in Chern--Simons theory, displacing a Wilson loop along its framing defines its self-linking as the linking number with the displaced copy~\cite{bgWitten1989Jones}. In four-dimensional spacetime the spin--statistics relation lets us read the sign for exchanging two identical particles from the phase for a $2\pi$ rotation of one particle's frame (Fig.~\ref{fig:framing}). In the expectation value of the framed Wilson operator, this phase depends on the signed intersections of a spanning surface with a copy pushed off using the boundary framing~\cite{ZhangFermion2023}. Fusing the deconfined pure charges above gives a particle with integer charge vector $\boldsymbol e=(e_1,\ldots,e_n)^{\mathsf T}$ and exchange factor

\begin{equation}
 \theta_{\boldsymbol e}
 =\exp\!\left(-\ii\pi\boldsymbol e^{\mathsf T}
                         \widetilde K\boldsymbol e\right),
 \qquad \widetilde K_{IJ}=\frac{K_{IJ}}{N_IN_J} .
 \label{eq:bb-matrix-spin}
\end{equation}

The quadratic form resembles the statistics formula in Chern--Simons theory, but deconfinement restricts the exchange factor here to $\pm1$. Cross terms between distinct deconfined pure charges contribute integer multiples of $2\pi$, so their full mutual winding has unit phase. A topologically trivial charge $e_I=N_I$ has exchange factor $(-1)^{K_{II}}$; even diagonal entries therefore ensure bosonic local particles, while nontrivial charges may still be fermions. For one component, Eq.~\eqref{eq:bb-matrix-spin} reduces to $\theta_e=\exp(-\ii\pi k e^2/N)$, and Table~\ref{tab:bb-exchange} compares two choices of the coupling.

\begin{table}[!htbp]
\caption{Braiding and exchange factors in the $N=2$ $BF+BB$ theory. The $BB$ coefficient $K$ changes the statistics of the unit charge without changing its phase around a unit flux loop. See Table~I and Eqs.~(31)--(34) of Ref.~\cite{ZhangFermion2023}.}
\label{tab:bb-exchange}
\begin{ruledtabular}
\begin{tabular}{lcc}
 & $K=0$ & $K=4$\\\hline
Unit charge around unit flux & $-1$ & $-1$\\
Exchange of unit charges & $+1$ & $-1$\\
Exchange of trivial charges ($e=2$) & $+1$ & $+1$\\
\end{tabular}
\end{ruledtabular}
\end{table}

As an example with off-diagonal coupling, take $N_1=N_2=6$ and $K=\left(\begin{smallmatrix}12&12\\12&0\end{smallmatrix}\right)$. Here $g_1=g_2=2$, so the allowed values of each pure charge are $0$ and $3$. The charge $(3,0)$ has exchange factor $-1$, whereas $(0,3)$ has exchange factor $+1$, and each acquires $-1$ on winding around its corresponding unit flux loop. Setting $K_{12}=K_{21}=0$ while keeping the diagonal entries allows a deconfined unit charge of type 2, whereas turning on $K_{12}=12$ confines the unit charge. The smallest nonzero deconfined charge of type 2 is then three. Determining the deconfined excitations of the multicomponent theory therefore requires both diagonal and off-diagonal couplings.

$BB$ terms can coexist with other topological couplings~\cite{ZhangFermion2023}. Adding $K_{33}/(4\pi)\int B^3\wedge B^3$ to Eq.~\eqref{eq:aab-new} adds $-(K_{33}/N_3)\Lambda^3$ to the gauge transformation of $A^3$ in Eq.~\eqref{eq:aab-gauge-a}. For $N_1=N_2=N_3=2$, $p=1$, and $K_{33}=4$, the type-3 unit charge remains deconfined. Rotating its frame by $2\pi$ gives the fermionic sign $-1$, and with no extra framing twist its elementary Borromean-Rings braid with two unit flux loops also gives $-1$. In the condensation construction used here, one field of each $BF$ pair must remain a Lagrange multiplier: the terms $A^1A^2B^3$ and $B^3B^3$ leave $A^3$ available for this role, whereas adding $B^2B^2$ to $A^1A^2\dd A^2$ puts both fields of the second pair into the interactions.

\subsection{Braiding of particles, loops, and membranes in four spatial dimensions}

Elementary braids in four spatial dimensions include a particle winding around a membrane and the mutual braiding of two loops. We constructed topological actions and gauge-invariant Wilson operators for these processes, and their path integrals give the braiding phases and explicit expressions for the corresponding link invariants in five-dimensional spacetime~\cite{ZhangYe2022}. Here we focus on the participating excitations and topological couplings. That work illustrates each braiding process in detail.

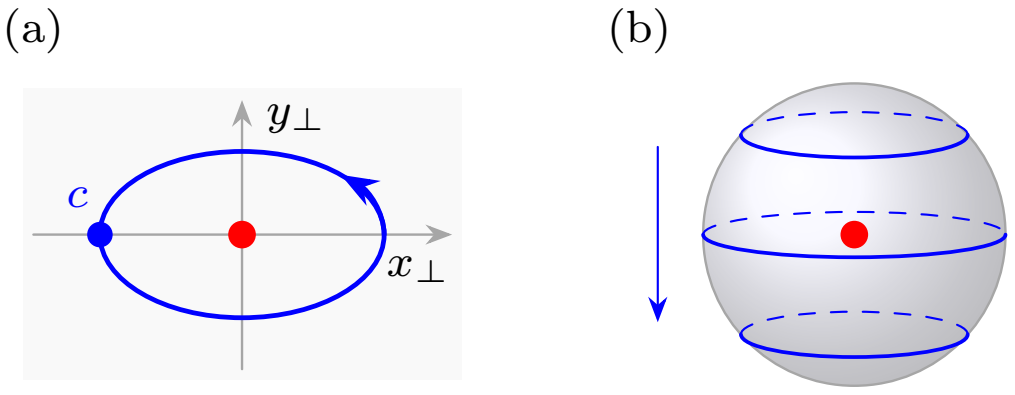
\begin{figure}[!htbp]
\centering\compactdiagram{%
\begin{tikzpicture}[x=1cm,y=1cm,font=\fontsize{8.5}{10}\selectfont,
 >=Stealth,line cap=round,line join=round]
 \path[use as bounding box] (0,-1.25) rectangle (7.65,1.58);
 \node[anchor=west] at (0,1.35) {(a)};
 \begin{scope}[shift={(1.7,0)}]
  \fill[figgray!5] (-1.45,-.96) rectangle (1.45,.97);
  \draw[guide,->] (-1.38,0)--(1.39,0);
  \draw[guide,->] (0,-.89)--(0,.89);
  \draw[figblue,line width=.9pt] (0,0) ellipse (.94 and .55);
  \draw[figblue,line width=.9pt,->] (.94,0) arc[start angle=0,end angle=46,x radius=.94,y radius=.55];
  \fill[figblue] (-.94,0) circle(2.4pt);
  \fill[figred] (0,0) circle(2.6pt);
  \node[figblue,anchor=east,inner sep=1pt] at (-.98,.25) {$c$};
  \node[inner sep=1pt] at (1.17,-.23) {$x_\perp$};
  \node[anchor=west,inner sep=1pt] at (.12,.77) {$y_\perp$};
 \end{scope}
 \node[anchor=west] at (4.0,1.35) {(b)};
 \begin{scope}[shift={(5.75,0)}]
  \shade[ball color=figblue!9,opacity=.4] (0,0) circle (1.0);
  \draw[guide] (0,0) circle(1.0);
  \foreach \y/\rad in {.66/.75,0/1.0,-.66/.75}{
   \draw[figblue,thin,dashed] (-\rad,\y) arc[start angle=180,end angle=0,x radius=\rad,y radius=.15];
   \draw[figblue,line width=.7pt] (-\rad,\y) arc[start angle=180,end angle=360,x radius=\rad,y radius=.15];
  }
  \fill[figred] (0,0) circle(2.6pt);
  \draw[figblue,->] (-1.30,.58)--(-1.30,-.58);
 \end{scope}
\end{tikzpicture}%
}
\caption{Two elementary braids in four spatial dimensions~\cite{ZhangYe2022}. (a) In the normal plane $(x_\perp,y_\perp)$, a particle follows $c$ around the point where the membrane pierces the plane (red). (b) The fixed loop pierces a three-dimensional normal section at the red point. From top to bottom, one moving loop (blue) expands and shrinks, sweeping out a sphere around that point.}
\label{fig:4d-braiding}\end{figure}

A particle winds around a stationary membrane in a plane normal to it [Fig.~\ref{fig:4d-braiding}(a)].

A particle traces a world line $\gamma$, whereas a membrane created and later annihilated sweeps out a three-dimensional world volume $\omega$. Their Wilson operators integrate a one-form $A$ along $\gamma$ and a three-form $C$ over $\omega$, and the action and operators are
\begin{equation}
\begin{gathered}
 S_{CA}=\frac{N}{2\pi}\int_{M_5} C\wedge\dd A,\\
 W_e(\gamma)=\ee^{\ii e\oint_\gamma A},\qquad
 V_m(\omega)=\ee^{\ii m\int_\omega C}.
\end{gathered}\label{eq:ca5}
\end{equation}
For charge $e$ and a membrane of flux $m$, one winding gives $\exp(-2\pi\ii em/N)$ with the orientation of Eq.~\eqref{eq:pl}, and a general local braid has statistical angle $-2\pi em\Lk(\gamma,\omega)/N$. The linking number is computed by the signed intersections of an auxiliary surface bounded by $\gamma$ with $\omega$.

In Fig.~\ref{fig:4d-braiding}(b), one loop sweeps out a sphere around the other in a normal section. The linking number of the two world sheets in five-dimensional spacetime determines the braiding phase~\cite{ZhangYe2022,ChenDuaHsin2023}.

The two loops sweep out world sheets $\Sigma$ and $\widetilde\Sigma$ and carry charges $s,t\in\ZZ_N$ under the compact two-forms $B$ and $\widetilde B$. The topological action~\cite{Witten1998AdSCFT} and the Wilson surfaces are
\begin{equation}
\begin{gathered}
 S_{\rm LL}=\frac{N}{2\pi}\int_{M_5}\widetilde B\wedge\dd B,\\
 W_s(\Sigma)=\ee^{\ii s\int_\Sigma B},\qquad
 \widetilde W_t(\widetilde\Sigma)=\ee^{\ii t\int_{\widetilde\Sigma}\widetilde B}.
\end{gathered}\label{eq:ll5}
\end{equation}
Following the orientation convention of Ref.~\cite{ZhangYe2022}, take a three-dimensional filling $\widetilde\Omega$ of the world sheet coupled to $\widetilde B$, with $\partial\widetilde\Omega=\widetilde\Sigma$. A signed intersection number of $+1$ with the other world sheet $\Sigma$ then gives the mutual braiding phase $\exp(-2\pi\ii st/N)$. Interchanging the order of two closed two-dimensional world sheets in five-dimensional spacetime reverses the sign of their linking number.

Take the spatial manifold at fixed time to be a four-torus $T^4$. In the particle--membrane theory, a particle can wind along four independent coordinate cycles, each with a dual three-dimensional section intersecting it once; sweeping a membrane across that section shifts the corresponding holonomy by one unit. With $N$ possible values per cycle, $\dim\mathcal H_{CA}(T^4)=N^4$~\cite{Monnier2015HigherDW}. In the loop--loop theory, a closed world sheet can cover a two-torus spanning any pair of coordinate axes, giving $\binom{4}{2}=6$ choices. The $B$ flux on each two-torus takes $N$ values and is shifted by a $\widetilde B$ operator on the complementary two-torus, so $\dim\mathcal H_{\rm LL}(T^4)=N^6$~\cite{ChenDuaHsin2023}.
These two examples are the cases $p=1,2$ of the general counting rule for an untwisted single-component $\ZZ_N$ $p$-form gauge theory. Flat flux sectors label the ground states on a closed space $Y$, giving a ground-state degeneracy of $|H^p(Y,\ZZ_N)|$. A $d$-torus has one independent coordinate $p$-torus for every choice of $p$ axes, hence $N^{\binom{d}{p}}$ ground states.

In higher spatial dimensions, the excitations that admit such braiding can be identified from the dimensions of their spacetime trajectories. A $BF$ coupling in $D$-dimensional spacetime pairs a $p$-form with a $(D-p-1)$-form, and the two trajectories have dimensions adding to $D-1$, so for a local braid their disjoint closed histories have a linking number obtained by filling one of them. In five spatial dimensions, for example, a loop sweeps out a two-dimensional world sheet and a membrane sweeps out a three-dimensional world volume. These can link in six-dimensional spacetime.

A particle can also braid around two membranes, with statistics described by an $A^1\wedge A^2\wedge C^3$ coupling~\cite{ZhangYe2022}. The membranes couple to $C^1,C^2$ and the particle to $A^3$, while the fields $A^1,A^2,C^3$ in the interaction are connected to these excitations through their respective $BF$ terms. In this configuration, the linking number of the particle world line with each membrane world volume is zero, but braiding the particle around the two membranes together can give a nontrivial phase.

The joint braid of two loops and one membrane is described by a $B^1\wedge B^2\wedge A^3$ term~\cite{ZhangYe2022}, with the loops coupling to $\widetilde B^1,\widetilde B^2$ and the membrane to $C^3$. The action combines the two types of $BF$ terms,
\begin{equation}
\begin{aligned}
 S_{BBA}=\int_{M_5}\bigg[&
 \sum_{i=1}^2\frac{N_i}{2\pi}\widetilde B^i\wedge\dd B^i
 +\frac{N_3}{2\pi}C^3\wedge\dd A^3\\
 &+\kappa B^1\wedge B^2\wedge A^3\bigg].
\end{aligned}\label{eq:bba5}
\end{equation}
Here $\kappa$ has the quantized value in Eq.~\eqref{eq:aab-new}. To test the coefficient, put one unit of $B^1$ and $B^2$ flux on the respective spheres of $S^2\times S^2\times S^1$ and set $\oint_{S^1}A^3=2\pi/N_3$. The product of the three unit fluxes is $(2\pi)^3/(N_1N_2N_3)$ in the chosen orientation. Multiplication by $\kappa$ gives a contribution of $2\pi p/N_{123}$ to the action. Stacking $N_I$ copies of the flux in sector $I$ returns it to the trivial sector, so the order of the elementary phase must divide all three $N_I$, which explains the greatest common divisor. The $BBA$ coupling modifies the gauge transformation of $C^3$, so its integral over the membrane world volume must be supplemented by terms involving $B^1$ and $B^2$ in the membrane Wilson operator. The compensating terms also affect fusion: for $N_I=2$ and $p=1$, two identical undecorated spherical membranes can fuse to the vacuum or to a loop (Sec.~\ref{sec:fusion})~\cite{Huang2023}.

For these multiexcitation processes, we obtained the link invariants from correlation functions of gauge-invariant Wilson operators and expressed them as combinations of signed intersections of spacetime trajectories and auxiliary filling manifolds; the dependence on the choice of fillings cancels in the sum~\cite{ZhangYe2022}.

\section{Fusion, shrinking, diagrammatics, and non-invertible symmetries}\label{sec:fusion}

Fusion rules specify the possible charges left when two excitations are brought together and the number of channels for each~\cite{ZhangWangYe2023}. Higher-dimensional topological orders also support spatially extended excitations such as flux loops and membranes; as a loop or membrane contracts, the shrinking rules specify the excitations left at each step and their channel multiplicities~\cite{ZhangWangYe2023,Huang2023}. Pointlike anyons in two dimensions have no such shrinking process. In the three-dimensional $\ZZ_2$ toric code, two unit charges fuse to the vacuum, and an uncharged contractible flux loop also shrinks to the vacuum; both processes have a single channel and are Abelian. In a model with an $A^1\wedge A^2\wedge B^3$ coupling, loop fusion and loop shrinking can be non-Abelian, with several channels. We derive these channels using Wilson operators, then turn to membrane fusion and hierarchical shrinking in four spatial dimensions.

Diagrams record a sequence of fusion and shrinking processes. Two lines joining at a vertex depict fusion, a triangle on a line denotes one shrinking step, and an internal line carries the label of the excitation left by the preceding step. Different sequences of basis changes connecting the same initial and final channel bases must yield the same transformation, which gives the fusion pentagon and shrinking--fusion hexagon equations~\cite{Huang2025}. Finally, we use the equations of motion to construct a line operator. Its fusion with its conjugate shows why the associated symmetry is non-invertible. We then discuss a mixed anomaly.

\subsection{Fusion processes and fusion rules for topological excitations}\label{sec:fusion-processes}

We begin with the model in Eq.~\eqref{eq:aab-new} at $N_I=2$ and $p=1$. Its gauge group is $(\ZZ_2)^3$, and the three factors are coupled by the $A^1\wedge A^2\wedge B^3$ term. The three subscripts on $\Pp$ label the gauge charges under these factors in order: for example, $\Pp_{100}$ and $\Pp_{010}$ carry unit charge under the first and second factors and fuse to $\Pp_{110}$. For two $\Pp_{100}$ particles, the charges add to zero modulo two, so the pair fuses to the vacuum $\one$.

Consider next two identical non-Abelian particles $\Pp_{001}$, whose charges under the third factor cancel. The pair can fuse to the vacuum or to one of the three nontrivial Abelian charges under the other two factors. With $\otimes$ denoting fusion and $\oplus$ the direct sum over allowed channels, the rule is~\cite{ZhangWangYe2023,HuangMicro2025}
\begin{equation}
 \Pp_{001}\otimes\Pp_{001}
 =\one\oplus\Pp_{100}\oplus\Pp_{010}\oplus\Pp_{110}.
 \label{eq:pp4}
\end{equation}
Each term on the right occurs once. In the vacuum sector, two $\Pp_{001}$ particles have only one fusion state. Now group four particles into two pairs. The first pair can fuse to any of the four charges in Eq.~\eqref{eq:pp4}. Since each charge is its own antiparticle, the second pair must fuse to the same charge for the total charge to be trivial. This gives four states. For six particles, the first two pairs can fuse independently, fixing the outcome for the third pair and giving $4^2=16$ states. Each additional pair multiplies the count by four, and the quantum dimension $d_a$ of excitation $a$ describes this growth. If $N_c^{ab}$ counts the channels for $a,b$ to fuse to $c$, then $d_a d_b=\sum_c N_c^{ab}d_c$. Each term in Eq.~\eqref{eq:pp4} has dimension one, so $d_{\Pp_{001}}^2=4$ and $d_{\Pp_{001}}=2$.

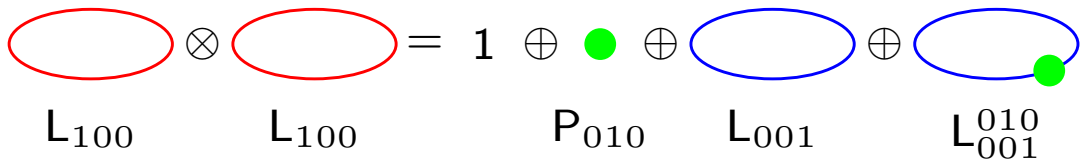
\begin{figure}[!htbp]
\centering
\compactdiagram{%
 \begin{tikzpicture}[x=1cm,y=1cm,line width=.55pt,
  every node/.style={font=\fontsize{8.5}{10}\selectfont,inner sep=1pt}]
  \draw[red] (.57,0) ellipse [x radius=.54,y radius=.23];
  \node at (1.31,0) {$\otimes$};
  \draw[red] (2.05,0) ellipse [x radius=.54,y radius=.23];
  \node at (2.78,0) {$=$};
  \node at (3.17,0) {$\mathsf 1$};
  \node at (3.55,0) {$\oplus$};
  \fill[green] (3.94,0) circle[radius=.105];
  \node at (4.34,0) {$\oplus$};
  \draw[blue] (5.08,0) ellipse [x radius=.54,y radius=.23];
  \node at (5.82,0) {$\oplus$};
  \draw[blue] (6.56,0) ellipse [x radius=.54,y radius=.23];
  \fill[green] (6.91,-.175) circle[radius=.105];
  \node[anchor=north] at (.57,-.39) {$\Ll_{100}$};
  \node[anchor=north] at (2.05,-.39) {$\Ll_{100}$};
  \node[anchor=north] at (3.94,-.39) {$\Pp_{010}$};
  \node[anchor=north] at (5.08,-.39) {$\Ll_{001}$};
  \node[anchor=north] at (6.56,-.39) {$\Ll^{010}_{001}$};
\end{tikzpicture}%
}
\caption{Fusion of two red loops in the $(\ZZ_2)^3$ model with $A^1A^2B^3$ coupling. Red and blue denote unit fluxes of the first and third factors, respectively, and green denotes unit charge of the second. The outcomes are the vacuum $\one$, a charge, a bare loop, and a charged loop. Redrawn from Ref.~\cite{Huang2025}.}
\label{fig:fourfusion}\end{figure}

For a flux loop, the three subscripts on $\Ll$ denote the gauge fluxes in the same order as the gauge factors. Consider two $\Ll_{100}$ loops, each carrying one unit of flux in the first factor and no charge decoration. Bringing them together along their full length as in Fig.~\ref{fig:fourfusion} gives~\cite{ZhangWangYe2023}
\begin{equation}
 \Ll_{100}\otimes\Ll_{100}
 =\one\oplus\Pp_{010}\oplus\Ll_{001}\oplus\Ll_{001}^{010}.
 \label{eq:ll4}
\end{equation}
The first two channels give the vacuum and the point charge $\Pp_{010}$, while the other two each leave a loop with unit flux in the third factor. The loop $\Ll_{001}$ is undecorated, while the superscript on $\Ll_{001}^{010}$ denotes an attached charge $\Pp_{010}$. Each channel has multiplicity one.

In the effective field theory, we obtain fusion rules from correlation functions of Wilson operators. To compute the fusion of two particles or two loops, we place their operators on the same world line or world sheet, respectively. For particle--loop fusion, the particle's world line lies on the loop's world sheet. Expanding the product of Wilson operators for simple excitations gives the fusion multiplicities $N_c^{ab}$~\cite{ZhangWangYe2023,HuangMicro2025}.

First consider the charge $\Pp_{100}$ on a closed world line $\gamma$. Its Wilson operator is $\mathcal O_{\Pp_{100}}=\exp(\ii\int_\gamma A^1)$. A gauge transformation adds an exact form to $A^1$ and leaves the phase around the closed path invariant. For the particle $\Pp_{001}$, the transformation of $A^3$ in Eq.~\eqref{eq:aab-gauge-a} also involves $A^1$ and $A^2$. We therefore need a term that compensates the variation of the bare line integral $\int_\gamma A^3$; we write $q$ for the coefficient $\kappa$ of $A^1\wedge A^2\wedge B^3$ in Eq.~\eqref{eq:aab-new}. The full Wilson operator is~\cite{ZhangWangYe2023,HuangMicro2025}
\begin{equation}
\begin{aligned}
 \mathcal O_{\Pp_{001}}
 ={}&2\exp\!\biggl\{\ii\!\int_\gamma A^3\\
 &+\frac{\ii\pi q}{N_3}\!\int_\gamma
 \bigl[(\dd^{-1}A^1)A^2-(\dd^{-1}A^2)A^1\bigr]\biggr\}\\
 &\times\delta\!\left(\int_\gamma A^1\right)
        \delta\!\left(\int_\gamma A^2\right).
\end{aligned}
\label{eq:threeops}
\end{equation}
Here $\dd^{-1}A^i$ denotes an auxiliary scalar $\alpha^i$ on the path satisfying $\dd\alpha^i=A^i$. For example, under $A^1\mapsto A^1+\dd\chi^1$ with all other gauge parameters set to zero, the bare integral $\int_\gamma A^3$ changes by $-(2\pi q/N_3)\int_\gamma\chi^1A^2$, while $\alpha^1\mapsto\alpha^1+\chi^1$. Integrating by parts along the closed path and using $\dd\alpha^2=A^2$, we find that the variation of the compensating term cancels that of the bare integral.

The two $\delta$ functions specify which field configurations contribute to the operator. After one circuit of $\gamma$, the change in $\alpha^i$ is $\int_\gamma A^i$; single-valuedness of the auxiliary field on the closed path therefore requires this integral to vanish modulo $2\pi$. In this model, the flux is $0$ or $\pi$ modulo $2\pi$. The Kronecker delta selects the trivial flux, with $\delta(x)=1$ for $x\equiv0\pmod{2\pi}$ and $\delta(x)=0$ otherwise. For example, multiplying Eq.~\eqref{eq:threeops} by $\mathcal O_{\Pp_{100}}$ introduces a factor $\exp(\ii\int_\gamma A^1)$, and the projector $\delta(\int_\gamma A^1)$ makes this factor one on all configurations that contribute, so $\Pp_{100}\otimes\Pp_{001}=\Pp_{001}$.

The flux loop $\Ll_{100}$ sweeps out a closed world sheet $\sigma$. The gauge variation of the bare surface integral $\int_\sigma B^1$ involves $A^2$ and $B^3$, as seen in Eq.~\eqref{eq:aab-gauge-b}. Two compensating terms enter the Wilson operator~\cite{ZhangWangYe2023,HuangMicro2025},
\begin{equation}
\begin{aligned}
 \mathcal O_{\Ll_{100}}
 ={}&2\exp\!\biggl\{\ii\!\int_\sigma B^1\\
 &+\frac{\ii\pi q}{N_1}\!\int_\sigma
 \bigl[(\dd^{-1}A^2)B^3+(\dd^{-1}B^3)\wedge A^2\bigr]\biggr\}\\
 &\times\delta\!\left(\int_\gamma A^2\right)
        \delta\!\left(\int_\sigma B^3\right).
\end{aligned}
\label{eq:loop100-op}
\end{equation}
Here $\dd^{-1}B^3$ is a one-form $\beta^3$ on the world sheet satisfying $\dd\beta^3=B^3$. Defining $\dd^{-1}A^2$ on the torus $\sigma$ requires trivial $A^2$ holonomy along both independent cycles; the spatial holonomy is taken to be trivial here. The first $\delta$ function imposes the remaining condition on the time-directed cycle $\gamma\subset\sigma$. The second requires the integral of $B^3$ over the whole world sheet to vanish modulo $2\pi$. The normalization factor of two in Eqs.~\eqref{eq:threeops} and \eqref{eq:loop100-op} gives integer multiplicities for the fusion and shrinking channels.

These flux projectors give the four channels of Eq.~\eqref{eq:ll4}. For $\ZZ_2$ fluxes, $2\delta(x)=1+\exp(\ii x)$. When two $\Ll_{100}$ loops fuse on the same world sheet, their fluxes in the first gauge factor cancel. In the correlation function, the operator product then reduces to $(1+\ee^{\ii\int_\gamma A^2})(1+\ee^{\ii\int_\sigma B^3})$. The two exponentials are the Wilson operators for the charge $\Pp_{010}$ and the loop $\Ll_{001}$, respectively. Their product represents the decorated loop $\Ll_{001}^{010}$.

When the particle $\Pp_{001}$ fuses with the loop $\Ll_{100}$, the flux stays the same and the loop admits two charge decorations~\cite{HuangMicro2025},
\begin{equation}
 \Ll_{100}\otimes\Pp_{001}
 =\Ll_{100}^{001}\oplus\Ll_{100}^{101}.
 \label{eq:lp-new}
\end{equation}
Both decorated loop operators contain the projectors $\delta(\int_\gamma A^2)$ and $\delta(\int_\sigma B^3-\int_\gamma A^1)$. In the allowed sector with $\int_\sigma B^3=\int_\gamma A^1=\pi\bmod 2\pi$, the operator for $\Ll_{100}^{101}$ differs from that for $\Ll_{100}^{001}$ by $\exp(\ii\int_\gamma A^1)=-1$. The two loops thus represent distinct simple excitations. With these charge decorations included, the $AAB$ model has 22 simple excitations among isolated particles and unknotted loops~\cite{HuangMicro2025}.

For a single flux loop in a three-sphere, the number of independent topological states at fixed excitation type can depend on the knot type. This number, the knot multiplicity, is the dimension of the fusion space associated with the knot complement and can be obtained from ground-state entanglement. For example, the three-dimensional quantum double model with gauge group $S_3$ (the permutation group of three objects) has a flux-loop sector with one state on the unknot and two on the trefoil~\cite{HuangMcGreevyShi2023}.

Linking two loops can also affect the quantum dimension. Consider the discrete gauge theory with group $(\ZZ_N)^4$ and a type-IV $4$-cocycle with $p=1$. An isolated unknotted flux loop has quantum dimension one. When two loops carrying fluxes $(0,1,0,0)$ and $(1,0,0,0)$ form a Hopf link, this flux pair admits $N^2$ inequivalent irreducible projective representations, each of dimension $N$, so each corresponding Hopf-linked excitation has quantum dimension $N$. We computed the entanglement entropy of the corresponding minimally entangled states on the three-torus; relative to the vacuum sector, the total entropy increases by $2\ln N$, with $\ln N$ from each of the two entanglement interfaces~\cite{WenHeTiwariZhengYe2018Hopf}.

\subsection{Shrinking processes and shrinking rules for topological excitations}

As a flux loop $\Ll_{100}$ shrinks to a point, it can disappear into the vacuum or leave a point charge $\Pp_{010}$~\cite{ZhangWangYe2023}. Both outcomes follow from its Wilson operator: when the world sheet $\sigma$ collapses onto the world line $\gamma$, the surface integrals in Eq.~\eqref{eq:loop100-op} vanish, leaving $2\delta(\int_\gamma A^2)=1+\exp(\ii\int_\gamma A^2)$. The first term is the vacuum operator and the second is the Wilson line of $\Pp_{010}$. If a loop is created locally from the vacuum and shrinks in isolation, charge conservation selects the vacuum channel. To realize the $\Pp_{010}$ channel one can prepare the loop with a compensating charge elsewhere~\cite{HuangMicro2025}.

Charge decoration also affects shrinking: the decorated loops $\Ll_{100}^{001}$ and $\Ll_{100}^{101}$ in Eq.~\eqref{eq:lp-new} carry the same flux and each shrinks to $\Pp_{001}$. Writing $\Shrink$ for shrinking, we have~\cite{HuangMicro2025}
\begin{equation}
\begin{aligned}
 \Shrink(\Ll_{100})&=\one\oplus\Pp_{010},\\
 \Shrink(\Ll_{100}^{001})&=\Shrink(\Ll_{100}^{101})=\Pp_{001}.
\end{aligned}
\label{eq:shrink-example-new}
\end{equation}

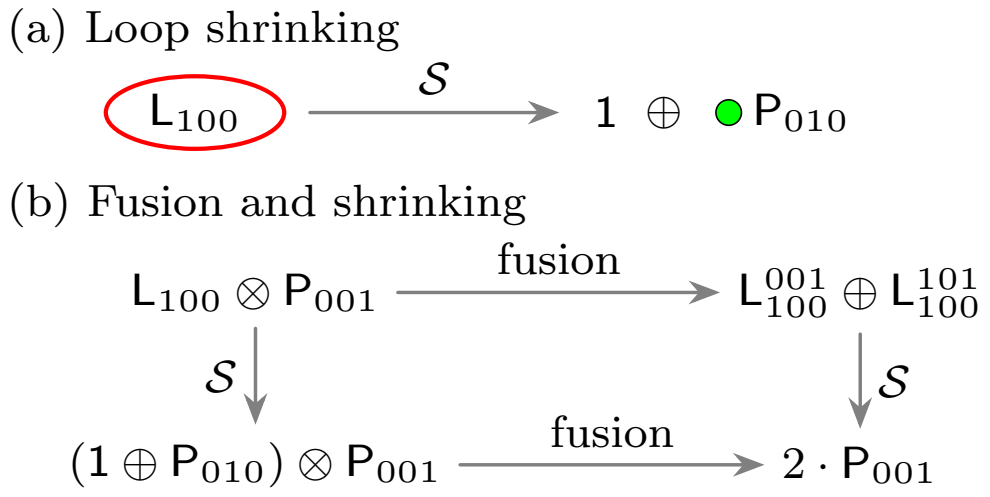
\begin{figure}[!htbp]
\centering\compactdiagram{%
\begin{tikzpicture}[x=1cm,y=1cm,font=\fontsize{8.5}{10}\selectfont,
 >=Stealth,line cap=round,line join=round,
 process arrow/.style={->,draw=figgray,line width=.65pt}]
 \path[use as bounding box] (0,0) rectangle (7.3,3.22);
 \node[anchor=west,inner sep=0pt] at (.05,3.10) {(a) Loop shrinking};
 \draw[red,line width=.8pt] (1.30,2.56) ellipse (.59 and .24);
 \node[inner sep=0pt] at (1.30,2.56) {$\Ll_{100}$};
 \draw[process arrow] (2.06,2.56)--(3.71,2.56) node[midway,above] {$\Shrink$};
 \node at (4.02,2.56) {$\one$};
 \node at (4.40,2.56) {$\oplus$};
 \filldraw[fill=green,draw=black,line width=.3pt] (4.83,2.56) circle(2.4pt);
 \node[right,inner sep=2pt] at (4.91,2.56) {$\Pp_{010}$};
 \node[anchor=west,inner sep=0pt] at (.05,1.95) {(b) Fusion and shrinking};
 \node (a) at (1.70,1.37) {$\Ll_{100}\otimes\Pp_{001}$};
 \node (b) at (5.70,1.37) {$\Ll_{100}^{001}\oplus\Ll_{100}^{101}$};
 \node (c) at (1.70,.23) {$(\one\oplus\Pp_{010})\otimes\Pp_{001}$};
 \node (d) at (5.70,.23) {$2\cdot\Pp_{001}$};
 \draw[process arrow] (a)--(b) node[midway,above] {fusion};
 \draw[process arrow] (a)--(c) node[midway,left] {$\Shrink$};
 \draw[process arrow] (b)--(d) node[midway,right] {$\Shrink$};
 \draw[process arrow] (c)--(d) node[midway,above] {fusion};
\end{tikzpicture}%
}
\caption{(a) Shrinking the flux loop $\Ll_{100}$ leaves the vacuum $\one$ or a charge $\Pp_{010}$ (green dot). (b) Fusing $\Ll_{100}$ with $\Pp_{001}$ before shrinking ($\Shrink$) gives two possible charged loops. Shrinking first gives $\one$ or $\Pp_{010}$. In either order, the coefficient $2$ counts independent channels ending in $\Pp_{001}$~\cite{HuangMicro2025}.}
\label{fig:shrinking-new}
\end{figure}

Now place a particle $\Pp_{001}$ beside a loop $\Ll_{100}$, as in Fig.~\ref{fig:shrinking-new}(b). If we fuse them first, each intermediate loop, $\Ll_{100}^{001}$ or $\Ll_{100}^{101}$, gives one channel ending in $\Pp_{001}$ upon shrinking. If we shrink first, the loop leaves the vacuum or $\Pp_{010}$, and since $\Pp_{010}\otimes\Pp_{001}=\Pp_{001}$, subsequent fusion gives $(\one\oplus\Pp_{010})\otimes\Pp_{001}=2\cdot\Pp_{001}$. Both orders thus give the same final charge with the same multiplicity~\cite{HuangMicro2025}.

In general $S_c^a$ counts the channels in which $a$ shrinks to $c$, so $\Shrink(a)=\bigoplus_c S_c^a c$. Shrinking leaves point particles and the vacuum unchanged. The example above illustrates the consistency relation $\Shrink(a\otimes b)=\Shrink(a)\otimes\Shrink(b)$~\cite{ZhangWangYe2023}; for a given final excitation $c$, counting channels in the two orders gives~\cite{Huang2025}
\begin{equation}
 \sum_i S_c^i N_i^{ab}
   =\sum_{i,j} S_i^a S_j^b N_c^{ij}.
 \label{eq:ns-new}
\end{equation}
On the left, $i$ runs over the intermediate fusion products of $a,b$. On the right, $i,j$ label the respective products of shrinking $a,b$, which then fuse to $c$.

In a non-Abelian discrete gauge theory, a charged particle winding around a flux loop can transfer gauge charge to the loop~\cite{PreskillKrauss1990}. A topological charge carried by a loop as a whole, with no local charge density that integrates to it, is called a Cheshire charge~\cite{ElseNayak2017}. In a lattice realization of the three-dimensional toric code, for example, a Cheshire string can absorb point charges~\cite{TantivasadakarnChen2024}. When two flux loops are both linked to a common base loop, their fusion can be studied in a dimensionally reduced theory at fixed base flux~\cite{WangWen2015,MoradiWen2015Strings}.

\subsection{Membrane fusion and hierarchical shrinking in four spatial dimensions}

In four spatial dimensions, membrane excitations can have different spatial topologies. Consider the $B^1\wedge B^2\wedge A^3$ model in Eq.~\eqref{eq:bba5} with $N_I=2$ and $p=1$. A spherical membrane $\Mm^S_{001}$ and a toroidal membrane $\Mm^T_{001}$ each carry one unit of charge under the three-form gauge field $C^3$. When two identical undecorated spheres come together, their membrane charges cancel, and the pair can fuse to the vacuum or leave a loop coupled to $B^1$, to $B^2$, or to both fields. Each of these four fusion outcomes occurs once. Shrinking a single sphere directly to a point gives two independent channels ending in the vacuum, $\Shrink(\Mm^S_{001})=2\,\one$~\cite{Huang2023}.

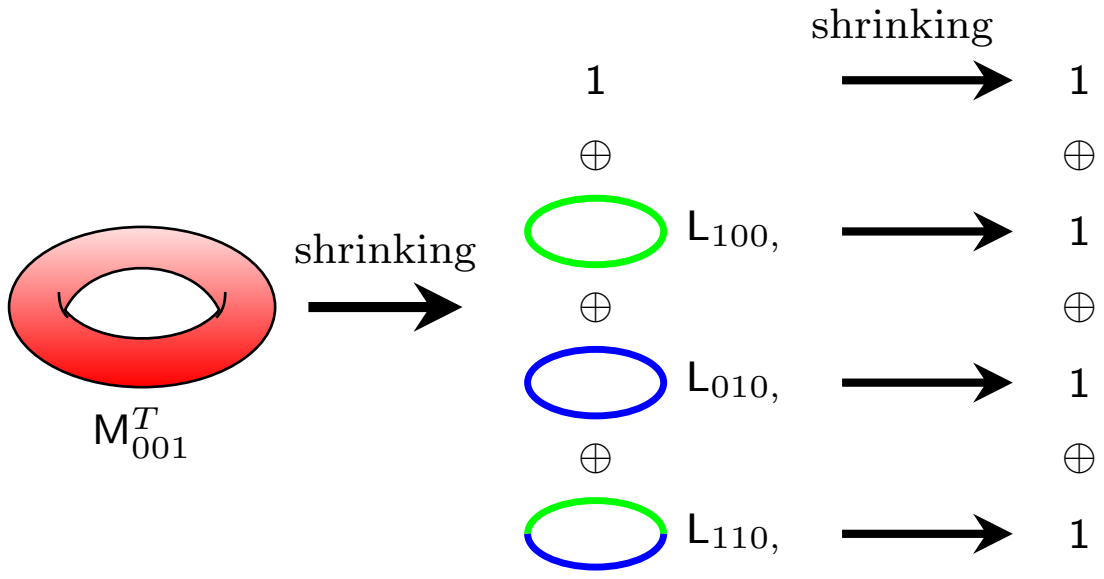
\begin{figure}[!htbp]
\centering
\compactdiagram{%
 \begin{tikzpicture}[x=1cm,y=1cm,line width=.5pt,font=\fontsize{8}{9.5}\selectfont,>=Stealth]
\colorlet{hred}{red}
\colorlet{hgreen}{green}
\colorlet{hblue}{blue}
 \shade[top color=red!12,bottom color=hred,draw=black] (1.0,0) ellipse (.88 and .53);
\filldraw[fill=white,draw=black] (.49,-.02) .. controls (.67,.35) and (1.33,.35) .. (1.51,-.02)
 .. controls (1.30,-.27) and (.70,-.27) .. cycle;
\draw (.45,.10) .. controls (.45,0) and (.48,-.04) .. (.51,-.07);
\draw (1.55,.10) .. controls (1.55,0) and (1.52,-.04) .. (1.49,-.07);
\node at (1.0,-.83) {$\Mm^T_{001}$};
\draw[-{Stealth[length=3.2mm,width=3.2mm]},line width=1.9pt] (2.10,0) -- (3.12,0);
\node at (2.61,.36) {shrinking};
 \node at (4.0,1.50) {$\one$};
\draw[hgreen,line width=1.30pt] (4.0,.50) ellipse (.45 and .22);
\node at (4.92,.50) {$\Ll_{100,}$};
\draw[hblue,line width=1.30pt] (4.0,-.50) ellipse (.45 and .22);
\node at (4.92,-.50) {$\Ll_{010,}$};
\draw[hgreen,line width=1.30pt] (4.45,-1.50) arc[start angle=0,end angle=180,x radius=.45cm,y radius=.22cm];
\draw[hblue,line width=1.30pt] (3.55,-1.50) arc[start angle=180,end angle=360,x radius=.45cm,y radius=.22cm];
\node at (4.92,-1.50) {$\Ll_{110,}$};
\foreach \yy in {1,0,-1}{\node at (4.0,\yy) {$\oplus$};\node at (7.20,\yy) {$\oplus$};}
\foreach \yy in {1.50,.50,-.50,-1.50}{
 \draw[-{Stealth[length=2.6mm,width=2.6mm]},line width=1.55pt] (5.63,\yy)--(6.76,\yy);
 \node at (7.20,\yy) {$\one$};
}
\node at (6.03,1.85) {shrinking};
\end{tikzpicture}%
}
\caption{Hierarchical shrinking of a toroidal membrane in the $(4+1)$D $B^1B^2A^3$ model. Contracting the meridian leaves the vacuum $\one$ or a loop coupled to $B^1$ (green), $B^2$ (blue), or both (two colors on one loop). Shrinking the remaining loops gives four channels to the vacuum in total. Redrawn from Ref.~\cite{Huang2023}.}
\label{fig:torusfour}\end{figure}

A toroidal membrane can shrink in two steps (Fig.~\ref{fig:torusfour}). As the cross section of the tube shrinks to a point, the torus collapses onto its central circle. The membrane Wilson operator retains two flux projectors, one for $B^1$ and one for $B^2$, on the world sheet swept out by this circle. Expanding their product gives the four channels of the first step,
\begin{equation}
 \Shrink(\Mm^T_{001})=\one\oplus\Ll_{100,}\oplus\Ll_{010,}\oplus\Ll_{110,}.
 \label{eq:torus4}
\end{equation}
The charges under $B$ and $\widetilde B$ appear before and after the comma, and we omit triples of zeros, e.g., $\Ll_{100,}=\Ll_{100,000}$. The three loops couple to $B^1$, $B^2$, or both, and each shrinks to the vacuum. Counting also the vacuum from the first step gives $\Shrink^2(\Mm^T_{001})=4\,\one$. The intermediate excitation distinguishes the four channels~\cite{Huang2023}.

\subsection{Fusion trees and diagrammatic consistency of shrinking}

In two spatial dimensions, the fusion of anyons can be represented by a tree~\cite{Simon2023TopologicalQuantum}: two lines labeled $a,b$ meeting at a vertex with outgoing line $c$ denote the fusion of $a$ and $b$ to $c$. When several vertices are joined, the internal lines carry the intermediate topological charges. For three anyons of fixed total charge, the choice of which pair fuses first gives two bases of the same fusion space. The unitary $F$ matrix relates these bases, and the $R$ matrix describes the exchange of two anyons. Exchanging an anyon with the fusion product of two others can also be drawn as successive exchanges with the two constituents, with $F$ moves to change the fusion basis. The two diagrams are related by the hexagon equation for $F$ and $R$~\cite{bgMooreSeiberg1989ClassicalQuantum,bgKitaev2006Anyons}.

\begin{figure}[!htbp]
\centering
\compactdiagram{%
 \begin{tikzpicture}[x=1cm,y=1cm,line cap=round,line join=round,
  font=\fontsize{8}{9}\selectfont,
  bd/.style={line width=.38pt,double=white,double distance=1.1pt},
  bl/.style={text=blue,inner sep=1pt}]
 \node at (0,.07) {$(a)$};
 \draw[bd] (.40,.68)--(.98,.10)--(.98,-.65);
 \draw[bd] (1.56,.68)--(.98,.10);
 \fill (.98,.10) circle[radius=.035];
 \node[bl,above] at (.40,.68) {$a$};
 \node[bl,above] at (1.56,.68) {$b$};
 \node[bl,below] at (.98,-.65) {$c$};
 \node at (1.17,.05) {$\mu$};
 \node[anchor=west,inner sep=1pt] at (1.68,.05) {$=\lvert a,b;c,\mu\rangle_0$};
 \begin{scope}[shift={(4.02,0)}]
  \node at (0,.07) {$(b)$};
  \draw[line width=.55pt] (.40,.68)--(.98,.10)--(.98,-.65);
  \draw[line width=.55pt] (1.56,.68)--(.98,.10);
  \node[bl,above] at (.40,.68) {$a$};
  \node[bl,above] at (1.56,.68) {$b$};
  \node[bl,below] at (.98,-.65) {$c$};
  \node at (1.17,.05) {$\mu$};
  \node[anchor=west,inner sep=1pt] at (1.68,.05) {$=\lvert a,b;c,\mu\rangle_1$};
 \end{scope}
\end{tikzpicture}%
}
\caption{Fusion vertices in three spatial dimensions, read downward. $\mu$ distinguishes channels in which $a,b$ fuse to $c$. (a) Double lines (ket subscript $0$) admit the vacuum, particles, and flux loops. (b) Single lines (ket subscript $1$) admit only shrinking products, namely particles and the vacuum. Redrawn from Ref.~\cite{Huang2025}.}
\label{fig:vertices}\end{figure}
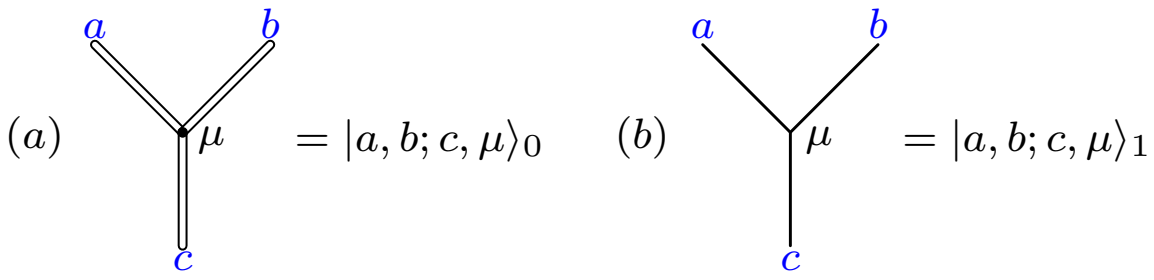

In $D$ spacetime dimensions, let $\Phi_0^D$ denote the set of all excitation types, including the vacuum, and $\Phi_i^D$ the set of possible outcomes after $i$ shrinking steps. In three spatial dimensions ($D=4$), the double lines in Fig.~\ref{fig:vertices}(a) take labels from $\Phi_0^4$, which includes the vacuum, particles, and flux loops. The single lines in Fig.~\ref{fig:vertices}(b) take labels from $\Phi_1^4$, which contains only particles and the vacuum. A particle can therefore label either kind of line. The vertex label $\mu$ distinguishes the independent channels for $a$ and $b$ to fuse to $c$. Their number $N_c^{ab}$ is the dimension of the fusion space $V_c^{ab}$~\cite{Huang2025}.

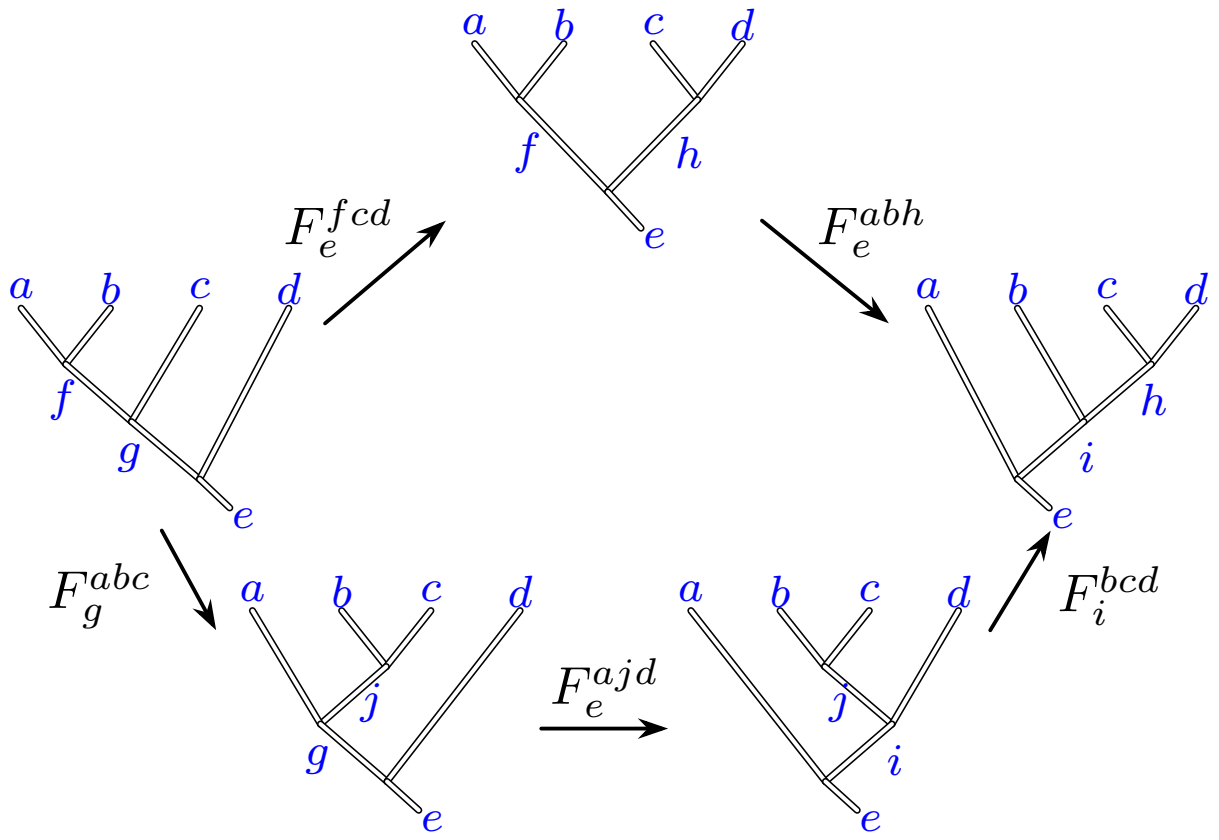
\begin{figure}[!htbp]
\centering
\compactdiagram{%
\begin{tikzpicture}[x=1cm,y=1cm,font=\fontsize{8.5}{9.5}\selectfont,line cap=round,line join=round,>={Stealth[length=2mm,width=1.35mm]}]
\begin{scope}[shift={(1.02,2.85)}]
\draw[line width=.3pt,double=white,double distance=.75pt] (-0.880,0.600)--(-0.585,0.230);
\draw[line width=.3pt,double=white,double distance=.75pt] (-0.290,0.600)--(-0.585,0.230);
\draw[line width=.3pt,double=white,double distance=.75pt] (-0.585,0.230)--(-0.150,-0.150);
\draw[line width=.3pt,double=white,double distance=.75pt] (0.300,0.600)--(-0.150,-0.150);
\draw[line width=.3pt,double=white,double distance=.75pt] (-0.150,-0.150)--(0.300,-0.530);
\draw[line width=.3pt,double=white,double distance=.75pt] (0.890,0.600)--(0.300,-0.530);
\draw[line width=.3pt,double=white,double distance=.75pt] (0.300,-0.530)--(0.500,-0.720);
\node[text=blue,anchor=center,inner sep=.2pt] at (-0.880,0.730) {$a$};
\node[text=blue,anchor=center,inner sep=.2pt] at (-0.290,0.730) {$b$};
\node[text=blue,anchor=center,inner sep=.2pt] at (0.300,0.730) {$c$};
\node[text=blue,anchor=center,inner sep=.2pt] at (0.890,0.730) {$d$};
\node[text=blue,anchor=center,inner sep=.2pt] at (-0.607,-0.005) {$f$};
\node[text=blue,anchor=center,inner sep=.2pt] at (-0.165,-0.385) {$g$};
\node[text=blue,anchor=center,inner sep=.2pt] at (0.590,-0.790) {$e$};
\end{scope}
\begin{scope}[shift={(4.02,4.6)}]
\draw[line width=.3pt,double=white,double distance=.75pt] (-0.880,0.600)--(-0.585,0.230);
\draw[line width=.3pt,double=white,double distance=.75pt] (-0.290,0.600)--(-0.585,0.230);
\draw[line width=.3pt,double=white,double distance=.75pt] (0.300,0.600)--(0.595,0.230);
\draw[line width=.3pt,double=white,double distance=.75pt] (0.890,0.600)--(0.595,0.230);
\draw[line width=.3pt,double=white,double distance=.75pt] (-0.585,0.230)--(0.000,-0.380);
\draw[line width=.3pt,double=white,double distance=.75pt] (0.595,0.230)--(0.000,-0.380);
\draw[line width=.3pt,double=white,double distance=.75pt] (0.000,-0.380)--(0.220,-0.620);
\node[text=blue,anchor=center,inner sep=.2pt] at (-0.880,0.730) {$a$};
\node[text=blue,anchor=center,inner sep=.2pt] at (-0.290,0.730) {$b$};
\node[text=blue,anchor=center,inner sep=.2pt] at (0.300,0.730) {$c$};
\node[text=blue,anchor=center,inner sep=.2pt] at (0.890,0.730) {$d$};
\node[text=blue,anchor=center,inner sep=.2pt] at (-0.532,-0.12) {$f$};
\node[text=blue,anchor=center,inner sep=.2pt] at (0.537,-0.12) {$h$};
\node[text=blue,anchor=center,inner sep=.2pt] at (0.310,-0.690) {$e$};
\end{scope}
\begin{scope}[shift={(7.02,2.85)}]
\draw[line width=.3pt,double=white,double distance=.75pt] (0.300,0.600)--(0.595,0.230);
\draw[line width=.3pt,double=white,double distance=.75pt] (0.890,0.600)--(0.595,0.230);
\draw[line width=.3pt,double=white,double distance=.75pt] (-0.290,0.600)--(0.150,-0.150);
\draw[line width=.3pt,double=white,double distance=.75pt] (0.595,0.230)--(0.150,-0.150);
\draw[line width=.3pt,double=white,double distance=.75pt] (-0.880,0.600)--(-0.290,-0.530);
\draw[line width=.3pt,double=white,double distance=.75pt] (0.150,-0.150)--(-0.290,-0.530);
\draw[line width=.3pt,double=white,double distance=.75pt] (-0.290,-0.530)--(-0.080,-0.720);
\node[text=blue,anchor=center,inner sep=.2pt] at (-0.880,0.730) {$a$};
\node[text=blue,anchor=center,inner sep=.2pt] at (-0.290,0.730) {$b$};
\node[text=blue,anchor=center,inner sep=.2pt] at (0.300,0.730) {$c$};
\node[text=blue,anchor=center,inner sep=.2pt] at (0.890,0.730) {$d$};
\node[text=blue,anchor=center,inner sep=.2pt] at (0.612,-0.005) {$h$};
\node[text=blue,anchor=center,inner sep=.2pt] at (0.170,-0.385) {$i$};
\node[text=blue,anchor=center,inner sep=.2pt] at (0.010,-0.790) {$e$};
\end{scope}
\begin{scope}[shift={(2.55,0.85)}]
\draw[line width=.3pt,double=white,double distance=.75pt] (-0.290,0.600)--(0.005,0.230);
\draw[line width=.3pt,double=white,double distance=.75pt] (0.300,0.600)--(0.005,0.230);
\draw[line width=.3pt,double=white,double distance=.75pt] (0.005,0.230)--(-0.430,-0.150);
\draw[line width=.3pt,double=white,double distance=.75pt] (-0.880,0.600)--(-0.430,-0.150);
\draw[line width=.3pt,double=white,double distance=.75pt] (-0.430,-0.150)--(0.010,-0.530);
\draw[line width=.3pt,double=white,double distance=.75pt] (0.890,0.600)--(0.010,-0.530);
\draw[line width=.3pt,double=white,double distance=.75pt] (0.010,-0.530)--(0.220,-0.720);
\node[text=blue,anchor=center,inner sep=.2pt] at (-0.880,0.730) {$a$};
\node[text=blue,anchor=center,inner sep=.2pt] at (-0.290,0.730) {$b$};
\node[text=blue,anchor=center,inner sep=.2pt] at (0.300,0.730) {$c$};
\node[text=blue,anchor=center,inner sep=.2pt] at (0.890,0.730) {$d$};
\node[text=blue,anchor=center,inner sep=.2pt] at (-0.093,-0.005) {$j$};
\node[text=blue,anchor=center,inner sep=.2pt] at (-0.450,-0.385) {$g$};
\node[text=blue,anchor=center,inner sep=.2pt] at (0.310,-0.790) {$e$};
\end{scope}
\begin{scope}[shift={(5.45,0.85)}]
\draw[line width=.3pt,double=white,double distance=.75pt] (-0.290,0.600)--(0.005,0.230);
\draw[line width=.3pt,double=white,double distance=.75pt] (0.300,0.600)--(0.005,0.230);
\draw[line width=.3pt,double=white,double distance=.75pt] (0.005,0.230)--(0.450,-0.150);
\draw[line width=.3pt,double=white,double distance=.75pt] (0.890,0.600)--(0.450,-0.150);
\draw[line width=.3pt,double=white,double distance=.75pt] (0.450,-0.150)--(0.010,-0.530);
\draw[line width=.3pt,double=white,double distance=.75pt] (-0.880,0.600)--(0.010,-0.530);
\draw[line width=.3pt,double=white,double distance=.75pt] (0.010,-0.530)--(0.220,-0.720);
\node[text=blue,anchor=center,inner sep=.2pt] at (-0.880,0.730) {$a$};
\node[text=blue,anchor=center,inner sep=.2pt] at (-0.290,0.730) {$b$};
\node[text=blue,anchor=center,inner sep=.2pt] at (0.300,0.730) {$c$};
\node[text=blue,anchor=center,inner sep=.2pt] at (0.890,0.730) {$d$};
\node[text=blue,anchor=center,inner sep=.2pt] at (0.108,-0.005) {$j$};
\node[text=blue,anchor=center,inner sep=.2pt] at (0.470,-0.385) {$i$};
\node[text=blue,anchor=center,inner sep=.2pt] at (0.310,-0.790) {$e$};
\end{scope}
\draw[->,line width=.72pt] (2.150,3.350)--(2.950,4.030);
\node[font=\fontsize{10}{11}\selectfont,text=black,anchor=center,inner sep=.2pt] at (2.240,3.980) {$F_e^{fcd}$};
\draw[->,line width=.72pt] (5.040,4.030)--(5.880,3.350);
\node[font=\fontsize{10}{11}\selectfont,text=black,anchor=center,inner sep=.2pt] at (5.770,3.980) {$F_e^{abh}$};
\draw[->,line width=.72pt] (1.070,1.980)--(1.430,1.320);
\node[font=\fontsize{10}{11}\selectfont,text=black,anchor=center,inner sep=.2pt] at (0.660,1.550) {$F_g^{abc}$};
\draw[->,line width=.72pt] (3.580,0.670)--(4.420,0.670);
\node[font=\fontsize{10}{11}\selectfont,text=black,anchor=center,inner sep=.2pt] at (4.000,0.940) {$F_e^{ajd}$};
\draw[->,line width=.72pt] (6.550,1.320)--(6.950,1.980);
\node[font=\fontsize{10}{11}\selectfont,text=black,anchor=center,inner sep=.2pt] at (7.340,1.550) {$F_i^{bcd}$};
\end{tikzpicture}%
}
\caption{Fusion pentagon. The five trees fuse $a,b,c,d$ to $e$ in different orders. Internal edges label intermediate excitations. From left to right, two $F$ moves above and three below give the same change of basis. Multiplicity indices and intermediate sums are omitted. Redrawn from Ref.~\cite{Huang2025}.}
\label{fig:pent}\end{figure}

Consider three inputs $a,b,c$ with total charge $d$. Let $e$ be the intermediate charge when $a$ and $b$ fuse first, and $f$ the intermediate charge when $b$ and $c$ fuse first. Expanding a basis state of the first tree in the basis of the second gives~\cite{Huang2025}
\begin{equation}
\begin{aligned}
 &\ket{(a,b);e,\mu}\otimes\ket{e,c;d,\nu}\\
 &=\sum_{f,\lambda,\eta}[F_d^{abc}]_{e\mu\nu,f\lambda\eta}\,
     \ket{a,f;d,\eta}\otimes\ket{(b,c);f,\lambda}.
\end{aligned}
\label{eq:fassoc}
\end{equation}
Here $\mu,\nu$ label the two vertices on the left, while $\lambda,\eta$ label the channels for $b,c$ to fuse to $f$ and for $a,f$ to fuse to $d$. If four $\Pp_{001}$ particles fuse to the vacuum, the first three must have total charge $\Pp_{001}$. Both $e$ and $f$ can be any of the four Abelian charges in Eq.~\eqref{eq:pp4}, each with multiplicity one. Each tree thus gives four basis states, and the corresponding $F$ matrix is a four-by-four unitary matrix.

The five trees in Fig.~\ref{fig:pent} correspond to the five ways of parenthesizing the fusion of four excitations in a fixed order. One path from $((ab)c)d$ to $a(b(cd))$ takes three $F$ moves, while the other takes two. Equating the two products of $F$ matrices gives the fusion pentagon equation.

\begin{figure}[!htbp]
\centering
\compactdiagram{%
 \begin{tikzpicture}[x=1cm,y=1cm,line cap=round,line join=round,
 font=\fontsize{8.5}{9.5}\selectfont,
 bd/.style={line width=.38pt,double=white,double distance=1.15pt},
 bs/.style={line width=.55pt},
 bl/.style={text=blue,inner sep=.6pt},
 pics/btri/.style={code={\path[draw=black,fill=white,line width=.5pt]
   (.115,-.115)--(-.145,-.035)--(-.035,.145)--cycle;}}]
 % Shrink first, then fuse.
 \begin{scope}[shift={(1.05,1.77)},yscale=.85]
  \draw[bd] (-.88,.88)--(-.48,.48);
  \draw[bd] (.88,.88)--(.48,.48);
  \draw[bs] (-.48,.48)--(0,0)--(.56,-.56);
  \draw[bs] (.48,.48)--(0,0);
  \pic at (-.48,.48) {btri};\pic[rotate=-90] at (.48,.48) {btri};
  \node[bl,above left] at (-.88,.88) {$a$};\node[bl,above right] at (.88,.88) {$b$};
  \node[bl,below right] at (.56,-.56) {$c$};
  \node[bl,left] at (-.34,.24) {$d$};\node[bl,right] at (.34,.24) {$e$};
  \node at (-.22,.72) {$\mu$};\node at (.22,.72) {$\nu$};
  \node at (-.24,-.20) {$\lambda$};
 \end{scope}
 \node[inner sep=0pt] at (3.83,1.91) {$=\displaystyle\sum_{f,\delta,\gamma}\!\bigl[\Delta^{ab}_{c}\bigr]_{de\mu\nu\lambda,f\delta\gamma}$};
 % Fuse first, then shrink.
 \begin{scope}[shift={(6.52,1.77)},yscale=.85]
  \draw[bd] (-.88,.88)--(-.05,.05)--(.39,-.39);
  \draw[bd] (.78,.88)--(-.05,.05);
  \draw[bs] (.39,-.39)--(.68,-.68);
  \pic at (.39,-.39) {btri};
  \node[bl,above left] at (-.88,.88) {$a$};\node[bl,above right] at (.78,.88) {$b$};
  \node[bl,below right] at (.68,-.68) {$c$};
  \node[bl,left] at (.06,-.21) {$f$};
  \node at (-.28,-.04) {$\delta$};\node at (.18,-.64) {$\gamma$};
 \end{scope}
\end{tikzpicture}%
}
\caption{Triangles denote shrinking and Greek letters label channels. On the left, $a,b$ shrink to $d,e$, which fuse to $c$. On the right, $a,b$ fuse to $f$, which shrinks to $c$. The entries of $\Delta$ give the expansion coefficients in the right-hand basis. Redrawn from Ref.~\cite{Huang2025}.}
\label{fig:delta}\end{figure}
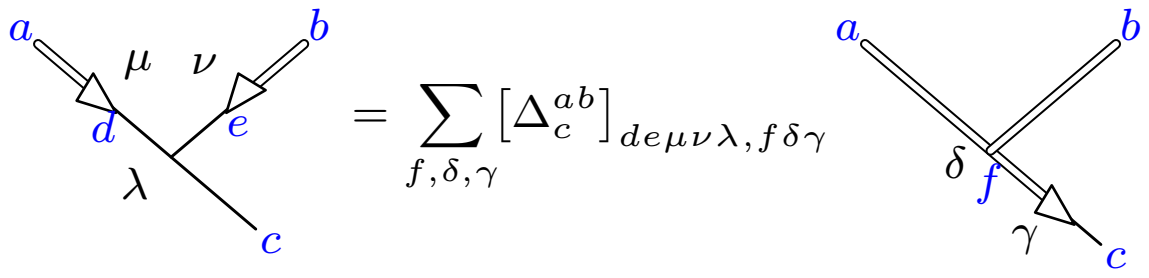

To include shrinking, we introduce a triangular vertex on a line. If an excitation $a$ can shrink to $b$ through $S_b^a$ channels, the corresponding basis states $\ket{a;b,\mu}$ span the shrinking space $V_b^a$~\cite{Huang2025}. In Fig.~\ref{fig:shrinking-new}(b), fusing $\Ll_{100}$ with $\Pp_{001}$ gives either $\Ll_{100}^{001}$ or $\Ll_{100}^{101}$. Both shrink to $\Pp_{001}$. If we shrink the loop first, we obtain either the vacuum or $\Pp_{010}$. Fusing either with $\Pp_{001}$ gives $\Pp_{001}$. Each order gives two channels. The corresponding bases of the same space are related by the unitary matrix $\Delta$ in Fig.~\ref{fig:delta}. In the subscripts, the entries before the comma refer to the left diagram and those after the comma to the right, with Latin letters for intermediate excitations and Greek letters for vertex channels.

\begin{figure}[!htbp]
\centering
\compactdiagram{%
\begin{tikzpicture}[x=1cm,y=1cm,font=\fontsize{8.5}{9.5}\selectfont,line cap=round,line join=round,>={Stealth[length=2mm,width=1.35mm]}]
\begin{scope}[shift={(1,2.75)}]
\draw[line width=.3pt,double=white,double distance=.75pt] (-0.800,0.660)--(-0.697,0.475);
\draw[line width=.35pt] (-0.697,0.475)--(-0.560,0.230);
\begin{scope}[shift={(-0.697,0.475)},rotate=-60.832]\draw[line width=.35pt,fill=white] (.09,0)--(-.09,.075)--(-.09,-.075)--cycle;\end{scope}
\draw[line width=.3pt,double=white,double distance=.75pt] (0.000,0.660)--(-0.034,0.475);
\draw[line width=.35pt] (-0.034,0.475)--(-0.080,0.230);
\begin{scope}[shift={(-0.034,0.475)},rotate=-100.539]\draw[line width=.35pt,fill=white] (.09,0)--(-.09,.075)--(-.09,-.075)--cycle;\end{scope}
\draw[line width=.3pt,double=white,double distance=.75pt] (0.800,0.660)--(0.697,0.475);
\draw[line width=.35pt] (0.697,0.475)--(0.560,0.230);
\begin{scope}[shift={(0.697,0.475)},rotate=-119.168]\draw[line width=.35pt,fill=white] (.09,0)--(-.09,.075)--(-.09,-.075)--cycle;\end{scope}
\draw[line width=.35pt] (-0.560,0.230)--(-0.320,-0.120);
\draw[line width=.35pt] (-0.080,0.230)--(-0.320,-0.120);
\draw[line width=.35pt] (-0.320,-0.120)--(0.100,-0.440);
\draw[line width=.35pt] (0.560,0.230)--(0.100,-0.440);
\draw[line width=.35pt] (0.100,-0.440)--(0.310,-0.640);
\node[text=blue,anchor=center,inner sep=.2pt] at (-0.620,0.055) {$e$};
\node[text=blue,anchor=center,inner sep=.2pt] at (-0.020,0.055) {$f$};
\node[text=blue,anchor=center,inner sep=.2pt] at (0.510,-0.105) {$g$};
\node[text=blue,anchor=center,inner sep=.2pt] at (-0.290,-0.280) {$h$};
\node[text=blue,anchor=center,inner sep=.2pt] at (-0.800,0.790) {$a$};
\node[text=blue,anchor=center,inner sep=.2pt] at (0.000,0.790) {$b$};
\node[text=blue,anchor=center,inner sep=.2pt] at (0.800,0.790) {$c$};
\node[text=blue,anchor=center,inner sep=.2pt] at (0.385,-0.710) {$d$};
\end{scope}
\begin{scope}[shift={(2.65,4.75)}]
\draw[line width=.3pt,double=white,double distance=.75pt] (-0.800,0.660)--(-0.697,0.475);
\draw[line width=.35pt] (-0.697,0.475)--(-0.560,0.230);
\begin{scope}[shift={(-0.697,0.475)},rotate=-60.832]\draw[line width=.35pt,fill=white] (.09,0)--(-.09,.075)--(-.09,-.075)--cycle;\end{scope}
\draw[line width=.3pt,double=white,double distance=.75pt] (0.000,0.660)--(0.034,0.475);
\draw[line width=.35pt] (0.034,0.475)--(0.080,0.230);
\begin{scope}[shift={(0.034,0.475)},rotate=-79.461]\draw[line width=.35pt,fill=white] (.09,0)--(-.09,.075)--(-.09,-.075)--cycle;\end{scope}
\draw[line width=.3pt,double=white,double distance=.75pt] (0.800,0.660)--(0.697,0.475);
\draw[line width=.35pt] (0.697,0.475)--(0.560,0.230);
\begin{scope}[shift={(0.697,0.475)},rotate=-119.168]\draw[line width=.35pt,fill=white] (.09,0)--(-.09,.075)--(-.09,-.075)--cycle;\end{scope}
\draw[line width=.35pt] (0.080,0.230)--(0.320,-0.120);
\draw[line width=.35pt] (0.560,0.230)--(0.320,-0.120);
\draw[line width=.35pt] (-0.560,0.230)--(-0.100,-0.440);
\draw[line width=.35pt] (0.320,-0.120)--(-0.100,-0.440);
\draw[line width=.35pt] (-0.100,-0.440)--(0.110,-0.640);
\node[text=blue,anchor=center,inner sep=.2pt] at (-0.510,-0.105) {$e$};
\node[text=blue,anchor=center,inner sep=.2pt] at (0.020,0.055) {$f$};
\node[text=blue,anchor=center,inner sep=.2pt] at (0.620,0.055) {$g$};
\node[text=blue,anchor=center,inner sep=.2pt] at (0.290,-0.280) {$i$};
\node[text=blue,anchor=center,inner sep=.2pt] at (-0.800,0.790) {$a$};
\node[text=blue,anchor=center,inner sep=.2pt] at (0.000,0.790) {$b$};
\node[text=blue,anchor=center,inner sep=.2pt] at (0.800,0.790) {$c$};
\node[text=blue,anchor=center,inner sep=.2pt] at (0.185,-0.710) {$d$};
\end{scope}
\begin{scope}[shift={(5.35,4.75)}]
\draw[line width=.3pt,double=white,double distance=.75pt] (-0.800,0.660)--(-0.697,0.475);
\draw[line width=.35pt] (-0.697,0.475)--(-0.560,0.230);
\begin{scope}[shift={(-0.697,0.475)},rotate=-60.832]\draw[line width=.35pt,fill=white] (.09,0)--(-.09,.075)--(-.09,-.075)--cycle;\end{scope}
\draw[line width=.3pt,double=white,double distance=.75pt] (0.000,0.660)--(0.400,0.240);
\draw[line width=.3pt,double=white,double distance=.75pt] (0.800,0.660)--(0.400,0.240);
\draw[line width=.3pt,double=white,double distance=.75pt] (0.400,0.240)--(0.305,0.085);
\draw[line width=.35pt] (0.305,0.085)--(0.180,-0.120);
\begin{scope}[shift={(0.305,0.085)},rotate=-121.430]\draw[line width=.35pt,fill=white] (.09,0)--(-.09,.075)--(-.09,-.075)--cycle;\end{scope}
\draw[line width=.35pt] (-0.560,0.230)--(-0.120,-0.440);
\draw[line width=.35pt] (0.180,-0.120)--(-0.120,-0.440);
\draw[line width=.35pt] (-0.120,-0.440)--(0.090,-0.640);
\node[text=blue,anchor=center,inner sep=.2pt] at (-0.520,-0.105) {$e$};
\node[text=blue,anchor=center,inner sep=.2pt] at (0.720,0.150) {$j$};
\node[text=blue,anchor=center,inner sep=.2pt] at (0.210,-0.280) {$i$};
\node[text=blue,anchor=center,inner sep=.2pt] at (-0.800,0.790) {$a$};
\node[text=blue,anchor=center,inner sep=.2pt] at (0.000,0.790) {$b$};
\node[text=blue,anchor=center,inner sep=.2pt] at (0.800,0.790) {$c$};
\node[text=blue,anchor=center,inner sep=.2pt] at (0.165,-0.710) {$d$};
\end{scope}
\begin{scope}[shift={(7,2.75)}]
\draw[line width=.3pt,double=white,double distance=.75pt] (0.000,0.660)--(0.400,0.210);
\draw[line width=.3pt,double=white,double distance=.75pt] (0.800,0.660)--(0.400,0.210);
\draw[line width=.3pt,double=white,double distance=.75pt] (-0.800,0.660)--(-0.060,-0.220);
\draw[line width=.3pt,double=white,double distance=.75pt] (0.400,0.210)--(-0.060,-0.220);
\draw[line width=.3pt,double=white,double distance=.75pt] (-0.060,-0.220)--(0.082,-0.405);
\draw[line width=.35pt] (0.082,-0.405)--(0.270,-0.650);
\begin{scope}[shift={(0.082,-0.405)},rotate=-52.496]\draw[line width=.35pt,fill=white] (.09,0)--(-.09,.075)--(-.09,-.075)--cycle;\end{scope}
\node[text=blue,anchor=center,inner sep=.2pt] at (0.350,-0.005) {$j$};
\node[text=blue,anchor=center,inner sep=.2pt] at (-0.260,-0.190) {$k$};
\node[text=blue,anchor=center,inner sep=.2pt] at (-0.800,0.790) {$a$};
\node[text=blue,anchor=center,inner sep=.2pt] at (0.000,0.790) {$b$};
\node[text=blue,anchor=center,inner sep=.2pt] at (0.800,0.790) {$c$};
\node[text=blue,anchor=center,inner sep=.2pt] at (0.345,-0.720) {$d$};
\end{scope}
\begin{scope}[shift={(5.35,0.75)}]
\draw[line width=.3pt,double=white,double distance=.75pt] (-0.800,0.660)--(-0.400,0.210);
\draw[line width=.3pt,double=white,double distance=.75pt] (0.000,0.660)--(-0.400,0.210);
\draw[line width=.3pt,double=white,double distance=.75pt] (-0.400,0.210)--(0.060,-0.220);
\draw[line width=.3pt,double=white,double distance=.75pt] (0.800,0.660)--(0.060,-0.220);
\draw[line width=.3pt,double=white,double distance=.75pt] (0.060,-0.220)--(0.202,-0.405);
\draw[line width=.35pt] (0.202,-0.405)--(0.390,-0.650);
\begin{scope}[shift={(0.202,-0.405)},rotate=-52.496]\draw[line width=.35pt,fill=white] (.09,0)--(-.09,.075)--(-.09,-.075)--cycle;\end{scope}
\node[text=blue,anchor=center,inner sep=.2pt] at (-0.350,-0.005) {$t$};
\node[text=blue,anchor=center,inner sep=.2pt] at (-0.120,-0.220) {$k$};
\node[text=blue,anchor=center,inner sep=.2pt] at (-0.800,0.790) {$a$};
\node[text=blue,anchor=center,inner sep=.2pt] at (0.000,0.790) {$b$};
\node[text=blue,anchor=center,inner sep=.2pt] at (0.800,0.790) {$c$};
\node[text=blue,anchor=center,inner sep=.2pt] at (0.465,-0.720) {$d$};
\end{scope}
\begin{scope}[shift={(2.65,0.75)}]
\draw[line width=.3pt,double=white,double distance=.75pt] (-0.800,0.660)--(-0.400,0.240);
\draw[line width=.3pt,double=white,double distance=.75pt] (0.000,0.660)--(-0.400,0.240);
\draw[line width=.3pt,double=white,double distance=.75pt] (-0.400,0.240)--(-0.305,0.085);
\draw[line width=.35pt] (-0.305,0.085)--(-0.180,-0.120);
\begin{scope}[shift={(-0.305,0.085)},rotate=-58.570]\draw[line width=.35pt,fill=white] (.09,0)--(-.09,.075)--(-.09,-.075)--cycle;\end{scope}
\draw[line width=.3pt,double=white,double distance=.75pt] (0.800,0.660)--(0.697,0.475);
\draw[line width=.35pt] (0.697,0.475)--(0.560,0.230);
\begin{scope}[shift={(0.697,0.475)},rotate=-119.168]\draw[line width=.35pt,fill=white] (.09,0)--(-.09,.075)--(-.09,-.075)--cycle;\end{scope}
\draw[line width=.35pt] (-0.180,-0.120)--(0.120,-0.440);
\draw[line width=.35pt] (0.560,0.230)--(0.120,-0.440);
\draw[line width=.35pt] (0.120,-0.440)--(0.330,-0.640);
\node[text=blue,anchor=center,inner sep=.2pt] at (-0.720,0.150) {$t$};
\node[text=blue,anchor=center,inner sep=.2pt] at (-0.210,-0.280) {$h$};
\node[text=blue,anchor=center,inner sep=.2pt] at (0.520,-0.105) {$g$};
\node[text=blue,anchor=center,inner sep=.2pt] at (-0.800,0.790) {$a$};
\node[text=blue,anchor=center,inner sep=.2pt] at (0.000,0.790) {$b$};
\node[text=blue,anchor=center,inner sep=.2pt] at (0.800,0.790) {$c$};
\node[text=blue,anchor=center,inner sep=.2pt] at (0.405,-0.710) {$d$};
\end{scope}
\draw[->,line width=.72pt] (1.900,3.650)--(2.300,4.050);
\node[font=\fontsize{10}{11}\selectfont,text=black,anchor=center,inner sep=.2pt] at (1.300,3.950) {$F_d^{efg}$};
\draw[->,line width=.72pt] (3.590,4.420)--(4.400,4.420);
\node[font=\fontsize{10}{11}\selectfont,text=black,anchor=center,inner sep=.2pt] at (4.000,4.730) {$\Delta{}_{i}^{bc}$};
\draw[->,line width=.72pt] (6.100,4.000)--(6.500,3.600);
\node[font=\fontsize{10}{11}\selectfont,text=black,anchor=center,inner sep=.2pt] at (6.980,3.950) {$\Delta{}_{d}^{aj}$};
\draw[->,line width=.72pt] (1.650,2.100)--(2.050,1.750);
\node[font=\fontsize{10}{11}\selectfont,text=black,anchor=center,inner sep=.2pt] at (1.100,1.720) {$\Delta{}_{h}^{ab}$};
\draw[->,line width=.72pt] (3.590,0.480)--(4.400,0.480);
\node[font=\fontsize{10}{11}\selectfont,text=black,anchor=center,inner sep=.2pt] at (4.000,0.800) {$\Delta{}_{d}^{tc}$};
\draw[->,line width=.72pt] (6.350,1.750)--(6.750,2.100);
\node[font=\fontsize{10}{11}\selectfont,text=black,anchor=center,inner sep=.2pt] at (7.100,1.720) {$F_k^{abc}$};
\end{tikzpicture}%
}
\caption{The shrinking--fusion hexagon in three spatial dimensions. Each triangle marks a shrinking step from a double to a single line. $F$ changes the fusion order and $\Delta$ interchanges shrinking and fusion. Both paths give the same basis transformation. Multiplicities and intermediate sums are omitted. Redrawn from Ref.~\cite{Huang2025}.}
\label{fig:hex}\end{figure}
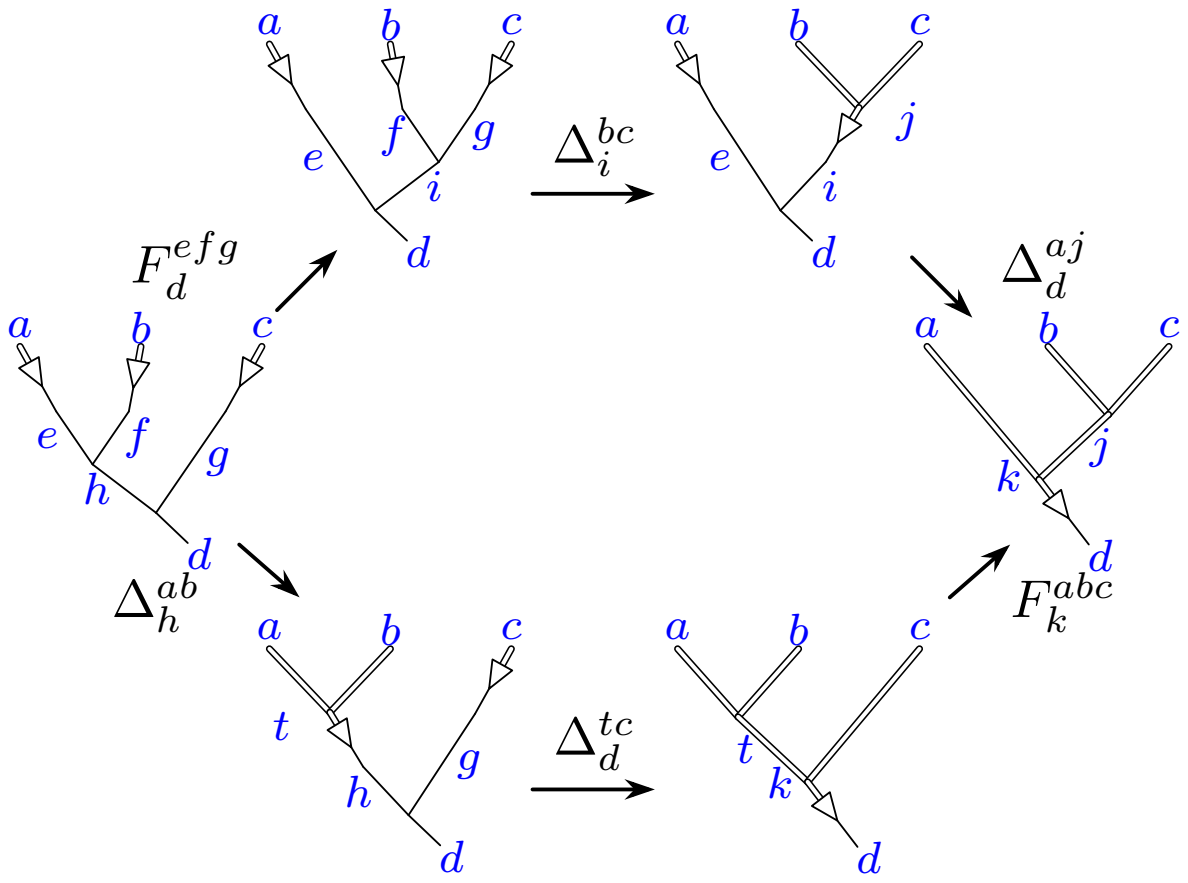

In Fig.~\ref{fig:hex}, the upper path recouples the three shrinking products with $F$, followed by two $\Delta$ moves, while the lower path uses two $\Delta$ moves before recoupling the inputs with $F$. Summing over intermediate channels gives the same amplitude for fixed initial and final channels. The resulting shrinking--fusion hexagon equation~\cite{Huang2025} constrains the basis transformations, whereas Eq.~\eqref{eq:ns-new} constrains the channel counts.

In four spatial dimensions, a toroidal membrane can shrink in two steps. All four paths in Fig.~\ref{fig:torusfour} end in the vacuum and are distinguished by the excitation left after the first step. Two triangular vertices mark the successive shrinking steps, and the edge between them carries the intermediate excitation. With initial membrane $a$, intermediate excitation $b$, and final charge $c$, the two-step shrinking space is $\bigoplus_b V_c^b\otimes V_b^a$~\cite{Huang2023,Huang2025}.

\begin{figure}[!htbp]
\centering
\compactdiagram{%
% Forward basis expansion from the original diagram.
\begin{tikzpicture}[x=1cm,y=1cm,line cap=round,line join=round,
 font=\fontsize{8.5}{9.5}\selectfont,
 bd/.style={line width=.36pt,double=white,double distance=1.1pt},
 bt/.style={line width=.36pt,double=white,double distance=1.7pt},
 bs/.style={line width=.52pt},
 bl/.style={text=blue,inner sep=.4pt},
 pics/btri/.style={code={\path[draw=black,fill=white,line width=.45pt]
  (.10,-.10)--(-.13,-.03)--(-.03,.13)--cycle;}}]
 % Shrink each input twice, then fuse.
 \begin{scope}[shift={(1.08,1.79)},yscale=.85]
  \draw[bt] (-.92,.92)--(-.64,.64);\draw[line width=.36pt] (-.92,.92)--(-.64,.64);
  \draw[bt] (.92,.92)--(.64,.64);\draw[line width=.36pt] (.92,.92)--(.64,.64);
  \draw[bd] (-.64,.64)--(-.30,.30);\draw[bd] (.64,.64)--(.30,.30);
  \draw[bs] (-.30,.30)--(0,0)--(.45,-.45);\draw[bs] (.30,.30)--(0,0);
  \pic at (-.64,.64) {btri};\pic[rotate=-90] at (.64,.64) {btri};
  \pic at (-.30,.30) {btri};\pic[rotate=-90] at (.30,.30) {btri};
  \node[bl,above left] at (-.92,.92) {$a$};\node[bl,above right] at (.92,.92) {$b$};
  \node[bl,below right] at (.45,-.45) {$c$};
  \node[bl,left] at (-.57,.43) {$d$};\node[bl,right] at (.57,.43) {$e$};
  \node[bl,left] at (-.25,.02) {$f$};\node[bl,right] at (.25,.10) {$g$};
  \node at (-.91,.54) {$\mu$};\node (leftnu) at (.91,.54) {$\nu$};
  \node at (-.60,.14) {$\rho$};\node at (.60,.14) {$\sigma$};\node at (-.24,-.22) {$\eta$};
 \end{scope}
 \coordinate (eqlevel) at (0,1.94);
 \node[anchor=west,inner sep=0pt,xshift=3pt] (basischange) at (leftnu.east |- eqlevel) {$=\displaystyle\sum_{\substack{h,i,\lambda,\\\tau,\omega}}\!\bigl[{\Delta^2}^{ab}_{c}\bigr]_{defg\mu\nu\rho\sigma\eta,hi\lambda\tau\omega}$};
 % Fuse first, then shrink twice.
 \begin{scope}[shift={(basischange.east)},shift={(.80,.03)},yscale=.85]
  \draw[bt] (-.72,.72)--(0,0)--(.28,-.28);\draw[line width=.36pt] (-.72,.72)--(0,0)--(.28,-.28);
  \draw[bt] (.72,.72)--(0,0);\draw[line width=.36pt] (.72,.72)--(0,0);
  \draw[bd] (.28,-.28)--(.62,-.62);\draw[bs] (.62,-.62)--(.90,-.90);
  \pic at (.28,-.28) {btri};\pic at (.62,-.62) {btri};
  \node[bl,above left] at (-.72,.72) {$a$};\node[bl,above right] at (.72,.72) {$b$};
  \node[bl,below right] at (.90,-.90) {$c$};
  \node[bl,left] at (-.02,-.16) {$h$};\node[bl,left] at (.33,-.50) {$i$};
  \node at (-.28,.04) {$\lambda$};\node at (.54,-.16) {$\tau$};\node at (.88,-.50) {$\omega$};
 \end{scope}
\end{tikzpicture}%
}
\caption{Hierarchical shrinking in four spatial dimensions. The $\Delta^2$ matrix relates two bases for output $c$. Excitations $a,b$ shrink twice before fusion (left) or fuse first (right). Triangles mark the two shrinking steps, from triple to double to single lines. Greek letters label channels. Redrawn from Ref.~\cite{Huang2025}.}
\label{fig:delta2}\end{figure}
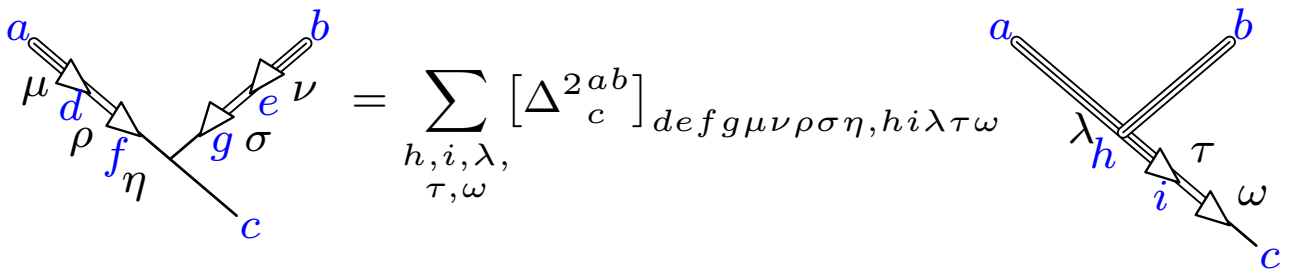

In $(4+1)$ dimensions the triple, double, and single lines in Fig.~\ref{fig:delta2} take labels from $\Phi_0^5$, $\Phi_1^5$, and $\Phi_2^5$, respectively. The initial set contains the vacuum, particles, loops, and membranes; some loops can remain after one shrinking step, while after two steps only particles and the vacuum remain. The matrix $\Delta^2$ relates the two bases obtained by fusing before or after the two shrinking steps. The superscript counts these steps.

\begin{figure}[!htbp]
\centering
\compactdiagram{%
\begin{tikzpicture}[x=1cm,y=1cm,font=\fontsize{8.5}{9.5}\selectfont,line cap=round,line join=round,>={Stealth[length=2mm,width=1.35mm]}]
\begin{scope}[shift={(1.03,2.75)}]
\draw[line width=1.85pt] (-0.800,0.660)--(-0.697,0.475);\draw[white,line width=1.15pt] (-0.800,0.660)--(-0.697,0.475);\draw[line width=.35pt] (-0.800,0.660)--(-0.697,0.475);
\draw[line width=.35pt] (-0.697,0.475)--(-0.560,0.230);
\begin{scope}[shift={(-0.697,0.475)},rotate=-60.832]\draw[line width=.38pt,fill=white] (.12,0)--(-.12,.105)--(-.12,-.105)--cycle;\draw[line width=.35pt] (-.075,.082)--(.033,0)--(-.075,-.082);\end{scope}
\node[text=blue,anchor=center,inner sep=.2pt] at (-0.997,0.485) {$m$};
\draw[line width=1.85pt] (0.000,0.660)--(-0.034,0.475);\draw[white,line width=1.15pt] (0.000,0.660)--(-0.034,0.475);\draw[line width=.35pt] (0.000,0.660)--(-0.034,0.475);
\draw[line width=.35pt] (-0.034,0.475)--(-0.080,0.230);
\begin{scope}[shift={(-0.034,0.475)},rotate=-100.539]\draw[line width=.38pt,fill=white] (.12,0)--(-.12,.105)--(-.12,-.105)--cycle;\draw[line width=.35pt] (-.075,.082)--(.033,0)--(-.075,-.082);\end{scope}
\node[text=blue,anchor=center,inner sep=.2pt] at (0.266,0.485) {$n$};
\draw[line width=1.85pt] (0.800,0.660)--(0.697,0.475);\draw[white,line width=1.15pt] (0.800,0.660)--(0.697,0.475);\draw[line width=.35pt] (0.800,0.660)--(0.697,0.475);
\draw[line width=.35pt] (0.697,0.475)--(0.560,0.230);
\begin{scope}[shift={(0.697,0.475)},rotate=-119.168]\draw[line width=.38pt,fill=white] (.12,0)--(-.12,.105)--(-.12,-.105)--cycle;\draw[line width=.35pt] (-.075,.082)--(.033,0)--(-.075,-.082);\end{scope}
\node[text=blue,anchor=center,inner sep=.2pt] at (0.997,0.485) {$p$};
\draw[line width=.35pt] (-0.560,0.230)--(-0.320,-0.120);
\draw[line width=.35pt] (-0.080,0.230)--(-0.320,-0.120);
\draw[line width=.35pt] (-0.320,-0.120)--(0.100,-0.440);
\draw[line width=.35pt] (0.560,0.230)--(0.100,-0.440);
\draw[line width=.35pt] (0.100,-0.440)--(0.310,-0.640);
\node[text=blue,anchor=center,inner sep=.2pt] at (-0.620,0.055) {$e$};
\node[text=blue,anchor=center,inner sep=.2pt] at (-0.020,0.055) {$f$};
\node[text=blue,anchor=center,inner sep=.2pt] at (0.510,-0.105) {$g$};
\node[text=blue,anchor=center,inner sep=.2pt] at (-0.290,-0.280) {$h$};
\node[text=blue,anchor=center,inner sep=.2pt] at (-0.800,0.790) {$a$};
\node[text=blue,anchor=center,inner sep=.2pt] at (0.000,0.790) {$b$};
\node[text=blue,anchor=center,inner sep=.2pt] at (0.800,0.790) {$c$};
\node[text=blue,anchor=center,inner sep=.2pt] at (0.385,-0.710) {$d$};
\end{scope}
\begin{scope}[shift={(2.65,4.75)}]
\draw[line width=1.85pt] (-0.800,0.660)--(-0.697,0.475);\draw[white,line width=1.15pt] (-0.800,0.660)--(-0.697,0.475);\draw[line width=.35pt] (-0.800,0.660)--(-0.697,0.475);
\draw[line width=.35pt] (-0.697,0.475)--(-0.560,0.230);
\begin{scope}[shift={(-0.697,0.475)},rotate=-60.832]\draw[line width=.38pt,fill=white] (.12,0)--(-.12,.105)--(-.12,-.105)--cycle;\draw[line width=.35pt] (-.075,.082)--(.033,0)--(-.075,-.082);\end{scope}
\node[text=blue,anchor=center,inner sep=.2pt] at (-0.997,0.485) {$m$};
\draw[line width=1.85pt] (0.000,0.660)--(0.034,0.475);\draw[white,line width=1.15pt] (0.000,0.660)--(0.034,0.475);\draw[line width=.35pt] (0.000,0.660)--(0.034,0.475);
\draw[line width=.35pt] (0.034,0.475)--(0.080,0.230);
\begin{scope}[shift={(0.034,0.475)},rotate=-79.461]\draw[line width=.38pt,fill=white] (.12,0)--(-.12,.105)--(-.12,-.105)--cycle;\draw[line width=.35pt] (-.075,.082)--(.033,0)--(-.075,-.082);\end{scope}
\node[text=blue,anchor=center,inner sep=.2pt] at (-0.266,0.485) {$n$};
\draw[line width=1.85pt] (0.800,0.660)--(0.697,0.475);\draw[white,line width=1.15pt] (0.800,0.660)--(0.697,0.475);\draw[line width=.35pt] (0.800,0.660)--(0.697,0.475);
\draw[line width=.35pt] (0.697,0.475)--(0.560,0.230);
\begin{scope}[shift={(0.697,0.475)},rotate=-119.168]\draw[line width=.38pt,fill=white] (.12,0)--(-.12,.105)--(-.12,-.105)--cycle;\draw[line width=.35pt] (-.075,.082)--(.033,0)--(-.075,-.082);\end{scope}
\node[text=blue,anchor=center,inner sep=.2pt] at (0.997,0.485) {$p$};
\draw[line width=.35pt] (0.080,0.230)--(0.320,-0.120);
\draw[line width=.35pt] (0.560,0.230)--(0.320,-0.120);
\draw[line width=.35pt] (-0.560,0.230)--(-0.100,-0.440);
\draw[line width=.35pt] (0.320,-0.120)--(-0.100,-0.440);
\draw[line width=.35pt] (-0.100,-0.440)--(0.110,-0.640);
\node[text=blue,anchor=center,inner sep=.2pt] at (-0.510,-0.105) {$e$};
\node[text=blue,anchor=center,inner sep=.2pt] at (0.020,0.055) {$f$};
\node[text=blue,anchor=center,inner sep=.2pt] at (0.620,0.055) {$g$};
\node[text=blue,anchor=center,inner sep=.2pt] at (0.290,-0.280) {$i$};
\node[text=blue,anchor=center,inner sep=.2pt] at (-0.800,0.790) {$a$};
\node[text=blue,anchor=center,inner sep=.2pt] at (0.000,0.790) {$b$};
\node[text=blue,anchor=center,inner sep=.2pt] at (0.800,0.790) {$c$};
\node[text=blue,anchor=center,inner sep=.2pt] at (0.185,-0.710) {$d$};
\end{scope}
\begin{scope}[shift={(5.35,4.75)}]
\draw[line width=1.85pt] (-0.800,0.660)--(-0.697,0.475);\draw[white,line width=1.15pt] (-0.800,0.660)--(-0.697,0.475);\draw[line width=.35pt] (-0.800,0.660)--(-0.697,0.475);
\draw[line width=.35pt] (-0.697,0.475)--(-0.560,0.230);
\begin{scope}[shift={(-0.697,0.475)},rotate=-60.832]\draw[line width=.38pt,fill=white] (.12,0)--(-.12,.105)--(-.12,-.105)--cycle;\draw[line width=.35pt] (-.075,.082)--(.033,0)--(-.075,-.082);\end{scope}
\node[text=blue,anchor=center,inner sep=.2pt] at (-0.997,0.485) {$m$};
\draw[line width=1.85pt] (0.000,0.660)--(0.400,0.240);\draw[white,line width=1.15pt] (0.000,0.660)--(0.400,0.240);\draw[line width=.35pt] (0.000,0.660)--(0.400,0.240);
\draw[line width=1.85pt] (0.800,0.660)--(0.400,0.240);\draw[white,line width=1.15pt] (0.800,0.660)--(0.400,0.240);\draw[line width=.35pt] (0.800,0.660)--(0.400,0.240);
\draw[line width=1.85pt] (0.400,0.240)--(0.305,0.085);\draw[white,line width=1.15pt] (0.400,0.240)--(0.305,0.085);\draw[line width=.35pt] (0.400,0.240)--(0.305,0.085);
\draw[line width=.35pt] (0.305,0.085)--(0.180,-0.120);
\begin{scope}[shift={(0.305,0.085)},rotate=-121.430]\draw[line width=.38pt,fill=white] (.12,0)--(-.12,.105)--(-.12,-.105)--cycle;\draw[line width=.35pt] (-.075,.082)--(.033,0)--(-.075,-.082);\end{scope}
\node[text=blue,anchor=center,inner sep=.2pt] at (0.085,0.145) {$q$};
\draw[line width=.35pt] (-0.560,0.230)--(-0.120,-0.440);
\draw[line width=.35pt] (0.180,-0.120)--(-0.120,-0.440);
\draw[line width=.35pt] (-0.120,-0.440)--(0.090,-0.640);
\node[text=blue,anchor=center,inner sep=.2pt] at (-0.520,-0.105) {$e$};
\node[text=blue,anchor=center,inner sep=.2pt] at (0.720,0.150) {$j$};
\node[text=blue,anchor=center,inner sep=.2pt] at (0.210,-0.280) {$i$};
\node[text=blue,anchor=center,inner sep=.2pt] at (-0.800,0.790) {$a$};
\node[text=blue,anchor=center,inner sep=.2pt] at (0.000,0.790) {$b$};
\node[text=blue,anchor=center,inner sep=.2pt] at (0.800,0.790) {$c$};
\node[text=blue,anchor=center,inner sep=.2pt] at (0.165,-0.710) {$d$};
\end{scope}
\begin{scope}[shift={(6.97,2.75)}]
\draw[line width=1.85pt] (0.000,0.660)--(0.400,0.210);\draw[white,line width=1.15pt] (0.000,0.660)--(0.400,0.210);\draw[line width=.35pt] (0.000,0.660)--(0.400,0.210);
\draw[line width=1.85pt] (0.800,0.660)--(0.400,0.210);\draw[white,line width=1.15pt] (0.800,0.660)--(0.400,0.210);\draw[line width=.35pt] (0.800,0.660)--(0.400,0.210);
\draw[line width=1.85pt] (-0.800,0.660)--(-0.060,-0.220);\draw[white,line width=1.15pt] (-0.800,0.660)--(-0.060,-0.220);\draw[line width=.35pt] (-0.800,0.660)--(-0.060,-0.220);
\draw[line width=1.85pt] (0.400,0.210)--(-0.060,-0.220);\draw[white,line width=1.15pt] (0.400,0.210)--(-0.060,-0.220);\draw[line width=.35pt] (0.400,0.210)--(-0.060,-0.220);
\draw[line width=1.85pt] (-0.060,-0.220)--(0.082,-0.405);\draw[white,line width=1.15pt] (-0.060,-0.220)--(0.082,-0.405);\draw[line width=.35pt] (-0.060,-0.220)--(0.082,-0.405);
\draw[line width=.35pt] (0.082,-0.405)--(0.270,-0.650);
\begin{scope}[shift={(0.082,-0.405)},rotate=-52.496]\draw[line width=.38pt,fill=white] (.12,0)--(-.12,.105)--(-.12,-.105)--cycle;\draw[line width=.35pt] (-.075,.082)--(.033,0)--(-.075,-.082);\end{scope}
\node[text=blue,anchor=center,inner sep=.2pt] at (-0.228,-0.465) {$r$};
\node[text=blue,anchor=center,inner sep=.2pt] at (0.350,-0.005) {$j$};
\node[text=blue,anchor=center,inner sep=.2pt] at (-0.260,-0.190) {$k$};
\node[text=blue,anchor=center,inner sep=.2pt] at (-0.800,0.790) {$a$};
\node[text=blue,anchor=center,inner sep=.2pt] at (0.000,0.790) {$b$};
\node[text=blue,anchor=center,inner sep=.2pt] at (0.800,0.790) {$c$};
\node[text=blue,anchor=center,inner sep=.2pt] at (0.345,-0.720) {$d$};
\end{scope}
\begin{scope}[shift={(5.35,0.75)}]
\draw[line width=1.85pt] (-0.800,0.660)--(-0.400,0.210);\draw[white,line width=1.15pt] (-0.800,0.660)--(-0.400,0.210);\draw[line width=.35pt] (-0.800,0.660)--(-0.400,0.210);
\draw[line width=1.85pt] (0.000,0.660)--(-0.400,0.210);\draw[white,line width=1.15pt] (0.000,0.660)--(-0.400,0.210);\draw[line width=.35pt] (0.000,0.660)--(-0.400,0.210);
\draw[line width=1.85pt] (-0.400,0.210)--(0.060,-0.220);\draw[white,line width=1.15pt] (-0.400,0.210)--(0.060,-0.220);\draw[line width=.35pt] (-0.400,0.210)--(0.060,-0.220);
\draw[line width=1.85pt] (0.800,0.660)--(0.060,-0.220);\draw[white,line width=1.15pt] (0.800,0.660)--(0.060,-0.220);\draw[line width=.35pt] (0.800,0.660)--(0.060,-0.220);
\draw[line width=1.85pt] (0.060,-0.220)--(0.202,-0.405);\draw[white,line width=1.15pt] (0.060,-0.220)--(0.202,-0.405);\draw[line width=.35pt] (0.060,-0.220)--(0.202,-0.405);
\draw[line width=.35pt] (0.202,-0.405)--(0.390,-0.650);
\begin{scope}[shift={(0.202,-0.405)},rotate=-52.496]\draw[line width=.38pt,fill=white] (.12,0)--(-.12,.105)--(-.12,-.105)--cycle;\draw[line width=.35pt] (-.075,.082)--(.033,0)--(-.075,-.082);\end{scope}
\node[text=blue,anchor=center,inner sep=.2pt] at (-0.108,-0.465) {$r$};
\node[text=blue,anchor=center,inner sep=.2pt] at (-0.350,-0.005) {$t$};
\node[text=blue,anchor=center,inner sep=.2pt] at (-0.120,-0.220) {$k$};
\node[text=blue,anchor=center,inner sep=.2pt] at (-0.800,0.790) {$a$};
\node[text=blue,anchor=center,inner sep=.2pt] at (0.000,0.790) {$b$};
\node[text=blue,anchor=center,inner sep=.2pt] at (0.800,0.790) {$c$};
\node[text=blue,anchor=center,inner sep=.2pt] at (0.465,-0.720) {$d$};
\end{scope}
\begin{scope}[shift={(2.65,0.75)}]
\draw[line width=1.85pt] (-0.800,0.660)--(-0.400,0.240);\draw[white,line width=1.15pt] (-0.800,0.660)--(-0.400,0.240);\draw[line width=.35pt] (-0.800,0.660)--(-0.400,0.240);
\draw[line width=1.85pt] (0.000,0.660)--(-0.400,0.240);\draw[white,line width=1.15pt] (0.000,0.660)--(-0.400,0.240);\draw[line width=.35pt] (0.000,0.660)--(-0.400,0.240);
\draw[line width=1.85pt] (-0.400,0.240)--(-0.305,0.085);\draw[white,line width=1.15pt] (-0.400,0.240)--(-0.305,0.085);\draw[line width=.35pt] (-0.400,0.240)--(-0.305,0.085);
\draw[line width=.35pt] (-0.305,0.085)--(-0.180,-0.120);
\begin{scope}[shift={(-0.305,0.085)},rotate=-58.570]\draw[line width=.38pt,fill=white] (.12,0)--(-.12,.105)--(-.12,-.105)--cycle;\draw[line width=.35pt] (-.075,.082)--(.033,0)--(-.075,-.082);\end{scope}
\node[text=blue,anchor=center,inner sep=.2pt] at (-0.085,0.145) {$s$};
\draw[line width=1.85pt] (0.800,0.660)--(0.697,0.475);\draw[white,line width=1.15pt] (0.800,0.660)--(0.697,0.475);\draw[line width=.35pt] (0.800,0.660)--(0.697,0.475);
\draw[line width=.35pt] (0.697,0.475)--(0.560,0.230);
\begin{scope}[shift={(0.697,0.475)},rotate=-119.168]\draw[line width=.38pt,fill=white] (.12,0)--(-.12,.105)--(-.12,-.105)--cycle;\draw[line width=.35pt] (-.075,.082)--(.033,0)--(-.075,-.082);\end{scope}
\node[text=blue,anchor=center,inner sep=.2pt] at (0.997,0.485) {$p$};
\draw[line width=.35pt] (-0.180,-0.120)--(0.120,-0.440);
\draw[line width=.35pt] (0.560,0.230)--(0.120,-0.440);
\draw[line width=.35pt] (0.120,-0.440)--(0.330,-0.640);
\node[text=blue,anchor=center,inner sep=.2pt] at (-0.720,0.150) {$t$};
\node[text=blue,anchor=center,inner sep=.2pt] at (-0.210,-0.280) {$h$};
\node[text=blue,anchor=center,inner sep=.2pt] at (0.520,-0.105) {$g$};
\node[text=blue,anchor=center,inner sep=.2pt] at (-0.800,0.790) {$a$};
\node[text=blue,anchor=center,inner sep=.2pt] at (0.000,0.790) {$b$};
\node[text=blue,anchor=center,inner sep=.2pt] at (0.800,0.790) {$c$};
\node[text=blue,anchor=center,inner sep=.2pt] at (0.405,-0.710) {$d$};
\end{scope}
\draw[->,line width=.72pt] (1.900,3.650)--(2.300,4.050);
\node[font=\fontsize{10}{11}\selectfont,text=black,anchor=center,inner sep=.2pt] at (1.300,3.950) {$F_d^{efg}$};
\draw[->,line width=.72pt] (3.590,4.420)--(4.400,4.420);
\node[font=\fontsize{10}{11}\selectfont,text=black,anchor=center,inner sep=.2pt] at (4.000,4.730) {$\Delta^2{}_{i}^{bc}$};
\draw[->,line width=.72pt] (6.100,4.000)--(6.500,3.600);
\node[font=\fontsize{10}{11}\selectfont,text=black,anchor=center,inner sep=.2pt] at (6.980,3.950) {$\Delta^2{}_{d}^{aj}$};
\draw[->,line width=.72pt] (1.650,2.100)--(2.050,1.750);
\node[font=\fontsize{10}{11}\selectfont,text=black,anchor=center,inner sep=.2pt] at (1.100,1.720) {$\Delta^2{}_{h}^{ab}$};
\draw[->,line width=.72pt] (3.590,0.480)--(4.400,0.480);
\node[font=\fontsize{10}{11}\selectfont,text=black,anchor=center,inner sep=.2pt] at (4.000,0.800) {$\Delta^2{}_{d}^{tc}$};
\draw[->,line width=.72pt] (6.350,1.750)--(6.750,2.100);
\node[font=\fontsize{10}{11}\selectfont,text=black,anchor=center,inner sep=.2pt] at (7.100,1.720) {$F_k^{abc}$};
\end{tikzpicture}%
}
\caption{The hierarchical shrinking--fusion hexagon in four spatial dimensions. Each nested triangle represents two shrinking steps. Labels such as $m,n,p$ identify intermediate excitations. The upper path starts with an $F$ move (reordering fusion), while the lower path starts with a $\Delta^2$ move (interchanging fusion and two shrinking steps). Both yield the same basis transformation. Multiplicity labels and intermediate sums are omitted. Redrawn from Ref.~\cite{Huang2025}.}
\label{fig:hhex}\end{figure}
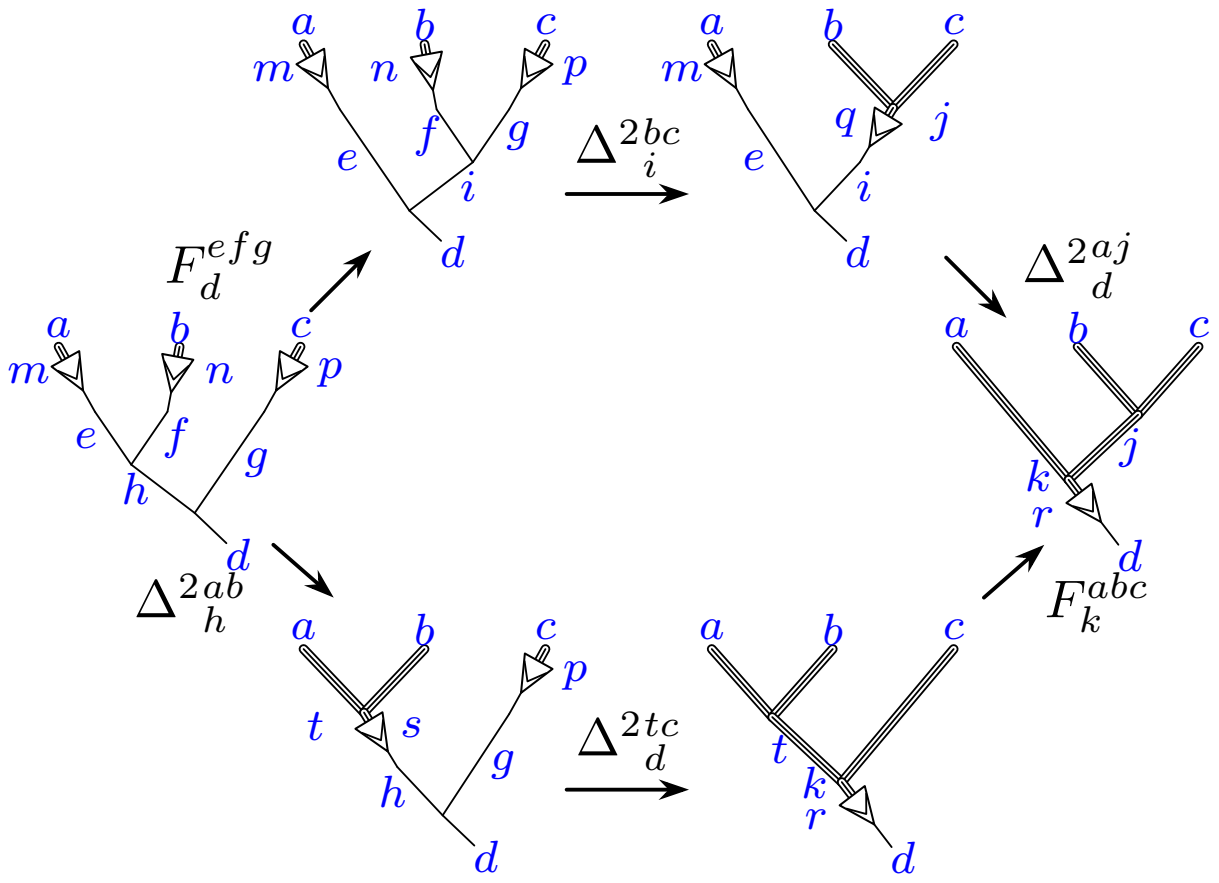

For three inputs, the two paths in Fig.~\ref{fig:hhex} give the hierarchical shrinking--fusion hexagon equation, which relates $F$ and $\Delta^2$~\cite{Huang2025}.

\subsection{Field-theoretic construction of non-invertible symmetry operators and a mixed anomaly}\label{sec:aux-line}

The expression for the charge operator $W_e(\gamma,D)$ involves both a path $\gamma$ and a surface $D$ bounded by it. In Eq.~\eqref{eq:loop100-op}, a holonomy projector involves a curve $\gamma$ on the world sheet $\sigma$ of the flux loop. Identifying a symmetry generator requires knowing its support and how it behaves under deformations. In $D$ spacetime dimensions, a $p$-form symmetry generator is supported on a closed submanifold of codimension $p+1$, and its correlators are invariant under smooth deformations that do not cross charged operators. In $(3+1)$ dimensions, a topological line generates a two-form symmetry and a topological surface generates a one-form symmetry~\cite{Gaiotto2015,bgMcGreevy2023Generalized,LuoWangWang2024Lectures}. A simple generator is non-invertible if its fusion with its conjugate has channels besides the vacuum~\cite{ChangEtAl2019DefectLines,bgHeidenreichEtAl2021NonInvertible,Shao2023TASI,bgSchaferNameki2024NonInvertible}.

Let $\gamma$ be the closed world line of a unit charge under the third gauge factor $\ZZ_{N_3}$. In the $(\ZZ_2)^3$ model of Sec.~\ref{sec:fusion-processes}, we denoted this particle by $\Pp_{001}$. Following Ref.~\cite{ZhangSymmetry2026}, we write $a^I,b^I$ for the fields $A^I,B^I$ in Eq.~\eqref{eq:aab-new} and $q$ for the coupling $\kappa$. Products of forms denote wedge products. Varying $b^3$ gives the equation of motion $(N_3/2\pi)\dd a^3+q\,a^1a^2=0$.

The bare Wilson factor $\ee^{\ii\int_\gamma a^3}$ varies under a gauge transformation, and the equation of motion suggests attaching a surface $\Sigma$ bounded by $\gamma$ to form
\begin{equation}
 \ee^{\ii\left(\int_\gamma a^3+\int_\Sigma\frac{2\pi q}{N_3}a^1a^2\right)},
 \qquad \partial\Sigma=\gamma .
 \label{eq:line-filling}
\end{equation}

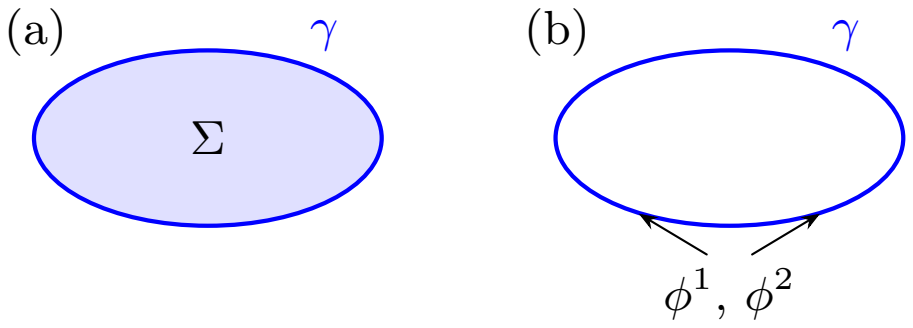
\begin{figure}[!htbp]\centering
\begin{tikzpicture}[review figure]
 \begin{scope}
 \fill[figblue!12] (0,0) ellipse (1.15 and .58);
 \draw[figblue,thick] (0,0) ellipse (1.15 and .58);
 \node at (0,0) {$\Sigma$};
 \node[figblue] at (.77,.68) {$\gamma$};
 \node at (-1.14,.70) {(a)};
 \end{scope}
 \begin{scope}[xshift=3.45cm]
 \draw[figblue,thick] (0,0) ellipse (1.15 and .58);
 \node[figblue] at (.77,.68) {$\gamma$};
 \node at (-1.14,.70) {(b)};
 \node[below] at (0,-.75) {$\phi^1,\,\phi^2$};
 \draw[-{Stealth[length=1.25mm]}] (-.15,-.77)--(-.60,-.50);
 \draw[-{Stealth[length=1.25mm]}] (.15,-.77)--(.60,-.50);
 \end{scope}
\end{tikzpicture}
\caption{Closed world line $\gamma$ of a unit $\ZZ_{N_3}$ charge. (a) The operator in Eq.~\eqref{eq:line-filling} depends on the shaded surface $\Sigma$ bounded by $\gamma$. (b) The auxiliary fields $\phi^1,\phi^2$ cancel the gauge variation of the bare Wilson line, yielding the gauge-invariant operator $L_{001}(\gamma)$ in Eq.~\eqref{eq:line-new} supported on $\gamma$ alone~\cite{ZhangSymmetry2026}.}
\label{fig:deform}\end{figure}

When we deform the line and its filling surface together in a source-free region, the changes in the two terms cancel. For fixed $\gamma$, however, the expression still depends on the choice of filling surface (Fig.~\ref{fig:deform}). To construct a generator supported on the line alone, we use the auxiliary-system construction~\cite{bgKaidiOhmoriZheng2022KramersWannier,bgChoiLamShao2022StandardModel} and place degrees of freedom on $\gamma$ that cancel the gauge variation of the bare Wilson factor.

Take two $2\pi$-periodic scalars $\phi^1,\phi^2$ on the line and write $K_3=(2\pi)^2q/N_3=pN_1N_2/N_{123}$. Let $\mathcal H$ be the auxiliary Hilbert space and $L_{001}(\gamma)$ the line operator for the unit charge. The auxiliary action, line operator, and auxiliary partition function are~\cite{ZhangSymmetry2026}
\begin{equation}
 \begin{aligned}
 S_{\text{1d aux}}(a^1,a^2)
 &=\int_\gamma\frac{K_3}{2\pi}
 (-\phi^1\dd\phi^2+\phi^1a^2-\phi^2a^1),\\
 L_{001}(\gamma)&=\ee^{\ii\int_\gamma a^3}
                 \mathcal Z_{\text{1d aux}}(a^1,a^2),\\
 \mathcal Z_{\text{1d aux}}(a^1,a^2)
 &=\int_{\mathcal H}\mathcal D\phi^1\,\mathcal D\phi^2\,
    \ee^{\ii S_{\text{1d aux}}(a^1,a^2)} .
 \end{aligned}
 \label{eq:line-new}
\end{equation}

The path integral runs over $\phi^1,\phi^2$ on $\gamma$, with $a^1,a^2$ the bulk gauge fields pulled back to the line. Under $a^i\mapsto a^i+\dd\chi^i$, the shifts $\phi^i\mapsto\phi^i+\chi^i$ cancel the gauge variation of the bare line. On the time circle $\gamma$ of this $(0+1)$-dimensional system, the holonomies of $a^1$ and $a^2$ are $\int_\gamma a^i=2\pi k_i/N_i$, with $k_i\in\ZZ_{N_i}$. Upon quantization the unit holonomies act as $U_1=\ee^{-\ii K_3\phi^2/N_1}$ and $U_2=\ee^{\ii K_3\phi^1/N_2}$, satisfying
\begin{equation}
 U_1^{N_1}=U_2^{N_2}=\mathds{1},\qquad
 U_1U_2=\ee^{-\ii 2\pi p/N_{123}}U_2U_1 .
 \label{eq:clock-new}
\end{equation}

Equation~\eqref{eq:clock-new} defines a projective representation of $\ZZ_{N_1}\times\ZZ_{N_2}$ on $\mathcal H$. We choose a minimal irreducible representation of dimension $d=N_{123}/\gcd(p,N_{123})$, the order of the commutation phase in Eq.~\eqref{eq:clock-new}. In an orthonormal basis $\{\ket{n}\}_{n=0}^{d-1}$, we take $U_1\ket{n}=\ee^{-2\pi\ii pn/N_{123}}\ket{n}$ and $U_2\ket{n}=\ket{n+1\bmod d}$.

The auxiliary partition function is the trace of the evolution around $\gamma$. With the phase convention of Appendix~B of Ref.~\cite{ZhangSymmetry2026}, we have
\[
 \mathcal Z_{\text{1d aux}}(a^1,a^2)
 =\ee^{\ii\Phi}\Tr_{\mathcal H}\!\left(U_2^{k_2}U_1^{k_1}\right),
\]
where $\Phi$ arises from time ordering. Unless $k_2$ is a multiple of $d$, the shift $U_2^{k_2}$ takes every basis state to an orthogonal state and the trace vanishes. When the shift returns each state to itself, we sum the $d$ phase factors from $U_1^{k_1}$. If $k_1$ is a multiple of $d$, each factor is unity and the trace is $d$. Otherwise the phases cancel. Writing these two conditions as projectors in Eq.~\eqref{eq:line-new} gives
\begin{equation}
 \begin{aligned}
 L_{001}(\gamma)={}&d\cdot\ee^{\ii\int_\gamma a^3+\ii\Phi}\\
 &{}\times\delta\!\left(\frac{pN_1}{N_{123}}\int_\gamma a^1\right)
          \delta\!\left(\frac{pN_2}{N_{123}}\int_\gamma a^2\right).
 \end{aligned}
 \label{eq:trace-new}
\end{equation}

Here $\delta(x)$ equals one for $x\in2\pi\mathbb Z$ and zero otherwise. Substituting $\int_\gamma a^i=2\pi k_i/N_i$ gives $2\pi p k_i/N_{123}$ as the argument of the $i$th projector. With a base point $\tau_0$ on $\gamma$, let $\widetilde\phi^i(\tau)=\int_{\tau_0}^{\tau}a^i(\mu)\dd\mu$. Then $\Phi=\frac{K_3}{4\pi}\int_\gamma(\widetilde\phi^1a^2-\widetilde\phi^2a^1)$. The dimension $d$ of the auxiliary space is also the quantum dimension of the line. For $d>1$, $L_{001}$ generates a non-invertible two-form symmetry.

Particle--loop braiding also illustrates a mixed anomaly~\cite{ZhangSymmetry2026}. For $d>1$, consider a unit charge and a unit flux loop of the first gauge factor $\ZZ_{N_1}$: the charge traces out a closed world line $\gamma$ with invertible line operator $U_{100}(\gamma)=\ee^{\ii\int_\gamma a^1}$, while the loop sweeps out a closed world sheet $\sigma$ with non-invertible surface operator $L_{100}(\sigma)$. They generate two-form and one-form symmetries, respectively. Linking $\gamma$ and $\sigma$ once with positive orientation gives a phase factor $\exp(-2\pi\ii/N_1)$, and this braiding phase obstructs gauging the two symmetries simultaneously.

To gauge the $\ZZ_{N_1}$ two-form symmetry generated by $U_{100}$, we couple a background three-form gauge field $\mathcal C_e^1$ to $a^1$ and sum over it in the path integral. After integration by parts, $a^1$ couples to $\dd b^1-\mathcal C_e^1$. Hence $\mathcal C_e^1\mapsto\mathcal C_e^1+\dd T_e^1$ requires $b^1\mapsto b^1+T_e^1$, where $T_e^1$ is a two-form gauge parameter. The factor $\ee^{\ii\int_\sigma b^1}$ in $L_{100}(\sigma)$ then gives the surface operator an extra phase $\ee^{\ii\int_\sigma T_e^1}$.

Choose a three-dimensional region $\Omega$ bounded by $\sigma$. The operator $\widetilde V_{100}(\sigma)=L_{100}(\sigma)\ee^{-\ii\int_\Omega\mathcal C_e^1}$ is gauge invariant since $\int_\Omega\dd T_e^1=\int_\sigma T_e^1$ by Stokes' theorem. Now keep $\sigma$ fixed and choose another filling $\Omega'$. Gluing $\Omega$ to $\Omega'$ with the orientation of $\Omega'$ reversed gives a closed three-cycle $\Omega-\Omega'$. The two operators differ by $\exp(-\ii\int_{\Omega-\Omega'}\mathcal C_e^1)$. The integral is a multiple of $2\pi/N_1$; for $N_1=2$ it can be $\pi$, giving opposite signs. Thus, once we gauge the two-form symmetry, the original one-form symmetry generator can no longer be defined on $\sigma$ alone. This obstruction is the mixed anomaly between the two symmetries~\cite{ZhangSymmetry2026}. For anomaly inflow in the case of non-invertible duality symmetries, see Ref.~\cite{CordovaHsinZhang2024}.

\section{Lattice realizations of effective field theories and fracton order}\label{sec:micro}

How do the Wilson operators of the infrared field theory arise in a microscopic lattice model? The spin Hilbert space is a tensor product of local qubit or qudit spaces, whereas physical states of the gauge theory obey gauge constraints. We seek spin operations that reproduce the braiding, fusion, and shrinking of particles and loops in the low-energy subspace. We first illustrate this correspondence in a quantum double model that realizes the $BF+AAB$ theory. Next we discuss mobility restrictions, ground-state degeneracy, and quantum phase transitions in the X-cube model and other exactly solvable models of fracton order. We then turn to layered field theories and boundary braiding. Finally, we take particles with restricted mobility as the constituents of a many-body system and discuss fractonic superfluids with higher-moment conservation.

\subsection{Lattice realization of the BAA coupling}\label{sec:quantum-double}

In the three-dimensional toric code, an open string creates a pair of point charges, and an open membrane creates a flux loop along its boundary. The two-dimensional quantum double assigns an element of a finite group $G$ to each edge~\cite{Kitaev2003}, and the same choice on the cubic lattice gives the three-dimensional quantum double~\cite{WanWangHe2015,HuangMicro2025}. The vertex operator $A_v$ projects onto locally gauge-invariant states, while the plaquette operator $B_f$ projects onto states with identity flux. Here the flux through a plaquette $f$ is the ordered product of group elements around its boundary, with an inverse for edges traversed against their orientation. The Hamiltonian is $H=-J_e\sum_v A_v-J_m\sum_f B_f$, with $J_e,J_m>0$; the projectors commute and all have eigenvalue one in a ground state. An open string violates vertex terms only at its ends, where the charges are labeled by irreducible representations of $G$. An open membrane violates plaquette terms along its boundary, and the flux of the resulting loop is labeled by a conjugacy class~\cite{AlfordEtAl1992}.

The quantum double of the order-eight dihedral group $G=\mathbb D_4$, the symmetry group of a square, realizes the $BF+A^1A^2B^3$ theory at $N_I=2$, $p=1$~\cite{HuangMicro2025}. Since $A^1A^2B^3=B^3A^1A^2$, the coupling is also written as $BAA$. For example, $\Pp_{001}$ corresponds to the two-dimensional irreducible representation $\mathcal B$; if $r$ is a quarter-turn and $t$ a reflection, winding the charge around flux $r$ or $t$ acts on its internal state by the corresponding representation matrix. The BR braiding sequence of Sec.~\ref{sec:bf} gives the group element $rtr^{-1}t^{-1}=r^2$, represented by $-\mathbb I_2$ in $\mathcal B$, in agreement with the field-theory phase. For a single winding around $r$, the amplitude for the charge pair to return to the vacuum is half the trace of the matrix; this trace vanishes, in agreement with the flux projection in Eq.~\eqref{eq:trace-new}. In a trapped-ion realization of a two-dimensional $\mathbb D_4$ state, interferometry detected non-Abelian braiding of three pointlike anyons whose world lines form a Borromean link~\cite{Iqbal2024IonD4}.

The lattice construction also lets us select a shrinking channel~\cite{HuangMicro2025}. The field-theory loop $\Ll_{100}$ carries pure flux in the conjugacy class $\{r,r^{-1}\}$. A cylindrical membrane operator creates a loop at either end. At one end, conjugation by $r$ fixes the two internal flux labels $r,r^{-1}$, while conjugation by $t$ interchanges them. The symmetric combination therefore shrinks to the vacuum and the antisymmetric combination to $\Pp_{010}$, the charge odd under reflection; these are the two channels in $\Shrink(\Ll_{100})=\one\oplus\Pp_{010}$. Choosing the corresponding combination of membrane operators and shrinking both loops leaves either the vacuum at both ends or a pair of $\Pp_{010}$ charges; in either case the total charge is trivial. Including the vacuum, the 22 simple types of particles and isolated unknotted loops have the same fusion and shrinking rules as their field-theory counterparts~\cite{HuangMicro2025}. On the spatial three-torus both theories give $\mathrm{GSD}(T^3)=92$~\cite{ZhangWangYe2023,HuangMicro2025}.

\subsection{Lattice constructions and quantum phase transitions of fracton order}\label{sec:fracton}

In a fracton order, excitations can be distinguished by the directions in which local operators can move them~\cite{GromovRadzihovsky2024FractonMatter}. Point defects that cannot move in isolation occur in three-dimensional spin models~\cite{Chamon2005} and in interacting Majorana models~\cite{bgVijayHaahFu2015Stationary}. We illustrate this constraint with the X-cube model~\cite{bgVijayHaahFu2016FractonOrder}. Each edge of a cubic lattice carries a spin; let $A_c$ be the product of $X$ over the 12 edges of cube $c$, and $B_v^\mu$ the product of $Z$ over the four edges meeting at vertex $v$ in the plane normal to $\mu$. The Hamiltonian is $H_{\rm XC}=-J\sum_c A_c-K\sum_{v,\mu}B_v^\mu$, with $J,K>0$ and $\mu=x,y,z$. These stabilizers commute and have eigenvalue $+1$ in the ground state. Applying $Z$ to the edges pierced by a rectangular dual-lattice membrane flips $A_c$ at its four corners, creating a fracton at each corner. With periodic boundary conditions, the product of $A_c$ over each layer of cubes is the identity, so each layer contains an even number of fractons; moving one fracton to the next layer changes both parities and therefore requires changes elsewhere in the defect configuration. Fracton self-statistics can nevertheless be defined through an exchange: a sequence of membrane operators exchanges one fracton with a group of three in the same superselection sector, and the exchange phase gives the self-statistics~\cite{SongEtAl2024FractonSelfStatistics}.

\begin{figure}[!htbp]
\centering\compactdiagram{%
\begin{tikzpicture}[x=1cm,y=1cm,font=\fontsize{8.5}{10}\selectfont,
 >=Stealth,line cap=round,line join=round,
 strand/.style={line width=.75pt},
 guide/.style={draw=black!35,line width=.35pt},
 process arrow/.style={->,draw=figgray,line width=.6pt}]
 \path[use as bounding box] (0,0) rectangle (7.5,2.25);
 \node at (1.15,2.02) {(a) fractons};
 \fill[figblue!8] (.30,.40) rectangle (2.00,1.55);
 \foreach \x in {.30,.64,.98,1.32,1.66,2.00}{\draw[guide] (\x,.25)--(\x,1.70);}
 \foreach \y in {.40,.783,1.167,1.55}{\draw[guide] (.15,\y)--(2.15,\y);}
 \draw[figblue,strand] (.30,.40) rectangle (2.00,1.55);
 \foreach \p in {(.30,.40),(2.00,.40),(.30,1.55),(2.00,1.55)}{\fill[figred] \p circle(2.1pt);}
 \node[fill=figblue!8,inner sep=.7pt] at (1.15,.975) {Membrane};
 \node at (3.75,2.02) {(b) lineon};
 \draw[guide] (2.7,.975)--(4.8,.975);
 \draw[guide] (3.75,.25)--(3.75,1.70);
 \draw[figblue,strand,<->] (2.78,.975)--(4.72,.975);
 \fill[figred] (3.75,.975) circle(2.1pt);
 \draw[figgray,dashed,->] (3.75,1.10)--(3.75,1.65);
 \draw[figred,strand] (3.64,1.31)--(3.86,1.53);
 \draw[figred,strand] (3.64,1.53)--(3.86,1.31);
 \node at (6.28,2.02) {(c) planon};
 \fill[figgreen!8] (5.32,.42)--(6.98,.42)--(7.43,1.46)--(5.77,1.46)--cycle;
 \draw[guide] (5.32,.42)--(6.98,.42)--(7.43,1.46)--(5.77,1.46)--cycle;
 \draw[figblue,strand,<->] (5.53,.94)--(7.02,.94);
 \draw[figblue,strand,<->] (6.19,.53)--(6.64,1.35);
 \draw[figred,strand] (6.00,.66)--(6.00,1.22);
 \fill[figred] (6.00,.66) circle(2pt);
 \fill[figred] (6.00,1.22) circle(2pt);
 \draw[guide,->] (7.10,1.20)--(7.10,1.70) node[above,inner sep=1pt] {$z$};
 \node[black,inner sep=1pt] at (6.79,.62) {$xy$};
\end{tikzpicture}%
}
\caption{Restricted mobility in the X-cube model~\cite{bgVijayHaahFu2016FractonOrder}. Blue arrows indicate allowed motion. (a) A membrane operator creates a fracton at each corner (red). Moving one alone violates planar parity conservation. (b) A lineon cannot turn (cross) without leaving another excitation. (c) Two fractons separated along $z$ move together in the $xy$ plane as a planon.}
\label{fig:fracton-mobility}
\end{figure}
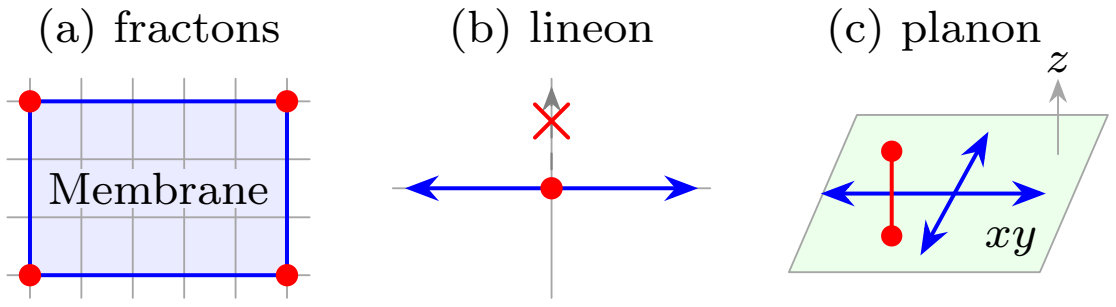

A straight string of $X$ operators flips two species of $B_v^\mu$ at each end. Extending the string moves its endpoint, but a bend leaves an extra excitation at the corner; the endpoint is therefore a lineon, mobile along one line. A membrane operator supported on a narrow strip can move a pair of fractons in the $xy$ plane at fixed separation along $z$. The pair is a planon (Fig.~\ref{fig:fracton-mobility}). Both mobility restrictions follow from the action of local operators~\cite{Nandkishore2019}. Haah's cubic code, with its fractal logical operators, provides another example of restricted mobility~\cite{bgHaah2011CubicCode}.

On a periodic lattice with $L_x,L_y,L_z$ layers along the three axes, $\log_2{\rm GSD}_{\rm XC}=2(L_x+L_y+L_z)-3$~\cite{bgSlagleKim2017XCubeQFT,bgSeibergShao2021ExoticZN}. Adding a layer quadruples the degeneracy, providing two more logical qubits. On the lattice, the X-cube model can also be constructed by gauging planar subsystem symmetries~\cite{bgShirleySlagleChen2018FoliatedGauging}.

Alternatively, we can couple three perpendicular stacks of two-dimensional toric codes to obtain the X-cube model~\cite{bgMaLakeChenHermele2017Layers,bgVijay2017IsotropicLayers}. Place a toric code in each $xy$, $yz$, and $zx$ plane, with four-$Z$ vertex terms and four-$X$ plaquette terms. Each edge belongs to two planes, and the ferromagnetic coupling $-J_z\sum_\ell Z_{\ell,1}Z_{\ell,2}$ locks its two spins together. One effective spin survives on each edge in the strong-coupling subspace, with $Z_\ell=Z_{\ell,1}=Z_{\ell,2}$ and $X_\ell=X_{\ell,1}X_{\ell,2}$. The layer vertex terms give the X-cube stabilizers $B_v^\mu$. At sixth order in perturbation theory, the plaquette terms on the six faces of a cube combine into $A_c$, the product of $X$ on all 12 edges.

\begin{figure}[!htbp]
\centering\compactdiagram{%
 \begin{tikzpicture}[x=1cm,y=1cm,
  font=\fontsize{9}{10.5}\selectfont,
  line cap=round,line join=round,
  phase/.style={align=center,inner sep=1pt},
  axis/.style={line width=.55pt,-{Stealth[length=1.6mm,width=1.1mm]}}]
 \colorlet{fpmBlue}{blue!12}
 \colorlet{fpmGray}{black!8}
 \colorlet{fpmYellow}{yellow!20}
 \colorlet{fpmGreen}{green!12}
 \colorlet{fpmBoundary}{red}
 \path[use as bounding box] (0,0) rectangle (7.50,2.70);

 \fill[fpmYellow] (.55,.36) rectangle (3.88,1.41);
 \fill[fpmGreen] (3.88,.36) rectangle (7.21,1.41);
 \fill[fpmBlue] (.55,1.41) rectangle (3.88,2.46);
 \fill[fpmGray] (3.88,1.41) rectangle (7.21,2.46);

 \draw[fpmBoundary,line width=.65pt] (3.88,.36)--(3.88,2.46);
 \draw[fpmBoundary,line width=.65pt] (.55,1.41)--(7.21,1.41);
 \draw[axis] (.55,.36)--(7.43,.36);
 \draw[axis] (.55,.36)--(.55,2.66);

 \node[phase] at (2.215,.885) {stacked 2D\\toric codes};
 \node[phase] at (5.545,.885) {X-cube};
 \node[phase] at (2.215,1.935) {3D toric code};
 \node[phase] at (5.545,1.935) {trivial\\paramagnet};

 \node[inner sep=0pt] at (.35,.17) {$0$};
 \node[inner sep=0pt] at (3.88,.17) {$h_c$};
 \node[inner sep=0pt] at (.30,1.41) {$t_c$};
 \node[inner sep=0pt] at (7.36,.16) {$h$};
 \node[inner sep=0pt] at (.35,2.61) {$t$};
\end{tikzpicture}%
}
\caption{Local deformations of intersecting $\ZZ_N$ toric code layers at finite $N$. Along the $h$ axis, flux loops condense at $h_c$, giving the X-cube phase. Along the $t$ axis, fractons become confined at $t_c$, giving the 3D toric code. Crossing both boundaries gives a trivial paramagnet. Adapted from Fig.~1 of Ref.~\cite{ZhuChenYeTrebst2023Transitions}.}
\label{fig:fracton-phase-map}\end{figure}
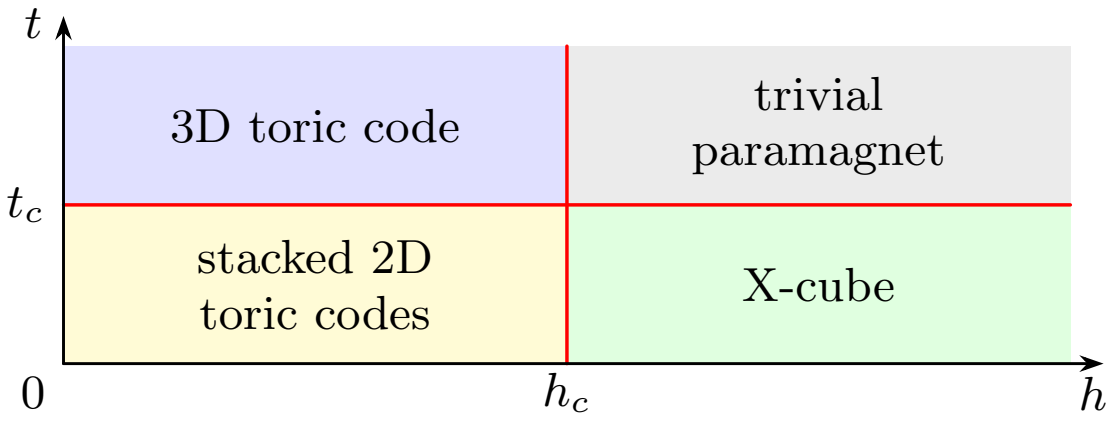

Starting from intersecting layers of two-dimensional $\ZZ_N$ toric codes, we used local nonunitary deformations to tune a family of exact tensor-network states through X-cube, three-dimensional toric-code, and trivial paramagnetic phases (Fig.~\ref{fig:fracton-phase-map}). In two dimensions, some topological transitions can be studied by relating equal-time ground-state correlations to classical statistical models~\cite{ArdonneFendleyFradkin2004}; here the squared norm of the three-dimensional wave function factorizes into classical partition functions for a lattice gauge model and a plaquette clock model~\cite{ZhuChenYeTrebst2023Transitions}. Together with numerical tensor-network contraction, this correspondence lets us study flux-loop condensation and fracton confinement separately. The confinement transition is first order at the finite $N$ values studied and weakens with increasing $N$, so extrapolation supports a continuous transition as $N\to\infty$.

In a family of solvable models we constructed, spatially extended excitations also have restricted mobility~\cite{LiYe2020}. Four integers $[d_n,d_s,d_l,D]$ specify a model, with $D$ the spatial dimension; spins occupy $d_s$-cells of a $D$-dimensional hypercubic lattice. One type of stabilizer is attached to each $D$-cube, and the other is centered on a $d_n$-cell and acts within a $d_l$-dimensional subspace containing it. In the $[1,2,3,4]$ model, for example, spins occupy faces of a four-dimensional lattice. A planar membrane operator creates a loop on its boundary, and the loop can move and deform in that coordinate plane; folding the membrane into another coordinate plane creates extra excitations along the crease, restricting how the loop can deform. For translation-invariant bosonic Abelian fracton orders whose pointlike and extended excitations have finite fusion order, an algebraic theory describes their fusion, restricted motion, and statistics~\cite{ShirleyEtAl2026Extended}.

To count the ground states, we resolve the sectors of lower-dimensional subsystems and require compatible spin configurations where they overlap. This procedure works on both isotropic and anisotropic lattices~\cite{LiYeGSD2021}; for example, the four-dimensional $[0,1,2,4]$ model on a periodic lattice of side length $L$ has $\log_2{\rm GSD}_{[0,1,2,4]}=12L^2-12L+4$.
Thus the number of logical qubits grows quadratically with the side length on the same four-torus.

The layer structure also enters the entanglement renormalization~\cite{bgVidal2007EntanglementRG} of these ground states. We found that the renormalization proceeds hierarchically~\cite{LiYeERG2023}. To add a layer to the X-cube model, we use local controlled-NOT (CNOT) gates to join a two-dimensional toric-code state to the original ground state~\cite{ShirleySlagleWangChen2018}. The four topological sectors of the toric-code state supply the two additional logical qubits. For the four-dimensional $[0,1,2,4]$ model, we add a three-dimensional X-cube state. We call this family of models tetradigit (TD) models~\cite{HuLiYe2025} and have constructed ground states for a series of them using sequential quantum circuits~\cite{ChenEtAl2024Sequential}.

In our construction of fracton topological holography, the three-dimensional X-cube model or Haah's cubic code serves as the bulk, and changing the gapped boundary condition on one side induces a duality between two-dimensional models on the other side. In the X-cube example, a sequential circuit switches the boundary condition and implements Kramers--Wannier duality by exchanging the four-spin plaquette and transverse-field terms of the boundary model~\cite{HuZhangYe2026Holography}.

We also used higher-order cellular automata (HOCA) to construct topological phases protected by subsystem symmetries with a variety of spatial patterns. We proposed multipoint strange correlators as a way to distinguish these phases~\cite{ZhangLiYe2024HOCA}. Applying HOCA to two-dimensional $\ZZ_2$ topological order enriched by subsystem symmetries, we found that the restrictions on anyon mobility themselves obey fusion rules, including the familiar Fibonacci fusion rule~\cite{ZhangYe2026Mobility}. These symmetry restrictions on motion can turn anyons into fractons or lineons.

\subsection{Layered effective field theories and boundary Toeplitz braiding}\label{sec:toeplitz}

An effective field theory of fracton order should explain why the motion of excitations is restricted on the lattice. Consider the lineon in Fig.~\ref{fig:fracton-mobility}(b). The foliated $BF$ theory of the X-cube model describes space in terms of three families of layers parallel to the $xy$, $yz$, and $xz$ planes, respectively. Suppose one flux excitation is confined to an $xy$ layer and another to an $xz$ layer. Their bound state can move only along the intersection of the two layers. It is therefore a lineon that moves along $x$~\cite{bgSlagleAasenWilliamson2019Foliated,bgSlagle2021FoliatedQFT}.

With suitable interlayer couplings, even a single stack of parallel layers can realize three-dimensional fracton order. Following the field-theoretic description of multilayer fractional quantum Hall systems~\cite{LevinFisher2009LayeredFQH}, we stack two-dimensional topological phases along $z$ and assign a set of Chern--Simons gauge fields to each layer. A single $K$ matrix specifies the topological couplings both within and between layers, and its dimension grows with the number of layers. In the limit of infinitely many layers, we obtain an infinite-component Chern--Simons (iCS) theory. These iCS theories describe a class of three-dimensional fracton orders in which point excitations can move only within their own layers~\cite{bgMaEtAl2022InfiniteCS}. For a finite stack with periodic boundary conditions along $z$, one can study how the topological GSD depends on the number of layers~\cite{ChenLamMaGSD}.

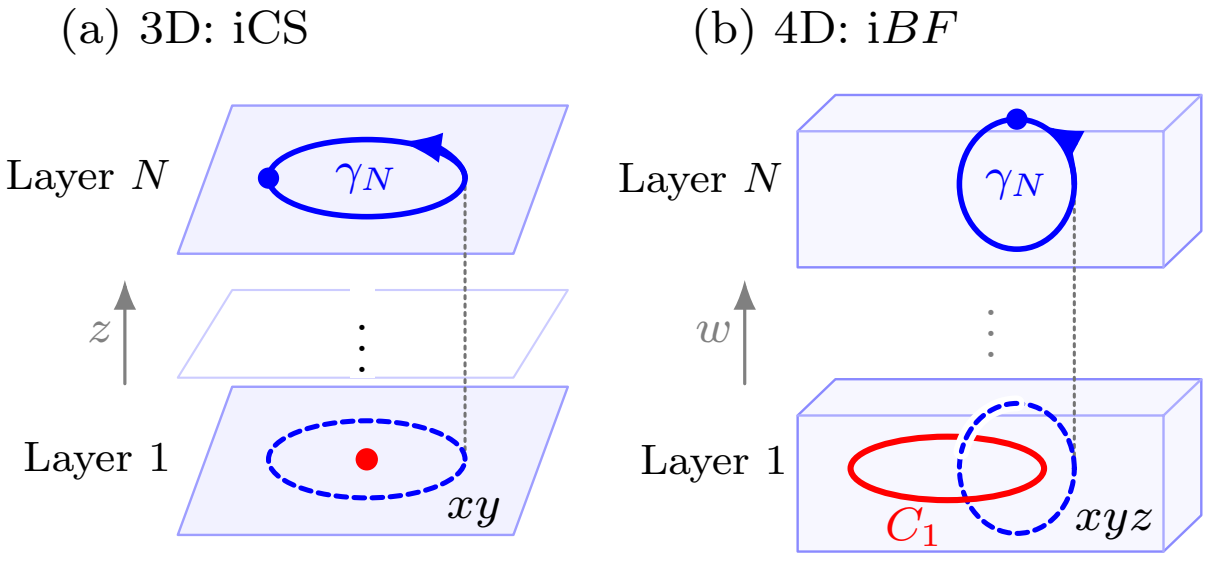
\begin{figure}[!htbp]
\centering\compactdiagram{%
  \begin{tikzpicture}[x=1cm,y=1cm,
  font=\fontsize{8.8}{10.3}\selectfont,
  >=Latex,line cap=round,line join=round,
  layer/.style={draw=figblue!38,fill=figblue!5,line width=.45pt},
  orbit/.style={draw=figblue,line width=1.05pt},
  projected/.style={draw=figblue,line width=.95pt,dash pattern=on 2pt off 1.4pt},
  guide/.style={draw=black!55,densely dotted,line width=.58pt},
  charge/.style={circle,fill=figblue,inner sep=0pt,minimum size=4pt}]
\path[use as bounding box] (0,0) rectangle (7.72,4.0);
\node[anchor=west] at (0,3.83) {(a) 3D: iCS};
\node[anchor=west] at (4.18,3.83) {(b) 4D: i$BF$};

% (a) xy layers stacked in z.  Only the two boundary layers are detailed.
\draw[->,figgray,line width=.6pt] (.55,1.50)--(.55,2.19)
  node[midway,left,inner sep=2pt] {$z$};
\path[layer] (.90,.50)--(3.12,.50)--(3.48,1.48)--(1.26,1.48)--cycle;
\path[draw=figblue!20,line width=.4pt]
  (.90,1.54)--(3.12,1.54)--(3.48,2.12)--(1.26,2.12)--cycle;
\node[fill=white,inner sep=1pt] at (2.12,1.84) {$\vdots$};
\path[layer] (.90,2.36)--(3.12,2.36)--(3.48,3.34)--(1.26,3.34)--cycle;
\node[anchor=east,inner sep=0pt] at (.86,2.86) {\footnotesize Layer $N$};
\node[anchor=east,inner sep=0pt] at (.86,.99) {\footnotesize Layer 1};
\node[black,anchor=south east,inner sep=1pt] at (3.08,.51) {$xy$};
\draw[guide] (2.80,2.86)--(2.80,1.00);
\draw[orbit] (2.15,2.86) ellipse [x radius=.65,y radius=.255];
\draw[orbit,->] (2.80,2.86) arc[start angle=0,end angle=70,x radius=.65,y radius=.255];
\node[charge] at (1.50,2.86) {};
\draw[projected] (2.15,1.00) ellipse [x radius=.65,y radius=.255];
\fill[figred] (2.15,1.00) circle (2.1pt);
\node[figblue,inner sep=0pt] at (2.15,2.86) {$\gamma_N$};

% (b) Each box stands for a complete xyz layer; w is a fourth coordinate.
\draw[->,figgray,line width=.6pt] (4.65,1.50)--(4.65,2.19)
  node[midway,left,inner sep=2pt] {$w$};
\foreach \yb in {.39,2.27}{
  \path[fill=figblue!3,draw=figblue!46,line width=.45pt]
    (5.00,\yb)--(7.42,\yb)--(7.67,{\yb+.24})--(7.67,{\yb+1.14})
    --(5.25,{\yb+1.14})--(5.00,{\yb+.90})--cycle;
  \draw[figblue!33,line width=.45pt]
    (5.00,{\yb+.90})--(7.42,{\yb+.90})--(7.67,{\yb+1.14})
    (7.42,{\yb+.90})--(7.42,\yb);
}
\node[anchor=east,inner sep=0pt] at (4.91,2.84) {\footnotesize Layer $N$};
\node[anchor=east,inner sep=0pt] at (4.94,.97) {\footnotesize Layer 1};
\node[figgray] at (6.28,1.94) {$\vdots$};
\node[black,anchor=south east,inner sep=1pt] at (7.40,.43) {$xyz$};
\draw[guide] (6.83,2.82)--(6.83,.94);
\draw[orbit] (6.45,2.82) ellipse [x radius=.38,y radius=.43];
\draw[orbit,->] (6.83,2.82) arc[start angle=0,end angle=65,x radius=.38,y radius=.43];
\node[charge] at (6.45,3.25) {};
\node[figblue,inner sep=0pt] at (6.45,2.82) {$\gamma_N$};
% A projected particle path links the fixed loop once in common xyz space.
\draw[projected] (6.45,.94) ellipse [x radius=.38,y radius=.43];
\draw[figred,line width=1.15pt] (5.99,.94) ellipse [x radius=.64,y radius=.21];
% Restore only the upper blue crossing: the two crossings have opposite depth.
\draw[white,line width=3pt] (6.45,1.37)
  arc[start angle=90,end angle=165,x radius=.38,y radius=.43];
\draw[projected] (6.45,1.37)
  arc[start angle=90,end angle=165,x radius=.38,y radius=.43];
\node[figred,anchor=north,inner sep=1pt] at (5.77,.72) {$C_1$};
\end{tikzpicture}%
}
\caption{Boundary Toeplitz braiding, adapted from Refs.~\cite{LiToeplitz2024,LiBF2026}. Layers $1$ and $N$ bound the open stack. The path $\gamma_N$ on layer $N$ is solid blue and its projection onto layer $1$ is dashed blue. (a) The $xy$ planes are stacked along $z$. The projection encircles an anyon (red dot). (b) The $xyz$ layers (boxes) are stacked along a fourth spatial direction $w$. The projection links the flux loop $C_1$ (red) once. Both excitations stay in their respective layers. Interlayer coupling can give rise to nontrivial braiding statistics between them.}
\label{fig:toeplitz}\end{figure}

We considered open boundary conditions along the stacking direction and studied the braiding statistics between excitations on opposite boundaries~\cite{LiToeplitz2024,LiBF2026}. In Fig.~\ref{fig:toeplitz}(a), place one anyon on layer $1$ and another on layer $N$. Hold the bottom anyon fixed and move the top one along a closed path $\gamma_N$ whose projection onto layer $1$ encircles the bottom anyon once. If the layers are decoupled, the phase acquired by the top anyon is independent of whether the bottom anyon is present. We found that suitable nearest-neighbor couplings can give the two anyons nontrivial braiding statistics at arbitrarily large layer separations. In four spatial dimensions, the analogous process involves a particle on one boundary and a flux loop on the other [Fig.~\ref{fig:toeplitz}(b)].

Consider first the stack of $N$ two-dimensional layers in Fig.~\ref{fig:toeplitz}(a). The iCS action for a finite stack is
\begin{equation}
 S_{\rm iCS}^{(N)}=\frac{1}{4\pi}\sum_{I,J}(K_N)_{IJ}
 \int_{M_3}a^I\wedge\dd a^J .
 \label{eq:ics-toeplitz}
\end{equation}
Here $I$ and $J$ specify both the layer and the gauge-field component within that layer. Suppose the layers have the same topological order and the coupling between layers depends only on the difference between their layer indices. Grouping the entries of $K_N$ by layer then gives a block Toeplitz matrix, with identical blocks along each diagonal. As in multicomponent Chern--Simons theory, the braiding statistics of two anyons are determined by $K_N^{-1}$. Even when $K_N$ couples only neighboring layers, the entries of its inverse connecting layers $1$ and $N$ can be large. For certain choices of $K_N$, the braiding angle between the two boundary anyons continues to oscillate as $N$ increases and does not approach zero. We call this phenomenon \emph{boundary Toeplitz braiding}~\cite{LiToeplitz2024}.

To understand the origin of boundary Toeplitz braiding, consider two gauge fields per layer. We can choose the intralayer and interlayer couplings $m$ and $\ell$ so that $K_N$ is exactly the single-particle Hamiltonian of an open Su--Schrieffer--Heeger (SSH) chain, with intracell and intercell hopping amplitudes $m$ and $\ell$, respectively. Let the two anyons in Fig.~\ref{fig:toeplitz}(a) carry unit charges in components $1$ and $2N$. The matrix element that determines their braiding angle is $(K_N^{-1})_{1,2N}=m^{-1}(-\ell/m)^{N-1}$ for $m\ne0$. When $|\ell|<|m|$, the angle decays exponentially with the number of layers. For $|\ell|>|m|$, the SSH chain is a one-dimensional free-fermion system in its topological phase. The energies of its two edge states approach zero exponentially with chain length. Inverting $K_N$ replaces each eigenvalue by its reciprocal, so the contribution of the edge states to the end-to-end matrix element grows exponentially with $N$. Since the braiding angle is defined modulo $2\pi$, only the fractional part of this matrix element matters. The choice $m=2$, $\ell=3$ realizes boundary Toeplitz braiding~\cite{LiToeplitz2024}.

We obtained an infinite-component $BF$ (i$BF$) theory by stacking three-dimensional topologically ordered systems along a fourth spatial direction $w$~\cite{LiBF2026}. With a one-form field and a two-form field on each layer, the action for $N$ layers reads
\begin{equation}
 S_{\rm iBF}^{(N)}=\frac{1}{2\pi}\sum_{I,J}(K_N)_{IJ}
 \int_{M_4}B^I\wedge\dd A^J ,
 \label{eq:ibf-toeplitz}
\end{equation}
where $I$ and $J$ label the layers. As we saw in Sec.~\ref{sec:bf}, the two sets of fields coupled by $K_N$ are distinct, so $K_N$ need not be symmetric. By Eq.~\eqref{eq:bfmatrix}, the braiding of a unit charge on the top layer with a unit flux loop on the bottom layer [Fig.~\ref{fig:toeplitz}(b)] is governed by $(K_N^{-1})_{N1}$. Placing the charge on the bottom and the loop on the top selects $(K_N^{-1})_{1N}$ instead. For a nonsymmetric matrix the two configurations can give quite different statistics.

For example, take the Hatano--Nelson matrix $(K_N)_{IJ}=2\delta_{IJ}+3\delta_{I,J+1}$. The first matrix element is $\tfrac{1}{2}(-3/2)^{N-1}$, while the second vanishes for all $N>1$. Only the configuration shown in Fig.~\ref{fig:toeplitz}(b) gives a nontrivial braiding phase. All eigenvalues of $K_N$ are equal to $2$, so there are no near-zero eigenvalues of the kind we encountered in the SSH chain. The singular value decomposition of $K_N$ makes the origin of the effect clear. The smallest singular value approaches zero exponentially with $N$, and the corresponding left and right singular vectors are localized near the bottom and top layers, respectively. In the inverse matrix, the reciprocal of this small singular value exponentially enhances the matrix element connecting the two boundaries in one direction only~\cite{LiBF2026}.

The same mechanism underlies directional amplification in non-Hermitian systems. In a one-dimensional array of driven, dissipative optical cavities, for instance, a signal injected at one end can be amplified by a factor that grows exponentially with the number of cavities. Interchanging the input and output ports eliminates this amplification~\cite{PorrasFernandezLorenzo2019}. Here the inverse of the non-Hermitian coupling matrix determines the linear response. Thus particle--loop Toeplitz braiding in a strongly correlated system and directional amplification in a cavity array can both be understood in terms of zero singular modes localized at opposite boundaries~\cite{LiBF2026}.

\subsection{Fractonic superfluids and higher-moment conservation}\label{sec:superfluid}

So far we have encountered fractons and lineons as excitations of many-body systems. We can also take particles with restricted mobility as the microscopic constituents of a system and ask what phases they form at finite density. In two or more spatial dimensions, a weakly interacting Bose gas can spontaneously break the particle-number $U(1)$ symmetry at zero temperature and become a superfluid. Can bosons still condense if a single boson can move only along one direction, or cannot move at all on its own? How would the resulting condensate differ from an ordinary superfluid? These questions led us to propose the concept of a \emph{fractonic superfluid}. In a series of three papers, we developed continuum quantum field theories to study how higher-moment conservation affects spontaneous symmetry breaking~\cite{YuanChenYe2020Superfluid,ChenYuanYe2021Superfluid,WangChenYe2025HybridSuperfluid}.

Consider first a system that conserves both particle number and the total dipole moment $\mathbf D=\int\dd^dx\,\mathbf x\rho(\mathbf x)$, where $\rho$ is the particle number density. Moving a single boson changes $\mathbf D$, but two bosons can move equal distances in opposite directions~\cite{bgPretko2017Subdimensional,bgPretko2018GaugePrinciple,bgGromov2019Multipole}. Correlated motion is therefore essential even to the simplest dynamical processes. The coherent motion of a dipole consisting of a hole and a doubly occupied site has recently been observed in a strongly tilted one-dimensional optical lattice~\cite{Kim2026DipoleWalks}.

Writing the boson field as $\Phi=\sqrt{\rho}\,\ee^{\ii\theta}$, we see that particle-number and dipole conservation correspond to constant and linear shifts of the phase, respectively. Together they give the symmetry $\theta(\mathbf x)\mapsto\theta(\mathbf x)+\alpha+\boldsymbol\beta\cdot\mathbf x$, with constant $\alpha$ and $\boldsymbol\beta$. The usual single-particle kinetic term $|\nabla\Phi|^2$ violates the linear shift symmetry. In the first paper of the series, we introduced a kinetic term quartic in the fields, of the form $|\Phi\partial_i\partial_j\Phi-(\partial_i\Phi)(\partial_j\Phi)|^2$, to describe correlated motion~\cite{YuanChenYe2020Superfluid}. With a local repulsion and a positive chemical potential, mean-field theory allows condensation at any momentum. Indeed, adding $\boldsymbol\beta\cdot\mathbf x$ to the phase shifts the condensate momentum by $\boldsymbol\beta$ without changing the energy.

In an ordinary superfluid, a uniform phase gradient costs an energy per unit volume proportional to $(\nabla\theta)^2$. With dipole conservation, the energy cost arises only when the gradient itself varies in space. Integrating out density fluctuations in the isotropic case gives the low-energy, long-wavelength Lagrangian density
\begin{equation}
 \mathcal L_\theta=
 \frac{1}{2g}(\partial_t\theta)^2
 -\frac{\kappa\rho_0^2}{2}
 \sum_{i,j}(\partial_i\partial_j\theta)^2 ,
 \label{eq:sf-phase}
\end{equation}
where $\rho_0$ is the mean particle density, $g$ is the strength of the local repulsion, and $\kappa$ is the coefficient of the correlated kinetic term. The Nambu--Goldstone mode has a quadratic dispersion $\omega\propto|\mathbf k|^2$. At long wavelengths, this mode costs less energy to excite than a linearly dispersing phonon in an ordinary superfluid, and quantum phase fluctuations are correspondingly stronger.

Do these fluctuations destroy the condensate predicted by mean-field theory? The criterion for off-diagonal long-range order (ODLRO) is that the magnitude of the single-particle correlation function $\langle\Phi^\dagger(\mathbf x)\Phi(0)\rangle$ approach a nonzero constant at large separations~\cite{bgYang1962ODLRO}. At zero temperature, we found in the Gaussian approximation that this correlation decays exponentially in one dimension and algebraically in two. True long-range order sets in only in three or more dimensions~\cite{YuanChenYe2020Superfluid}. The absence of single-particle long-range order in one and two dimensions was subsequently established under more general assumptions. For a dipole-conserving system with short-range interactions, finite compressibility, and a ground state satisfying the cluster property, a generalized Hohenberg--Mermin--Wagner theorem rules out spontaneous breaking of the particle-number $U(1)$ symmetry at zero temperature in these dimensions~\cite{bgKapustinSpodyneiko2022DipoleHMW}. An anisotropic generalization of Eq.~\eqref{eq:sf-phase} also describes the low-energy physics of the Bose--Einstein insulator in the dipolar Bose--Hubbard model~\cite{bgLakeHermeleSenthil2022DipolarBHM}.

In the second paper, we considered bosonic lineons~\cite{ChenYuanYe2021Superfluid}. Take two species in two dimensions. A particle of the first species can move on its own only along $x$, and one of the second species only along $y$. We impose separate conservation of the two particle numbers and conservation of the angular charge moment $Q_{12}=\int\dd^2x\,(y\rho_1-x\rho_2)$, where $\rho_1$ and $\rho_2$ are the two number densities. Now let a particle of the first species move one lattice spacing along $+y$ and a particle of the second species move the same distance along $+x$; their contributions to the change in $Q_{12}$ cancel. Each particle can thus move in a direction forbidden to it in isolation.

This correlated motion contributes a term proportional to $(\partial_y\theta_1+\partial_x\theta_2)^2$ to the energy density, where $\theta_1$ and $\theta_2$ are the phases of the two components. Once both species condense, the two Nambu--Goldstone modes can propagate in \emph{any} direction. Both have linear dispersion at long wavelengths, and ODLRO survives quantum fluctuations in two dimensions at zero temperature~\cite{ChenYuanYe2021Superfluid}. We also derived the quantum hydrodynamic equations for these superfluids and studied the critical conditions on the superfluid velocities and density currents~\cite{YuanChenYe2022Hydrodynamics}. Weak transverse hopping of individual bosons breaks angular charge moment conservation; in a one-loop renormalization-group analysis, we found a parameter regime in which this hopping is irrelevant at low energies, suggesting a mechanism for the emergence of angular charge moment conservation~\cite{LiYe2021HigherMomentRG}.

In the third paper, we studied the hybridization of higher moments in multicomponent systems~\cite{WangChenYe2025HybridSuperfluid}. Consider two species with separately conserved particle numbers, and require only the \emph{sum} of their dipole moments to be conserved. Two particles of different species on neighboring sites can then exchange positions; the dipole moment gained by one species is precisely that lost by the other. In the field theory, a linear shift of the phase now leaves the energy unchanged only if the shift is the same for both components. The effective action therefore allows a term proportional to $(\nabla\theta_1-\nabla\theta_2)^2$.

The common and relative phases consequently have different low-energy dynamics. For two components with identical parameters, the common mode retains its quadratic dispersion, while the relative mode disperses linearly. In two dimensions at zero temperature, we found that single-particle correlations decay algebraically for both species, yet the correlation function of the particle--hole field $\Phi_1\Phi_2^\dagger$ approaches a nonzero constant at large distances. Fluctuations of the common phase cancel in this composite field. The relative particle-number $U(1)$ symmetry is spontaneously broken, while the total particle-number $U(1)$ symmetry remains intact. We also studied hybridization between moments of different orders, such as the dipole moment of one species and the quadrupole moment of another. We constructed corresponding Bose--Hubbard lattice models and proposed an experimental realization of dipole hybridization in a strongly tilted optical lattice~\cite{WangChenYe2025HybridSuperfluid}. Dipole condensation in the single-species tilted Bose--Hubbard model has also been studied by field-theoretic and numerical methods~\cite{LakeEtAl2023Tilted}.

Higher-moment conservation also affects topological phase transitions at finite temperature. In the conventional two-dimensional XY model, vortex--antivortex pairs unbind at the Kosterlitz--Thouless (KT) transition~\cite{bgKosterlitzThouless1973}. In a fractonic superfluid with a conserved angular charge moment, we found that topological defects can bind into dipoles, and two dipoles can in turn form a quadrupole. For suitable parameters, we found two successive KT transitions upon heating: at the first, quadrupoles dissociate into dipoles, and at the second, the dipoles dissociate into individual defects~\cite{YuanChenYe2023HierarchicalDefects}.

More recently, we used field theory and Monte Carlo simulations to study a two-dimensional classical XY model with dipole conservation~\cite{WangChenYanYe2026DipoleKT}. The spatial derivative term in Eq.~\eqref{eq:sf-phase} implies that an ordinary vortex of $\theta$ has finite self-energy in the thermodynamic limit. Consequently, $\theta$ lacks quasi-long-range order at any nonzero temperature. A KT transition can still occur because the \emph{phase gradient} itself supports vortices.

On a square lattice, the phase difference $\chi_\alpha$ between neighboring sites along $\alpha=x,y$ is itself an angle of period $2\pi$. At long wavelengths $\chi_\alpha\simeq a\partial_\alpha\theta$, where $a$ is the lattice spacing. A $2\pi$ winding of $\chi_\alpha$ around a defect defines a unit phase-gradient (PG) vortex. Its self-energy grows logarithmically with the linear system size. At low temperatures both dipole fields $\chi_x$ and $\chi_y$ exhibit quasi-long-range order. For isotropic couplings the two species of PG vortices unbind from their respective antivortices at a single KT transition. Spatial anisotropy can separate the two unbinding temperatures, leaving an intermediate phase in which only one dipole field retains quasi-long-range order.

\section{Summary and outlook}\label{sec:outlook}

For the Laughlin state, a single low-energy action determines the fractional charge and exchange statistics of quasiholes as well as the topological ground-state degeneracy. We have sought a similar description of higher-dimensional topological orders, where the excitations can differ in dimension, shape, and even topology. This gives rise to a variety of braiding processes whose statistics must satisfy consistency conditions. For example, two three-dimensional topological orders can have identical particle--loop statistics and different three-loop statistics. Specifying a nontrivial BR braiding phase, on the other hand, can rule out certain three-loop braiding phases in the same system. In the field theory, these constraints follow from gauge invariance of the action.

By constructing topological couplings of higher-form gauge fields and the corresponding gauge-invariant Wilson operators, we have studied multibody braiding, emergent fermions, and non-Abelian fusion and shrinking. The same Wilson operator can describe a topological excitation and generate a generalized symmetry. Consider the $(\ZZ_2)^3$ gauge theory with a nontrivial $A^1A^2B^3$ coupling. The point particle $\Pp_{001}$ participates in BR braiding with two flux loops, and two such particles can fuse in four channels. The Wilson operator on the closed world line of $\Pp_{001}$ also generates a two-form symmetry. The self-fusion of this operator contains three channels in addition to the vacuum, which makes the symmetry non-invertible. Introducing an auxiliary quantum system on the world line also relates the quantum dimension of the particle to the dimension of the auxiliary Hilbert space. The three-dimensional quantum double model of the dihedral group of order eight provides a microscopic realization of the braiding, fusion, and shrinking rules of this theory.

In two dimensions, consistency relations between fusion and braiding play a central role in the classification of topological orders. In higher dimensions, we must also account for shrinking. Consider the toroidal membrane in Fig.~\ref{fig:torusfour}. All four paths lead to the vacuum, but each leaves a different excitation after the first shrinking step. One could try to distinguish the four channels by braiding another excitation with the one left after the first step. The diagrammatic formalism we developed gives consistency conditions relating fusion and shrinking. We hope to extend this formalism to multibody braiding and derive consistency relations among braiding, fusion, and shrinking. We would also like to work backward from the topological data to construct continuum topological field theories and microscopic lattice models and to identify their non-invertible symmetries and anomalies.

For fracton order, we still need to understand which aspects of the spatial geometry a continuum effective theory must retain. Adding a single layer to the X-cube model on a three-torus multiplies the GSD by four without changing the topology of space. The layer structure can also affect braiding: in infinite-component Chern--Simons and $BF$ theories, suitable couplings between adjacent layers suffice to produce nontrivial braiding statistics between excitations on macroscopically separated boundaries. Boundary Toeplitz braiding connects these strongly correlated phases to two other problems. In iCS theory, the topological edge states of a one-dimensional free-fermion system account for the braiding of anyons on opposite boundaries. In i$BF$ theory, the braiding phase can depend on which boundary hosts the particle and which hosts the flux loop. The zero singular modes responsible for this direction dependence also underlie directional amplification in non-Hermitian systems. An important next step is to construct local lattice models that exhibit boundary Toeplitz braiding. How are the boundary modes of the coupling matrix in the effective theory related to the low-energy spectrum of the microscopic Hamiltonian? How stable is the long-range braiding phase against local perturbations?

In our work on fractonic superfluids, we took bosons with restricted mobility as the constituents of a many-body system and studied spontaneous symmetry breaking under higher-moment conservation. A lineon can move along only one axis, but the collective modes of a lineon condensate can propagate in all directions. The dispersion of the Nambu--Goldstone modes, the lower critical dimension for ODLRO, and the pattern of spontaneous symmetry breaking all depend on which moments are conserved and whether different species can exchange them. For example, in two dimensions at zero temperature, dipole hybridization allows a particle--hole field to develop true long-range order even when neither species has single-particle long-range order. Higher-moment conservation also changes the nature of topological phase transitions at finite temperature. In the two-dimensional classical XY model with dipole conservation, ordinary phase vortices have finite self-energy. The unbinding of phase-gradient vortices drives the KT transition, and spatial anisotropy can split it into two transitions.

Recent experiments on correlated hopping and dipole dynamics in strongly tilted optical lattices offer a way to explore these phases. In these systems, higher moments are often conserved only over a limited range of energy and time scales. How does weak single-particle hopping modify the long-wavelength collective modes of a fractonic superfluid? Over what length and time scales can one observe the correlations and defect unbinding predicted for systems with exact higher-moment conservation?

\par\label{body:end}
\begin{acknowledgments}
I thank all my collaborators. 
\end{acknowledgments}
%\bibliography{references}


\end{document}